\pdfoutput=1
\documentclass[11pt,letterpaper]{article}

\usepackage[utf8]{inputenc}
\usepackage[T1]{fontenc}
\usepackage{lmodern}
\usepackage[margin=1in]{geometry}
\usepackage{amsmath,amssymb,amsfonts,bm}
\usepackage{graphicx}
\usepackage{booktabs}
\usepackage{longtable}
\usepackage{array}
\usepackage{pdflscape}
\usepackage{microtype}
\usepackage{xcolor}
\usepackage{authblk}
\usepackage[font=small,labelfont=bf]{caption}
\usepackage[super,sort&compress]{natbib}
\usepackage[
  colorlinks=true,
  linkcolor=blue!60!black,
  citecolor=blue!60!black,
  urlcolor=blue!60!black,
  pdftitle={Nuclear-scale metric captures multiscale bonding and spin-selective core-hole relaxation in many-electron wavefunctions},
  pdfauthor={Yuhao Chen, Yu Liu, Xiao He}
]{hyperref}

\newcolumntype{L}[1]{>{\raggedright\arraybackslash}p{#1}}
\newcolumntype{C}[1]{>{\centering\arraybackslash}p{#1}}
\newcolumntype{R}[1]{>{\raggedleft\arraybackslash}p{#1}}

\title{\textbf{Nuclear-scale metric captures multiscale bonding and spin-selective core-hole relaxation in many-electron wavefunctions}}

\author[1]{Yuhao Chen}
\author[2,*]{Yu Liu}
\author[1,3,4,*]{Xiao He}

\affil[1]{Shanghai Engineering Research Center of Molecular Therapeutics and New Drug Development, Shanghai Frontiers Science Center of Molecule Intelligent Syntheses, School of Chemistry and Molecular Engineering, East China Normal University, Shanghai 200062, China}
\affil[2]{Department of Physics, International Centre for Quantum and Molecular Structures, Shanghai University, Shanghai 200444, China}
\affil[3]{Anhui Provincial Key Laboratory of Advanced Catalysis and Energy Materials, Anhui Ultra High Molecular Weight Polyethylene Fiber Engineering Research Center, School of Chemistry and Chemical Engineering, Anqing Normal University, Anqing 261433, China}
\affil[4]{New York University--East China Normal University Center for Computational Chemistry, New York University Shanghai, Shanghai 200062, China}
\affil[*]{Corresponding authors. Email: \href{mailto:xiaohe@phy.ecnu.edu.cn}{\nolinkurl{xiaohe@phy.ecnu.edu.cn}} (X.H.), \href{mailto:ly4209@shu.edu.cn}{\nolinkurl{ly4209@shu.edu.cn}} (Y.L.)}

\date{}

\begin{document}

\maketitle

\begin{abstract}
Dynamic Voronoi Metropolis sampling (DVMS) partitions many-electron wavefunctions into real-space bonding motifs, but its Euclidean metric mixes compact cores with diffuse valence shells and compresses outer shells. Here we introduce a nuclear-scale metric (NSM) that maps near-nuclear logarithmic radii onto orthogonal core channels and transitions smoothly to a scale-invariant valence space. Across 21 main-group and $3d$ transition-metal systems, NSM-DVMS confines heavy-atom cores to their host nuclei, produces spherical $4s$ shells, and reveals $0.6$--$5.6\%$ correlation-driven $4s$ contraction. Paired with two-cell sampling, it extracts mirror-conjugate localized core holes from inversion-symmetric $\mathrm{N}_2^+$ ($1s^{-1}$) eigenstates. Core--valence exchange with the unpaired $1s$ electron differentiates the spin channels, yielding a spin-fractional bond order ($\mathrm{BO} = 2.5$) despite matching the total valence screening of closed-shell $\mathrm{NO}^+$. In $\mathrm{CO}^+$, $\mathrm{C}\ 1s$ ionization retains a triple bond ($\mathrm{BO} = 3.0$) whereas $\mathrm{O}\ 1s$ ionization yields a polar double bond ($\mathrm{BO} = 2.0$), following the measured bond-length ordering.
\end{abstract}

\section{Introduction}

Ab initio methods from multireference configuration interaction and coupled-cluster theory\cite{werner1988,szalay2012,bartlett2007} to quantum Monte Carlo\cite{foulkes2001} and neural-network variational Monte Carlo (NN-VMC)\cite{pfau2020,hermann2020} now yield accurate many-electron wavefunctions across main-group, transition-metal, and core-ionized systems. However, translating high-dimensional correlated wavefunctions into intuitive real-space bonding descriptions---such as electron-pair repulsion and localized many-electron arrangements\cite{lewis1916,gillespie1957,linnett1961}---remains challenging. Scalar-field and spatial-domain methods, including the quantum theory of atoms in molecules (QTAIM)\cite{bader1990,bader1991} and the electron localization function (ELF),\cite{becke1990,savin1992,savin1997} together with maximum probability domains (MPDs),\cite{cances2004} multicenter electron distribution functions (EDFs),\cite{martinpendas2007,francisco2007} and real-space interaction visualizations,\cite{lu2025,hara2024} quantify local bonding and domain electron-number fluctuations. Nevertheless, reducing the wavefunction to three-dimensional scalar fields or fixed spatial basins loses the instantaneous arrangement of all $N$ electrons and their long-range spin avoidance. In parallel, localized molecular orbitals (LMOs)\cite{foster1960,edmiston1963,pipek1989} and intrinsic bond orbitals (IBOs)\cite{knizia2015} track electron shifts along single-reference reaction pathways, but their one-electron orbital representation cannot capture conditional many-electron joint distributions in multireference states or symmetric core-hole eigenstates.

To analyze many-electron wavefunctions in full $3N$-dimensional configuration space, probability density analysis (PDA)\cite{luchow2011,luchow2014,reuter2020,reuter2021,reuter2022,heinz2024} and wavefunction tiling with dynamic Voronoi Metropolis sampling (DVMS)\cite{liu2016,liu2018,liu2020,liu2020a,liu2022,liu2025,zhang2025} operate directly on the probability density $|\Psi|^2$. PDA traces basins of attraction around local maxima of $|\Psi|^2$, uncovering real-space signatures of aromatic resonance in benzene,\cite{reuter2021} multicenter resonance hybridization,\cite{reuter2022} and charge-shift bonding.\cite{heinz2024} Related Born-probability maximization studies on correlated variational Monte Carlo wavefunctions across $Z = 1$--$36$ atoms---including $3d$ transition metals---have likewise revealed atomic shell structures and their persistence in molecules.\cite{menendezherrero2022,menendezherrero2024} Whereas pointwise $|\Psi|^2$ maxima locate discrete most-probable configurations closer to the nucleus, DVMS integrates over finite-volume tiles. Exploiting the antisymmetry of fermionic wavefunctions under same-spin permutations, DVMS self-consistently partitions $|\Psi|^2$ in $3N$-dimensional space into permutation-equivalent Voronoi tiles. This framework yields curved-arrow electron shifts in chemical reactions,\cite{liu2018} correlated arrangements of opposite spins on alternating Kekul{\'e} sublattices in benzene,\cite{liu2020} covalent bond-energy evolution, and excited-state electronic vibrations.\cite{liu2025,zhang2025} However, existing DVMS implementations rely on the flat Euclidean metric.\cite{liu2016,liu2018,liu2020,liu2020a,liu2022,liu2025} When extended to multi-shell atoms, $3d$ transition metals, and explicit core-ionized states, electron distributions span one to two orders of magnitude in length scale: tightly bound $1s$ cores reside at the nuclear Coulomb scale (${\sim}Z^{-1}$~bohr), whereas covalent bonds and outer $ns$ shells extend to $1$--$5$~bohr. In such multiscale regimes, linear bisecting hyperplanes in Euclidean space cannot separate core and valence scales, allowing compact core tiles to intrude into valence and neighboring atomic regions. In period-4 main-group and $3d$ transition-metal atoms, linear three-dimensional averaging of diffuse spherical $4s$ shells further cancels angularly toward the nucleus, pulling Euclidean $4s$ centroids inward and distorting inner shells. Furthermore, for inversion-symmetric core-hole eigenstates of homonuclear molecules such as $\mathrm{N}_2^+$ ($1s^{-1}$), whether the localized-hole relaxation inferred from X-ray photoelectron spectroscopy (XPS) can be extracted directly from the symmetric eigenstate without symmetry-broken orbitals remains unresolved.

Here we introduce the nuclear-scale metric (NSM) and incorporate it into DVMS (NSM-DVMS; Fig.~\ref{fig:1}a). Constructed from nuclear Cartesian coordinates $\{\mathbf{R}_A\}$, NSM maps the near-nuclear logarithmic radial depth of each electron onto mutually orthogonal atomic core channels and transitions smoothly to a scale-invariant valence space in bonding and outer regions. In this embedding, local Voronoi tile sizes scale logarithmically with electron--nucleus distance, preventing the core--valence mixing caused by linear Euclidean bisectors.

We test NSM-DVMS across ten main-group and aromatic molecules, eleven period-3 and period-4 atomic and polar-molecular systems, and core-ionized $\mathrm{N}_2^+$ and $\mathrm{CO}^+$. Across these ground-state systems, NSM-DVMS suppresses cross-atomic core--valence mixing, yields unimodal $4s$ outer shells, and measures correlation-driven $4s$ contraction. Using two-cell NSM-DVMS on inversion-symmetric $\mathrm{N}_2^+$ ($1s^{-1}$) eigenstates, we identify an exchange-driven spin-fractional bond (bond order, $\mathrm{BO} = 2.5$) and compare site-selective core ionization in $\mathrm{CO}^+$ with bond-length shifts measured by XPS.

\section{Results}

\subsection{Nuclear-scale metric achieves core--valence scale separation}

\begin{figure}[htbp]
  \centering
  \includegraphics[width=\textwidth]{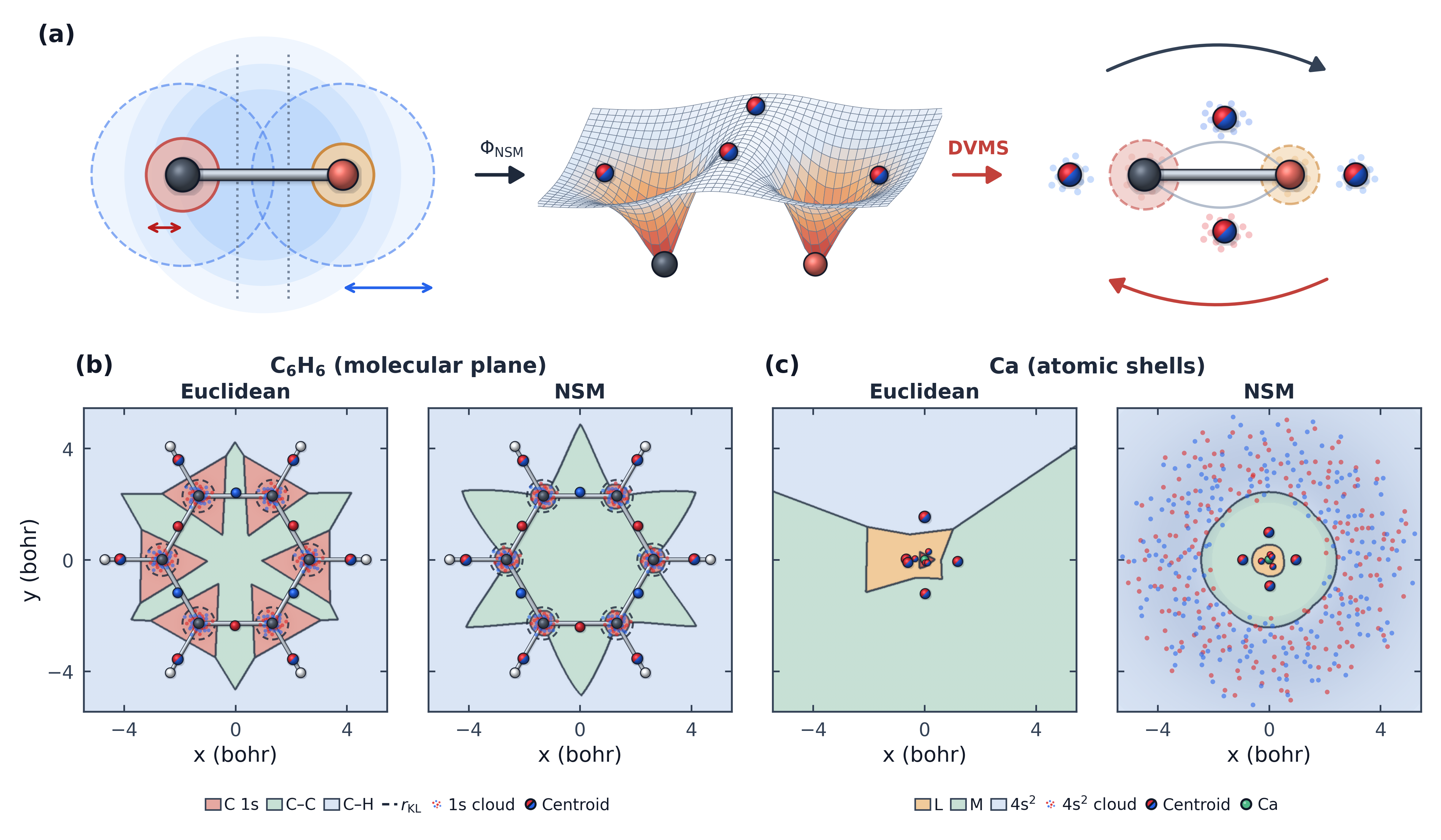}
  \caption{\textbf{Geometric construction of the nuclear-scale metric (NSM) and comparison of real-space Voronoi partitions.} \textbf{a}, Three-stage schematic of NSM-DVMS for a heteronuclear diatomic molecule (large spheres, nuclei; small split red--blue spheres, paired $\uparrow\downarrow$ electron coordinates or centroids): spatial scale disparity between compact cores (red/orange circles) and diffuse valence shells (blue dashed circles) with flat Euclidean bisectors (dotted lines, left); nonlinear geometric embedding manifold induced by $\Phi_{\mathrm{NSM}}$, where near-nuclear logarithmic radial depth forms orthogonal core wells transitioning smoothly into a shared scale-invariant valence plateau (middle); and the self-consistent DVMS tiling loop (curved arrows) coupling $|\Psi|^2$ sampling (faint dots) with closed-form centroid updates (right). \textbf{b}, Two-dimensional single-electron Voronoi slices in the molecular plane of benzene ($\mathrm{C}_6\mathrm{H}_6$, RHF/cc-pVTZ) under Euclidean (left) and NSM (right) metrics, showing C $1s$ core cells (red), aromatic C--C cells (teal), C--H cells (blue), sampled $1s$ positions, and the reference EDF core boundary $r_{\mathrm{KL}} = 0.58$~bohr (dashed circles). \textbf{c}, Two-dimensional nuclear cross-sections of atomic Ca (BCCD/cc-pVTZ) under Euclidean (left) and NSM (right) metrics, showing L-shell (orange), M-shell (green), and $4s^2$ (blue) Voronoi cells, electron centroids (split red--blue spheres), the Ca nucleus (green sphere), and sampled $4s^2$ electron positions (red and blue dots for spin $\uparrow$ and $\downarrow$).}
  \label{fig:1}
\end{figure}

To separate compact cores from diffuse valence shells, NSM embeds each three-dimensional electron coordinate $\mathbf{r}$ into a $(1 + 5M)$-dimensional geometric space for $M \ge 2$ nuclei (reducing to $5$ dimensions for a single atom, $M = 1$) via a nonlinear map $\Phi_{\mathrm{NSM}}(\mathbf{r})$ (Methods, Equations~\eqref{eq:nsm_weights}--\eqref{eq:nsm_embed}). Near each nucleus, $\Phi_{\mathrm{NSM}}$ allocates the excess logarithmic radial depth to an orthogonal core channel $d_A$ dedicated to that nucleus, forming mutually orthogonal deep core wells (Fig.~\ref{fig:1}a). As an electron moves out of the core into covalent bonding and outer molecular regions, every core channel decays smoothly to zero, and the metric transitions to a scale-invariant valence space governed by nuclear-distance ratios and basin directions. This construction preserves closed-form centroid updates and same-spin permutation equivariance in the embedding space while preventing flat-space linear bisectors from slicing between atomic cores and valence regions.

Two-dimensional single-electron Voronoi slices illustrate how NSM corrects Euclidean partitioning artifacts in benzene and atomic calcium (Fig.~\ref{fig:1}b, c). In the molecular plane of benzene ($\mathrm{C}_6\mathrm{H}_6$, restricted Hartree--Fock (RHF)/cc-pVTZ), Euclidean carbon $1s$ core cells spill past the $1s$ electron cloud into the neighboring aromatic C--C and C--H bonding regions. Under NSM, all six core cells contract into compact circular domains enveloping the $1s$ clouds, with boundaries closely matching the optimal K/L core boundary $r_{\mathrm{KL}} = 0.58$~bohr from independent EDF analysis, preserving the aromatic valence ring (Fig.~\ref{fig:1}b). In a nuclear cross-section of the period-4 closed-shell calcium atom (Ca, Brueckner coupled-cluster doubles (BCCD)/cc-pVTZ), linear three-dimensional averaging in the Euclidean metric collapses the diffuse $4s^2$ outer shell into off-center directional centroids and distorts the M-shell cells outward. NSM-DVMS preserves the tetrahedral centroid arrangement of the inner L and M shells while yielding an isotropic concentric $4s^2$ outer shell (Fig.~\ref{fig:1}c).

\subsection{NSM-DVMS in main-group and aromatic molecules}

\begin{figure}[htbp]
  \centering
  \includegraphics[width=\textwidth]{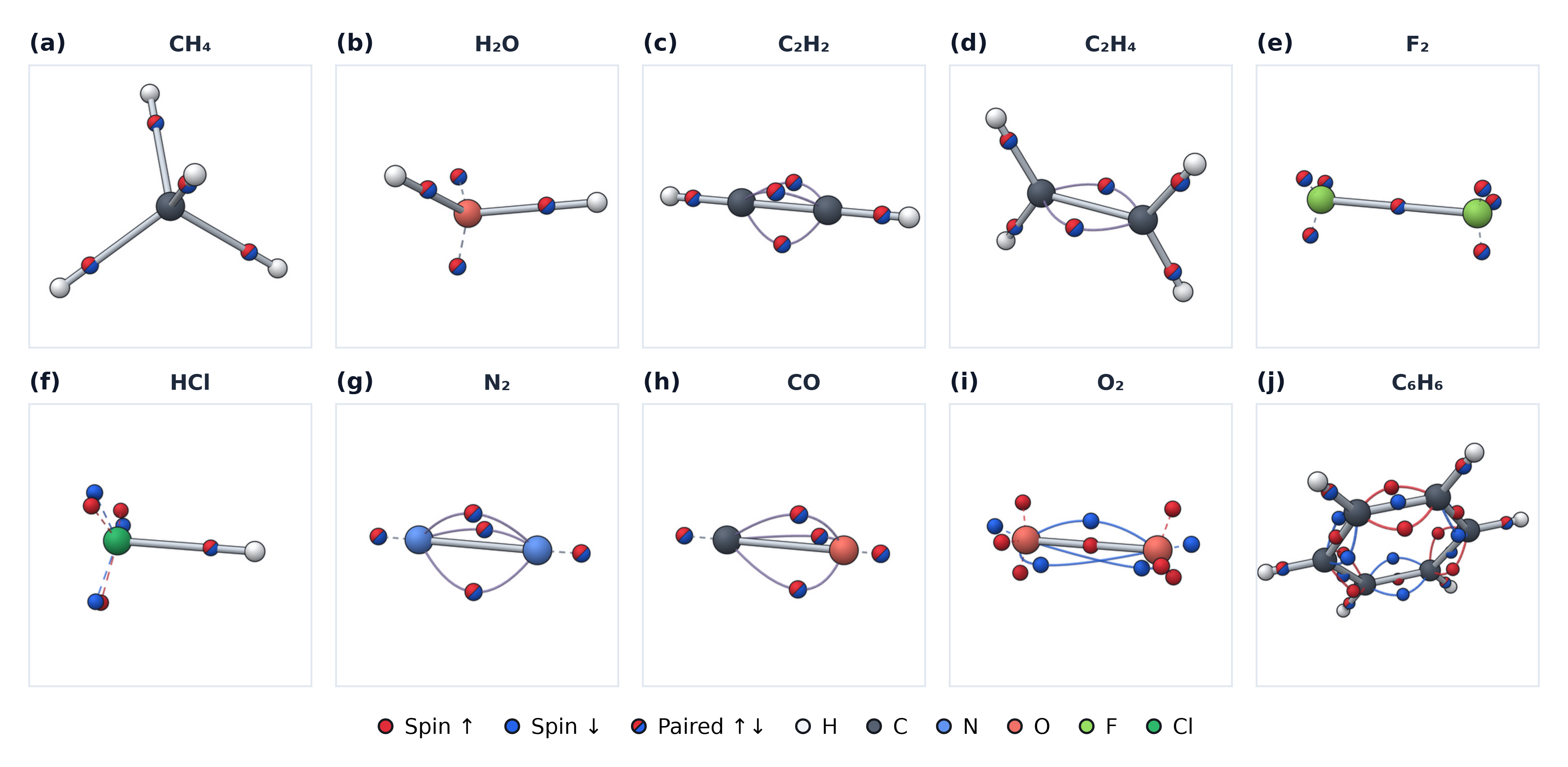}
  \caption{\textbf{Three-dimensional real-space electron arrangements of ten main-group and aromatic molecules reconstructed by NSM-DVMS (all-electron cc-pVTZ).} Spheres denote folded real-space valence electron centroids (red, spin $\uparrow$; blue, spin $\downarrow$; split red--blue, co-located paired $\uparrow\downarrow$ electrons), and nuclei follow standard CPK coloring. Concentric heavy-atom $1s$ cores (and the compact Cl L shell in HCl) are omitted for clarity; multiple bonds are guided by curved arcs and lone pairs by dashed nucleus--centroid lines. \textbf{a}, $\mathrm{CH}_4$ (RHF). \textbf{b}, $\mathrm{H}_2\mathrm{O}$ (RHF). \textbf{c}, $\mathrm{C}_2\mathrm{H}_2$ (RHF). \textbf{d}, $\mathrm{C}_2\mathrm{H}_4$ (RHF). \textbf{e}, $\mathrm{F}_2$ (RHF). \textbf{f}, HCl (RHF). \textbf{g}, $\mathrm{N}_2$ (complete active space self-consistent field, CASSCF(10,8)). \textbf{h}, CO (CASSCF(10,8)). \textbf{i}, Triplet $\mathrm{O}_2$ ($^3\Sigma_g^-$, CASSCF(12,8)). \textbf{j}, $\mathrm{C}_6\mathrm{H}_6$ (CASSCF(6,6)).}
  \label{fig:2}
\end{figure}

We validated NSM-DVMS across ten prototypical main-group and aromatic molecules (Fig.~\ref{fig:2}; Supplementary Table~\ref{tab:S3}). Whereas the flat Euclidean metric exhibits substantial cross-atomic core--valence mismatch ($f_{\mathrm{mis}} = 0.6$--$8.8\%$ in small molecules and $26.9$--$28.6\%$ in benzene, reducing K-shell purity to $67.9$--$87.9\%$), NSM reduces $f_{\mathrm{mis}}$ to $\le 0.012\%$ ($0.000\%$ in most systems) and raises K-shell purity to $96.1$--$98.6\%$ while preserving all-electron valence motifs.

For closed-shell single- and multiple-bond benchmarks, the all-electron real-space valence arrangements from NSM-DVMS agree with classical chemical bonding models (Fig.~\ref{fig:2}a--h). $\mathrm{CH}_4$ displays four tetrahedrally arranged bonding pairs, and $\mathrm{H}_2\mathrm{O}$ adopts a distorted tetrahedral valence-shell electron-pair repulsion (VSEPR) arrangement with two bonding pairs and two lone pairs. $\mathrm{F}_2$ comprises a central single bond flanked by three staggered lone pairs on each fluorine atom, while in the period-3 molecule HCl, NSM-DVMS separates the compact Cl K/L inner shells from a chlorine-polarized H--Cl single bond and three chlorine lone pairs. For unsaturated hydrocarbons, $\mathrm{C}_2\mathrm{H}_2$ and $\mathrm{C}_2\mathrm{H}_4$ form off-axis triple and out-of-plane double bent bonds, respectively. At the complete active space self-consistent field (CASSCF(10,8), denoting 10 active electrons in 8 active orbitals)/cc-pVTZ level, isoelectronic $\mathrm{N}_2$ and CO both display three bent bonding pairs and one axial lone pair at each terminus (Fig.~\ref{fig:2}g, h). Owing to the higher electronegativity of oxygen, the bonding centroids of CO shift toward oxygen and the oxygen lone pair sits closer to its nucleus (Supplementary Note~\ref{note:S3}).

In open-shell and conjugated aromatic benchmarks previously studied with Euclidean DVMS, NSM-DVMS preserves correlated valence motifs without core--valence mixing (Fig.~\ref{fig:2}i, j). Here we define the real-space bond order (BO) as half the total number of spin-resolved valence centroids lying within the internuclear bonding slab (Supplementary Note~\ref{note:S2_1}). At the full-valence spin-pure CASSCF(12,8) level, triplet $\mathrm{O}_2$ converges to the spin-separated Linnett double-quartet configuration:\cite{linnett1961,liu2016} the majority spin ($\uparrow$) forms one on-axis single bond and six outer non-bonding electrons in a staggered $D_{3d}$ arrangement, whereas the minority spin ($\downarrow$) forms three off-axis bonding paths and two axial lone-pair electrons, giving $\mathrm{BO} = 2.0$ (robust across active-space and correlation levels; Supplementary Table~\ref{tab:S3}). For the 42-electron benzene molecule $\mathrm{C}_6\mathrm{H}_6$ at the CASSCF(6,6) level, NSM-DVMS yields the correlated Kekul{\'e} arrangement, with opposite spins occupying complementary alternating single- and bent-double-bond sublattices\cite{liu2020} (Supplementary Table~\ref{tab:S3}).

\subsection{\texorpdfstring{$4s$}{4s} outer-shell reconstruction, correlation-driven contraction, and multiscale polar bonding}

\begin{figure}[htbp]
  \centering
  \includegraphics[width=0.92\textwidth]{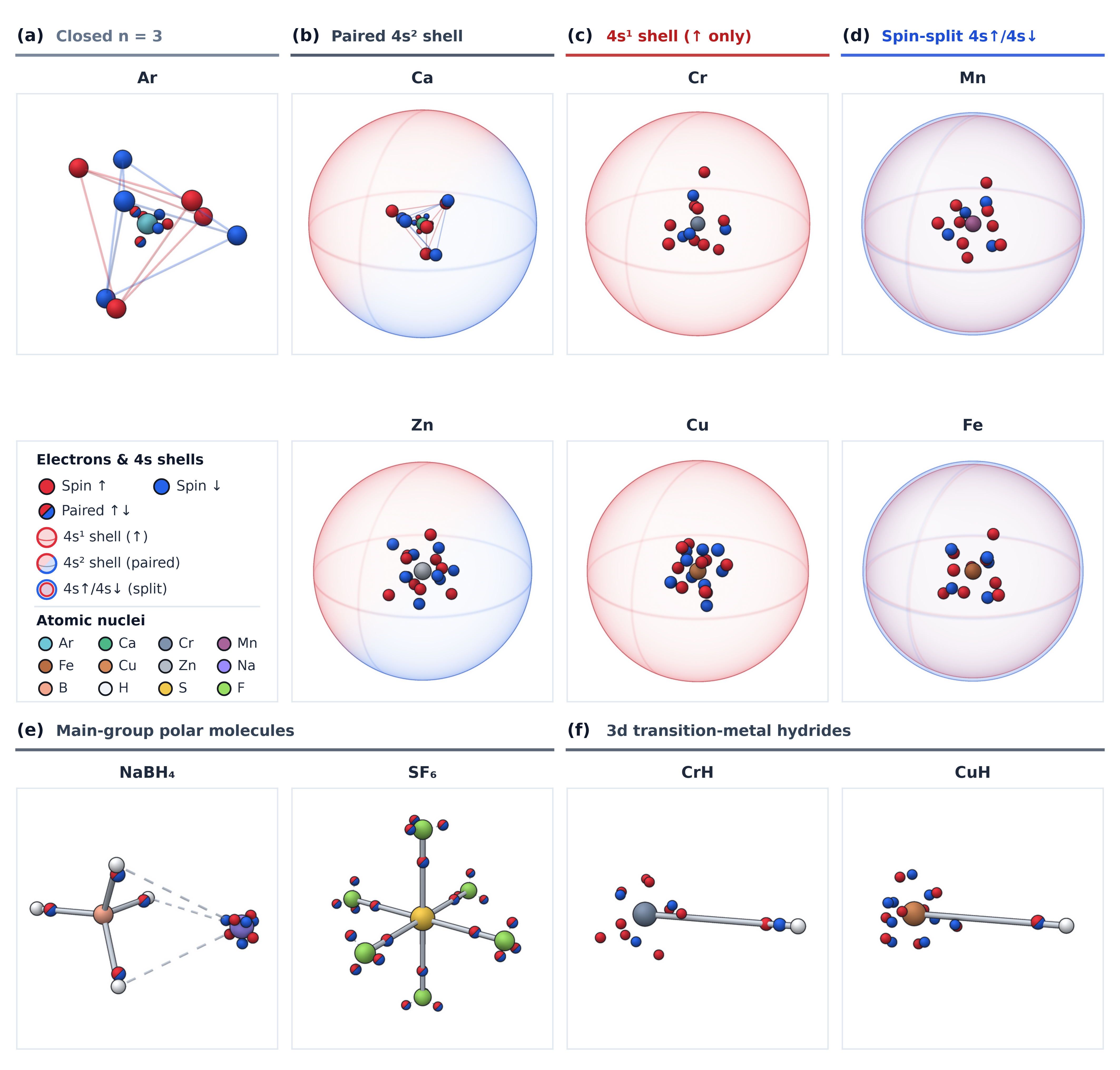}
  \caption{\textbf{Three-dimensional real-space reconstructions of eleven multi-shell atoms and multiscale polar molecules by NSM-DVMS.} Red, blue, and split red--blue spheres denote spin-$\uparrow$, spin-$\downarrow$, and paired $\uparrow\downarrow$ folded electron centroids; translucent frosted spheres represent isotropic $4s^1$ (red), spin-paired $4s^2$ (split red--blue), or concentric $4s\uparrow$ and $4s\downarrow$ outer shells. Nuclei follow CPK coloring. Concentric $1s$ cores---and compact L shells ($2s^2 2p^6$) of Cr--Zn and S---are omitted for clarity; for Cr--Zn, CrH, and CuH, all $n = 3$ M-shell centroids ($3s^2 3p^6 3d^n$) are shown. \textbf{a}, Closed $n = 3$ atom Ar (BCCD). \textbf{b}, Spin-paired $4s^2$ atoms: Ca (BCCD, $3d^0 4s^2$) and Zn (BCCD, $3d^{10} 4s^2$). \textbf{c}, Unpaired $4s^1$ ($\uparrow$) atoms: Cr (unrestricted BCCD, U-BCCD, $3d^5 4s^1$) and Cu (U-BCCD, $3d^{10} 4s^1$). \textbf{d}, Spin-split $4s\uparrow$/$4s\downarrow$ atoms: Mn (U-BCCD, $^6\mathrm{S}$) and Fe (U-BCCD, $^5\mathrm{D}$). \textbf{e}, Main-group polar molecules: $\mathrm{NaBH}_4$ (BCCD; dashed lines mark $\mathrm{Na}\cdots\mathrm{H}_{\mathrm{b}}$ bridging interactions) and $\mathrm{SF}_6$ (RHF, $O_h$). \textbf{f}, $3d$ transition-metal hydrides: open-shell CrH (U-BCCD) and closed-shell CuH (CASSCF(12,12)).}
  \label{fig:3}
\end{figure}

In multi-shell main-group atoms, $3d$ transition metals, and their polar molecules, spatial scales span nearly two orders of magnitude between tightly bound $1s$ cores (mean nuclear distance $r \sim 0.04$--$0.07$~bohr) and diffuse $4s$ outer shells (log-geometric radius $r_g \sim 2.7$--$4.0$~bohr; defined in Methods) or valence bonding regions. We therefore applied all-electron cc-pVTZ NSM-DVMS to seven multi-shell atoms (Ar, Ca, Cr, Mn, Fe, Cu, and Zn) and four multiscale polar molecules ($\mathrm{NaBH}_4$, CrH, CuH, and $\mathrm{SF}_6$) (Fig.~\ref{fig:3}; Supplementary Tables~\ref{tab:S4a}--\ref{tab:S4c}).

Across multi-shell main-group atoms and $3d$ transition metals, NSM-DVMS separates concentric atomic shells and measures radial correlation effects (Fig.~\ref{fig:3}a--d). In closed-shell Ar (BCCD), NSM separates the K, L, and M shells and yields opposite-spin M-shell tetrahedra staggered around the compact L-shell tetrahedron (Fig.~\ref{fig:3}a). In period-4 Ca ($^1\mathrm{S}$) and the $3d$ transition metals Cr ($^7\mathrm{S}$, $3d^5 4s^1$), Mn ($^6\mathrm{S}$, $3d^5 4s^2$), Fe ($^5\mathrm{D}$, $3d^6 4s^2$), Cu ($^2\mathrm{S}$, $3d^{10} 4s^1$), and Zn ($^1\mathrm{S}$, $3d^{10} 4s^2$), linear three-dimensional averaging in Euclidean DVMS collapses diffuse $4s$ tiles into off-center directional centroids (centroid norm $|r| = 1.54$--$1.64$~bohr in Ca; Fig.~\ref{fig:1}c). By contrast, NSM separates the compact K ($1s$), L ($2s^2 2p^6$), and M ($n = 3$) inner shells from an isotropic $4s$ outer shell (Fig.~\ref{fig:3}b--d; Supplementary Fig.~\ref{fig:S1}b). In real space, the $3s$, $3p$, and $3d$ electrons share a single principal M-shell radial peak between $r_{\mathrm{LM}}$ and $r_{\mathrm{MN}}$ (Supplementary Fig.~\ref{fig:S1}b); accordingly, Fig.~\ref{fig:3}b--d displays all M-shell centroids jointly---$3s^2 3p^6 3d^5$ in Cr and Mn ($9\uparrow, 4\downarrow$), $3s^2 3p^6 3d^6$ in Fe ($9\uparrow, 5\downarrow$), and $3s^2 3p^6 3d^{10}$ in Cu and Zn ($9\uparrow, 9\downarrow$)---packed as compact polyhedra inside the diffuse $4s$ sphere. Conditioned on Pauli-confined inner shells, the outer $4s$ tile is unimodal rather than exhibiting the three radial nodes of a canonical $4s$ orbital (Supplementary Fig.~\ref{fig:S1}a). In high-spin Mn ($^6\mathrm{S}$, $L = 0$) and open-shell Fe ($^5\mathrm{D}$), exchange with the high-spin $3d$ shell splits the $4s^2$ shell into two concentric spheres, placing majority-spin $4s\uparrow$ ($r_g = 3.07$~bohr in Mn; $2.96$~bohr in Fe) $0.08$--$0.09$~bohr inward of minority-spin $4s\downarrow$ ($r_g = 3.15$~bohr in Mn; $3.05$~bohr in Fe; Fig.~\ref{fig:3}d). In closed-shell Zn ($^1\mathrm{S}$, $3d^{10} 4s^2$), where the $3d$ shell is filled, NSM-DVMS recovers a single spin-paired $4s^2$ sphere ($r_g = 2.68$ and $2.67$~bohr; Fig.~\ref{fig:3}b), consistent with the disappearance of $3d$--$4s$ exchange splitting. Comparing Hartree--Fock (HF) and correlated BCCD/unrestricted BCCD (U-BCCD) wavefunctions further reveals systematic radial contraction of the period-4 $4s$ shell by $0.6$--$5.6\%$ upon including dynamic correlation: $r_g$ contracts from $3.991/3.999$ to $3.867/3.857$~bohr in Ca, from $3.613$ to $3.536$~bohr in Cr, from $3.086/3.342$ to $3.069/3.154$~bohr in Mn, from $3.002/3.189$ to $2.961/3.049$~bohr in Fe, from $3.163$ to $3.039$~bohr in Cu, and from $2.757/2.750$ to $2.676/2.671$~bohr in Zn. Crucially, the metric-free outermost-electron order statistic $r_{\max} = \max_i r_i$, sampled from the same unconstrained $|\Psi|^2$ ensembles without any metric or Voronoi partition, reproduces both the unimodal $4s$ shell and this correlation-driven contraction across all six period-4 atoms (matching NSM $r_g$ to within $0.002$--$0.06$~bohr; Supplementary Table~\ref{tab:S4b}). This real-space contraction is consistent with mean-field overestimation of inner-shell screening, where dynamic correlation allows $4s$ electrons to avoid inner $3p$/$3d$ electrons (and the paired $4s$ electron) more effectively, increasing the effective nuclear charge and tightening the outer shell.

In polar molecules containing period-3 and period-4 multi-shell atoms, NSM-DVMS separates compact inner shells from polarized valence bonds across length scales (Fig.~\ref{fig:3}e, f). In $\mathrm{Na}^+[\mathrm{BH}_4]^-$ (BCCD), the compact Na $1s$ core and tetrahedral Na L shell ($0.47$--$0.52$~bohr from the Na nucleus) separate from the four hydrogen-polarized B--H bonding pairs. The terminal B--H$_{\mathrm{t}}$ centroid sits at $78.7\%$ of the bond length, whereas the three bridging B--H$_{\mathrm{b}}$ pairs facing $\mathrm{Na}^+$ polarize further to $83.5\%$, reflecting enhanced hydridic polarization toward the bridging hydrogens near $\mathrm{Na}^+$ (Fig.~\ref{fig:3}e; Supplementary Table~\ref{tab:S4c}). In the open-shell hydride CrH ($X\,{^6\Sigma^+}$, $3d^5\sigma^2$; U-BCCD), NSM-DVMS resolves both the asymmetric high-spin Cr M shell ($9\uparrow$ versus $4\downarrow$ electrons) and a strongly hydridic, spin-polarized Cr--H bonding pair, with exchange to the $3d^5\uparrow$ shell pulling the majority-spin electron inward toward Cr ($79.4\%$ along $\mathrm{Cr}\to\mathrm{H}$) relative to minority-spin ($88.5\%$, separated by $0.28$~bohr; Fig.~\ref{fig:3}f). By contrast, in closed-shell CuH ($^1\Sigma^+$), CASSCF(12,12) yields a compact 18-electron M shell ($3s^2 3p^6 3d^{10}$) around Cu together with a spin-paired Cu--H bonding pair shifted toward hydrogen, matching its polar-covalent Cu$^{\delta+}$--H$^{\delta-}$ character (Fig.~\ref{fig:3}f; Supplementary Table~\ref{tab:S4a}). In the 70-electron octahedral molecule $\mathrm{SF}_6$ ($O_h$, RHF), NSM-DVMS separates the compact S K/L inner shells, six fluorine-polarized S--F bonding pairs along the octahedral axes, and 18 fluorine lone pairs (Fig.~\ref{fig:3}e), consistent with charge-polarized hypervalent bonding models.\cite{reed1990,magnusson1990,noury2002}

\subsection{Local resolution of inversion-symmetric core-hole states and spin-fractional bond order}

Core ionization of homonuclear diatomics poses the classic core-hole localization paradox: the $D_{\infty h}$ inversion-symmetric eigenstates of $\mathrm{N}_2^+$ ($1s^{-1}$) ($\Psi_g = {^2\Sigma_g^+}$ and $\Psi_u = {^2\Sigma_u^+}$) carry zero net dipole moment, yet high-resolution XPS implies ${\sim}10$~eV of core-hole screening relaxation relative to frozen-orbital estimates and valence behavior resembling the isoelectronic heteronuclear ion $\mathrm{NO}^+$ with a localized core hole.\cite{snyder1971,bagus1972,broer1981,hergenhahn2001,rolles2005,schoffler2008} To extract localized core-hole screening from inversion-symmetric eigenstates, we formulated two-cell NSM-DVMS (Methods and Supplementary Note~\ref{note:S4}). Partitioning $|\Psi|^2$ with an inversion-conjugate centroid pair $\{\mathbf{C}_+, \mathbf{C}_- = i(\mathbf{C}_+)\}$ yields mirror-symmetric cells $V_+$ and $V_-$ that carry equivalent localized core-hole configurations and agree with reference EDF core purities to within $0.2\%$ across all wavefunction levels (Supplementary Table~\ref{tab:S5a}).

\begin{figure}[htbp]
  \centering
  \includegraphics[width=\textwidth]{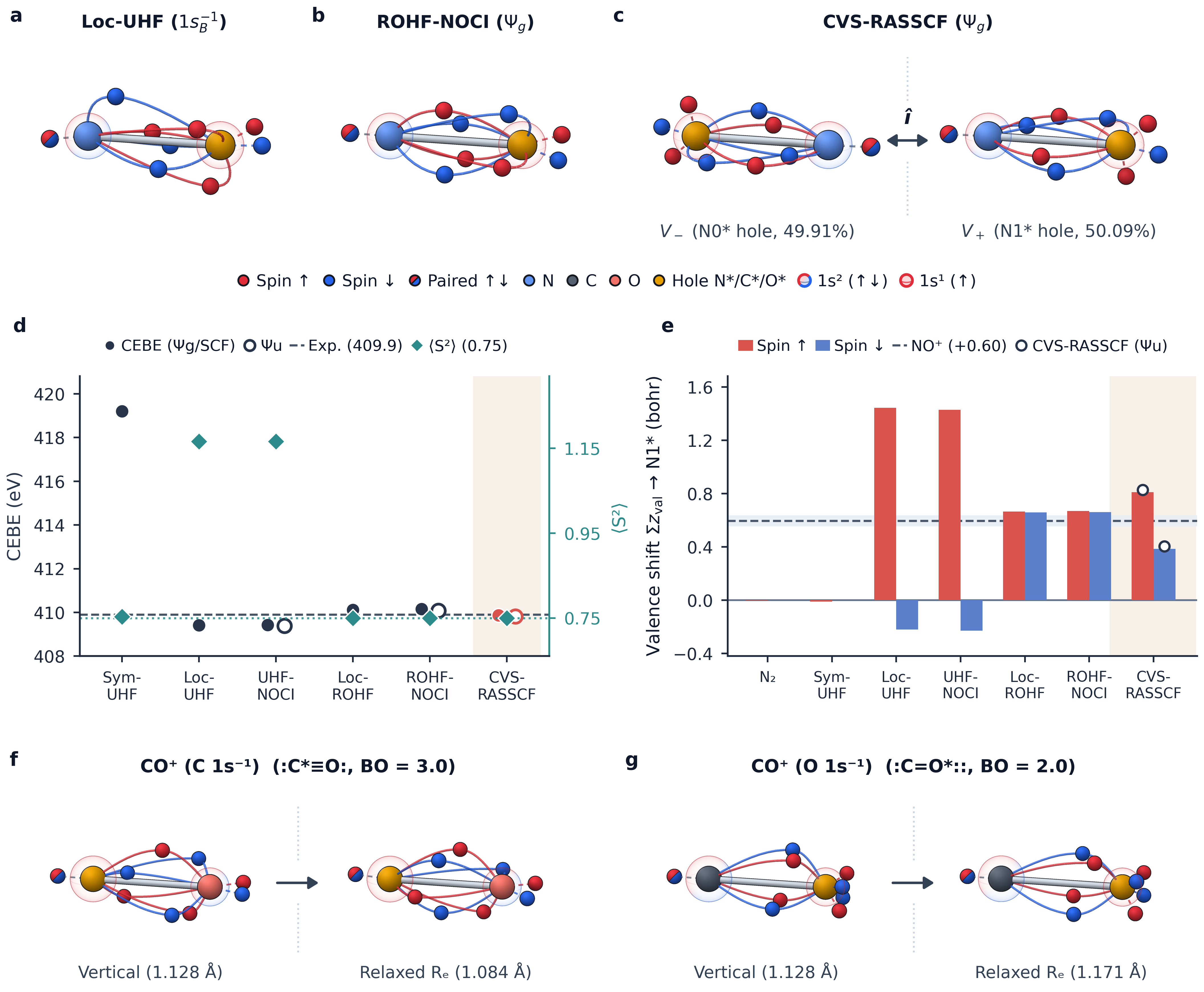}
  \caption{\textbf{Real-space resolution of $\mathrm{N}_2^+$ ($1s^{-1}$) core-hole localization and site-selective bond reorganization in $\mathrm{CO}^+$ by NSM-DVMS (all-electron cc-pCVTZ).} \textbf{a--c}, Folded three-dimensional valence arrangements of $\mathrm{N}_2^+$ ($1s^{-1}$) at the vertical bond length ($R_{\mathrm{NN}} = 1.098$~\AA) from Loc-UHF, spin-pure ROHF-NOCI ($\Psi_g$), and multireference CVS-RASSCF ($\Psi_g$; conjugate two-cell branches $V_- \leftrightarrow i \leftrightarrow V_+$). Gold spheres mark core-ionized nuclei ($\mathrm{N}^*$/$\mathrm{C}^*$/$\mathrm{O}^*$), frosted shells denote $1s^2$ ($\uparrow\downarrow$) and $1s^1$ ($\uparrow$) cores, red and blue spheres denote spin-$\uparrow$ and spin-$\downarrow$ valence centroids, and un-ionized nuclei follow CPK coloring. \textbf{d}, Core-electron binding energies (CEBE, left axis; dashed line, experiment at $409.9$~eV) and spin expectation values $\langle S^2 \rangle$ (right axis; dotted line, doublet $0.75$) across $\mathrm{N}_2^+$ wavefunctions. \textbf{e}, Spin-resolved axial valence-centroid sums $\Sigma z_{\mathrm{val},\sigma} = \sum_{j \in \mathrm{val},\sigma} z_j$ ($\sigma = \uparrow, \downarrow$) in the canonical N1$^*$ branch ($+z$ toward N1$^*$ from the internuclear midpoint). The dashed line marks the single-spin value for closed-shell $\mathrm{NO}^+$ (RASSCF, $+0.60$~bohr), and open circles indicate CVS-RASSCF ($\Psi_u$). \textbf{f, g}, Three-dimensional bonding arrangements, drawn to scale, of $\mathrm{CO}^+$ following $\mathrm{C}\ 1s^{-1}$ (\textbf{f}) and $\mathrm{O}\ 1s^{-1}$ (\textbf{g}) ionization (CVS-RASSCF), relaxing from $1.128$~\AA\ to $R_{\mathrm{e}} = 1.084$~\AA\ and $1.171$~\AA.}
  \label{fig:4}
\end{figure}

Using the cc-pCVTZ basis set, we applied NSM-DVMS to separate the contributions of orbital relaxation, spin purity, and core--valence exchange to real-space screening in $\mathrm{N}_2^+$ ($1s^{-1}$) (Fig.~\ref{fig:4}a--e). To quantify valence screening displacement, we place the origin at the internuclear midpoint with $+z$ pointing from the un-ionized nucleus toward the core-hole nucleus N1$^*$, and define the axial centroid sum of all valence electrons in spin channel $\sigma$ ($\sigma = \uparrow, \downarrow$) as $\Sigma z_{\mathrm{val},\sigma} = \sum_{j \in \mathrm{val},\sigma} z_j$ (positive values indicate net valence shift toward N1$^*$), with total shift $\Sigma z_{\mathrm{val,tot}} = \Sigma z_{\mathrm{val},\uparrow} + \Sigma z_{\mathrm{val},\downarrow}$. Delocalized single-determinant symmetric unrestricted Hartree--Fock (Sym-UHF, $1\sigma_g^{-1}$) lacks local orbital relaxation, overestimating the core-electron binding energy ($\mathrm{CEBE} = 419.21$~eV) by nearly $10$~eV with $\Sigma z_{\mathrm{val,tot}} \approx 0$. Allowing orbital localization in localized UHF (Loc-UHF) and its inversion-projected non-orthogonal configuration interaction (NOCI; UHF-NOCI) recovers both the CEBE ($409.41$ and $409.43$~eV) and total valence screening ($\Sigma z_{\mathrm{val,tot}} = +1.20$--$1.22$~bohr), but spin contamination ($\langle S^2 \rangle = 1.17$) induces unphysical opposite polarization between spin channels ($\Sigma z_{\mathrm{val},\uparrow} = +1.43$~bohr, $\Sigma z_{\mathrm{val},\downarrow} = -0.23$~bohr; Fig.~\ref{fig:4}a, d, e). Restricted open-shell Hartree--Fock (Loc-ROHF) and ROHF-NOCI restore spin purity ($\langle S^2 \rangle = 0.75$) and distribute the screening almost evenly between channels ($+0.67$~bohr for $\uparrow$ and $+0.66$~bohr for $\downarrow$, $+1.33$~bohr total). Although this total shift exceeds the closed-shell isoelectronic reference $\mathrm{NO}^+$ ($+0.60$~bohr per spin, $+1.20$~bohr total), the valence geometry stays close to $\mathrm{NO}^+$ (valence centroid root-mean-square deviation $\mathrm{RMSD} = 0.068$~bohr, polarized triple bond, $\mathrm{BO} = 3.0$; Fig.~\ref{fig:4}b, e). However, ROHF freezes valence spin-polarization degrees of freedom and thereby masks spin differentiation driven by core--valence exchange.

In the multireference core--valence-separated restricted active space self-consistent field (CVS-RASSCF) eigenstates, which preserve both $D_{\infty h}$ symmetry and spin purity ($\langle S^2 \rangle = 0.75$), the computed CEBEs ($\Psi_g$: $409.86$~eV; $\Psi_u$: $409.82$~eV) lie within $0.1$~eV of experiment ($409.9$~eV), while the computed $g$--$u$ splitting ($+40.9$~meV) recovers the experimental sign but underestimates the measured splitting (${\sim}97$~meV). On these eigenstates, two-cell NSM-DVMS partitions the globally symmetric probability density into two equal-weight cells related by inversion, each containing a localized core hole (Fig.~\ref{fig:4}c). Global inversion symmetry and local core-hole relaxation thus coexist as mirror-conjugate branches. Within each branch, the two spin channels undergo distinct bonding reorganizations. Although total electrostatic valence screening ($\Sigma z_{\mathrm{val,tot}} = +1.197$~bohr) matches closed-shell $\mathrm{NO}^+$ ($+1.20$~bohr), the unpaired $1s\uparrow$ electron on $\mathrm{N}^*$ perturbs the valence shell through same-spin exchange, shifting majority-spin ($\uparrow$) valence electrons further toward $\mathrm{N}^*$ and creating a $+0.425$~bohr spin splitting ($\Sigma z_{\mathrm{val},\uparrow} = +0.811$~bohr, $\Sigma z_{\mathrm{val},\downarrow} = +0.386$~bohr; $+0.424$~bohr for $\Psi_u$). This spin-selective interaction alters the bonding topology: the minority-spin ($\downarrow$) channel retains an $\mathrm{NO}^+$-like polarized triple bond (three bonding electrons and one axial non-bonding electron at each end), whereas one bonding electron in the majority-spin ($\uparrow$) channel shifts onto $\mathrm{N}^*$ as an extra non-bonding electron (reorganizing into two bonding electrons, two non-bonding electrons on $\mathrm{N}^*$, and one axial non-bonding electron on the un-ionized N). Thus, while preserving the same total valence screening as $\mathrm{NO}^+$, core--valence exchange in $\mathrm{N}_2^+$ ($1s^{-1}$) selectively reorganizes one spin channel to yield a spin-fractional bond order, $\mathrm{BO} = 2.5$ ($\uparrow 2$, $\downarrow 3$) (reproduced across independent random initializations, active-space, and basis-set checks; Supplementary Figs.~\ref{fig:S2}, \ref{fig:S3} and Supplementary Table~\ref{tab:S5d}). Unlike ground-state spin-differentiated bonding in open-shell diradicals such as triplet $\mathrm{O}_2$ (Linnett double quartet), this fractional bond order arises from core--valence exchange acting on a closed-shell parent molecule.

To test core-hole-induced bond reorganization further, we computed NSM-DVMS structures for heteronuclear CO with $+z$ directed along $\mathrm{C} \to \mathrm{O}$ (Fig.~\ref{fig:4}f, g). In neutral CO (RASSCF/cc-pCVTZ), NSM-DVMS sampling yields an oxygen-polarized triple-bond configuration ($\mathrm{BO} = 3.0$; Supplementary Note~\ref{note:S3}). Upon carbon $1s$ ionization, the increased effective nuclear charge on carbon draws the oxygen-polarized valence electrons back toward carbon ($\Delta \Sigma z_{\mathrm{val,tot}} = -1.027$~bohr), retaining a triple-bond arrangement ($\mathrm{{:}C^*{\equiv}O{:}}$, $\mathrm{BO} = 3.0$; Fig.~\ref{fig:4}f). The one-dimensional potential energy curve yields a bond-length contraction of $\Delta R_{\mathrm{e}} = -5.05$~pm from the neutral value ($1.1346$~\AA) to $1.0841$~\AA\ (harmonic frequency $\omega_{\mathrm{e}} = 2459\ \mathrm{cm}^{-1}$), compared with high-resolution XPS vibrational fine-structure measurements ($-5.14$~pm, $2479\ \mathrm{cm}^{-1}$).\cite{matsumoto2006} Conversely, oxygen $1s$ ionization polarizes valence electrons further toward $\mathrm{O}^*$ ($\Delta \Sigma z_{\mathrm{val,tot}} = +1.292$~bohr), converting one bonding pair into an oxygen lone pair and reducing the bond order to a polar double bond ($\mathrm{{:}C{=}O^*{:}{:}}$, $\mathrm{BO} = 2.0$; Fig.~\ref{fig:4}g). Correspondingly, the equilibrium bond length elongates by $\Delta R_{\mathrm{e}} = +3.69$~pm to $1.1715$~\AA\ ($\omega_{\mathrm{e}} = 1855\ \mathrm{cm}^{-1}$; experiment, $+3.70$~pm and $1864\ \mathrm{cm}^{-1}$).\cite{matsumoto2006}

At their respective relaxed equilibrium bond lengths $R_{\mathrm{e}}$, all three isoelectronic core-hole states retain the same bonding topologies and core--valence exchange splitting directions (Fig.~\ref{fig:4}f, g; Supplementary Fig.~\ref{fig:S4} and Supplementary Tables~\ref{tab:S5a}--\ref{tab:S5c}). Specifically, $\mathrm{N}_2^+$ ($1s^{-1}$) contracts to $R_{\mathrm{e}} = 1.0826$~\AA\ ($\Delta R_{\mathrm{e}} = -2.30$~pm; experiment, $-1.80$~pm\cite{ehara2006}), while the valence arrangements of $\mathrm{CO}^+$ ($\mathrm{C}\ 1s^{-1}$) and $\mathrm{CO}^+$ ($\mathrm{O}\ 1s^{-1}$) match their closed-shell $Z+1$ counterparts $\mathrm{NO}^+$ and $\mathrm{CF}^+$ (total RMSDs of $0.129$ and $0.101$~bohr, respectively). Across all three 13-electron core-hole states, bond relaxation reflects the balance between increased effective nuclear charge (the $Z+1$ electrostatic contraction\cite{jolly1970}) and bond-order changes associated with charge redistribution and core--valence exchange with the unpaired $1s\uparrow$ electron. In heteronuclear $\mathrm{CO}^+$, the electronegativity difference between carbon and oxygen places $\mathrm{C}\ 1s^{-1}$ in the triple-bond ($\mathrm{NO}^+$-like) basin and $\mathrm{O}\ 1s^{-1}$ in the polar double-bond ($\mathrm{CF}^+$-like) basin. In $\mathrm{C}\ 1s^{-1}$, the triple-bond topology ($\mathrm{BO} = 3.0$) accompanies a $5.05$~pm bond contraction driven by the increased effective nuclear charge, whereas in $\mathrm{O}\ 1s^{-1}$ the conversion of one bonding pair into an oxygen lone pair ($\mathrm{BO} = 2.0$) accompanies a $3.69$~pm bond elongation. Homonuclear $\mathrm{N}_2^+$ lies between these limits: core--valence exchange with the unpaired $1s\uparrow$ electron shifts only the majority-spin channel to a double-bond arrangement ($\mathrm{BO} = 2.5$), corresponding to an intermediate net shortening ($\Delta R_{\mathrm{e}} = -2.30$~pm). Across the three ions, the real-space bond orders ($3.0$, $2.5$, and $2.0$) therefore follow the same ordering as both computed ($-5.05$, $-2.30$, and $+3.69$~pm) and experimental XPS ($-5.14$, $-1.80$, and $+3.70$~pm) bond-length relaxations. As a polyatomic centrosymmetric test, extending two-cell NSM-DVMS to $\mathrm{C}_2\mathrm{H}_2^+$ ($\mathrm{C}\ 1s^{-1}$, $D_{\infty h}$; CVS-CASSCF(13,12)) likewise resolves mirror-conjugate localized core holes, recovers the sign of the $g$--$u$ splitting ($+76.5$~meV), and reveals core--valence exchange spin splitting across the $\mathrm{C}{\equiv}\mathrm{C}$ triple bond ($+0.38$--$0.40$~bohr) and proximal $\mathrm{C}^*$--H bond (Supplementary Table~\ref{tab:S5e}).

\section{Discussion}

Replacing the flat Euclidean metric with a logarithmic nuclear-scale metric removes the core--valence mixing and outer-shell collapse that previously limited DVMS to light-atom valence shells. Those artifacts stem from applying linear three-dimensional averaging to Coulombic distributions that span nearly two orders of magnitude in radius. Partitioning all $N$ electrons jointly under NSM separates inner shells from unimodal $4s$ outer shells, tracks correlation-driven $4s$ contraction in period-4 atoms, and separates spin-split $4s^2$ shells in Mn and Fe (closing to spin-paired $4s^2$ in Zn) alongside spin-polarized metal--hydride bonding in CrH. Near boundaries between competing bonding topologies, core--valence exchange further lifts bonding equivalence between spin channels, producing spin-fractional bond orders.

Relative to scalar-field, domain-statistical, and localized-orbital analyses, NSM-DVMS trades higher sampling cost for simultaneous $N$-electron spatial correlation and explicit spin-channel separation directly from $|\Psi|^2$. Because finite-volume Voronoi cells partition the entire probability density rather than tracking isolated maxima as in PDA or Born-probability shell maximization,\cite{menendezherrero2022,menendezherrero2024} NSM-DVMS handles diffuse spherical shells and symmetry-adapted core-hole eigenstates without orbital localization.

Our $\mathrm{N}_2^+$ results refine the Jolly--Hendrickson $Z+1$ equivalent-core model\cite{jolly1970} for interpreting XPS vibrational shifts. Traditional $Z+1$ models treat core ionization purely as a closed-shell $+1$ nuclear-charge perturbation. In an open-shell core-hole state, however, same-spin exchange with the unpaired $1s\uparrow$ electron shifts majority- and minority-spin valence electrons asymmetrically. In systems near a boundary between competing bonding topologies, such as symmetric multiple bonds or open-shell transition-metal complexes, this exchange asymmetry may alter bonding in one spin channel and modify structural relaxation. Interpreting core-level spectra of near-degenerate states therefore requires accounting for both electrostatic screening and core--valence exchange.

Three methodological boundaries define the scope of these results. First, NSM-DVMS analyzes a supplied wavefunction without re-optimizing it, so quantitative screening shifts and splittings inherit the basis-set, active-space, correlation, and non-relativistic limits of the underlying calculation (as seen in the underestimated $g$--$u$ splitting of $\mathrm{N}_2^+$; scalar relativistic effects in heavier $3d$ metals such as Cu and Zn can also contract the $4s$ shell on a comparable scale). Second, exact linear assignment scales as $O(N^3)$ alongside all-electron wavefunction evaluation, restricting routine use to small and medium-sized molecules until approximate assignment or core--valence decoupling is introduced. Third, the inverse-square nuclear weights, spherical-shell classification threshold, and real-space bond-order criteria were validated here on compact atomic and covalently bound geometries; their robustness in weakly bound complexes, stretched bonds, and diffuse excited states requires dedicated sensitivity testing.

Extending symmetry-adapted multi-cell sampling beyond twofold inversion degeneracy to polyatomic point groups, and pairing NSM-DVMS with all-electron NN-VMC or multireference wavefunctions for larger transition-metal complexes, will test whether exchange-induced spin-differentiated bonding persists in metal--ligand covalency and multinuclear centers. Coupling the metric to time-dependent nuclear--electronic dynamics or periodic boundary conditions could further bring all-electron wavefunction tiling to ultrafast X-ray photochemistry and condensed-phase interfaces.

\section{Methods}

\subsection{Construction of the nuclear-scale metric (NSM)}

Consider a system of $M$ nuclei with Cartesian coordinates $\{\mathbf{R}_A\}_{A=1}^{M} \subset \mathbb{R}^3$. For an electron at position $\mathbf{r} \in \mathbb{R}^3$, denote its displacement from nucleus $A$ by $\mathbf{x}_A = \mathbf{r} - \mathbf{R}_A$, its electron--nucleus distance by $r_A = \|\mathbf{x}_A\|_2$, and its unit direction vector by $\widehat{\mathbf{r}}_A = \mathbf{x}_A / r_A$. We first define inverse-square nuclear-distance geometric weights and normalized basin amplitudes:
\begin{equation}
  s_A(\mathbf{r}) = r_A^{-2}, \quad
  S(\mathbf{r}) = \sum_{A=1}^{M} s_A(\mathbf{r}), \quad
  w_A(\mathbf{r}) = \frac{s_A(\mathbf{r})}{S(\mathbf{r})}, \quad
  \sigma_A(\mathbf{r}) = \sqrt{\frac{w_A(\mathbf{r})}{2}}.
  \label{eq:nsm_weights}
\end{equation}
The basin--direction vector $\mathbf{y}(\mathbf{r}) = \{\sigma_A, \sigma_A \widehat{\mathbf{r}}_A\}_{A=1}^{M}$ satisfies $\|\mathbf{y}(\mathbf{r})\|_2^2 \equiv 1$. In the single-atom limit, this normalization places the logarithmic radial scale and the two-dimensional angular degrees of freedom in a $2:1$ trace equipartition, separating concentric shells while preserving the angular repulsion geometry of lone pairs and multiple bonds.

In multicenter molecules ($M \ge 2$), core electrons are governed by the short-range scale of their host nucleus, whereas valence bonding electrons are governed jointly by neighboring nuclei. Using the ratio of the first and second elementary symmetric polynomials $e_1(s) = S$ and $e_2(s) = \sum_{1 \le A < B \le M} s_A s_B$, NSM defines a global outer scale $u_{\mathrm{out}}$ and distributes the excess logarithmic core depth $\Delta(\mathbf{r})$ that grows near a single nucleus into mutually orthogonal atomic channels $d_A$:
\begin{align}
  S_{\mathrm{out}}(\mathbf{r}) &= \frac{2 e_2(s)}{e_1(s)} = \frac{2}{S(\mathbf{r})} \sum_{1 \le A < B \le M} s_A(\mathbf{r})\, s_B(\mathbf{r}), \qquad
  u_{\mathrm{out}}(\mathbf{r}) = -\frac{1}{2} \ln S_{\mathrm{out}}(\mathbf{r}),
  \label{eq:nsm_out} \\
  \Delta(\mathbf{r}) &= \frac{1}{2} \ln \frac{S(\mathbf{r})}{S_{\mathrm{out}}(\mathbf{r})} \ge 0, \qquad
  d_A(\mathbf{r}) = \frac{w_A(\mathbf{r})}{\|w(\mathbf{r})\|_2}\, \Delta(\mathbf{r}) \quad \left(\|w\|_2 = \sqrt{\sum_{B=1}^{M} w_B^2}\right).
  \label{eq:nsm_core}
\end{align}
For multicenter molecules ($M \ge 2$), these components define the $D = 1 + 5M$-dimensional nuclear-scale embedding map (which simplifies for a single atom, $M = 1$, where no inter-nuclear core excess is needed, to $\Phi_{\mathrm{NSM}}(\mathbf{r}) = [\ln r_1, \frac{1}{\sqrt{2}}, \frac{1}{\sqrt{2}}\widehat{\mathbf{r}}_1] \in \mathbb{R}^5$):
\begin{equation}
  \Phi_{\mathrm{NSM}}(\mathbf{r}) = \left[ u_{\mathrm{out}}(\mathbf{r}),\; \{d_A(\mathbf{r})\}_{A=1}^{M},\; \{\sigma_A(\mathbf{r}),\, \sigma_A(\mathbf{r})\widehat{\mathbf{r}}_A\}_{A=1}^{M} \right] \in \mathbb{R}^{1+5M}.
  \label{eq:nsm_embed}
\end{equation}
This embedding satisfies three properties (derivations in Supplementary Note~\ref{note:S1}): (1) \textbf{Global scale invariance}: uniform coordinate scaling $(\mathbf{r}, \{\mathbf{R}_A\}) \mapsto (\lambda \mathbf{r}, \{\lambda \mathbf{R}_A\})$ shifts $u_{\mathrm{out}}$ by the additive constant $\ln \lambda$ (which cancels in pairwise differences) while leaving all remaining components unchanged. (2) \textbf{Core--valence scale decoupling}: as an electron approaches nucleus $A$ ($r_A \to 0$), $S_{\mathrm{out}} \to 2\sum_{B \ne A} s_B$ remains finite, so the logarithmic core depth $-\ln r_A$ is isolated in the orthogonal channel $d_A$ exclusive to nucleus $A$, while the map remains smooth across covalent bond midplanes without perturbing VSEPR or multiple-bond repulsion geometries. (3) \textbf{Closed-form centroids and spherical-shell fidelity}: because the embedding distance $d_{\mathrm{NSM}}(\mathbf{r}_1, \mathbf{r}_2) = \|\Phi_{\mathrm{NSM}}(\mathbf{r}_1) - \Phi_{\mathrm{NSM}}(\mathbf{r}_2)\|_2$ is the Euclidean norm in embedding space, the Fr{\'e}chet centroid\cite{frechet1948} of each electron slot $j$ reduces to the arithmetic mean (for three-dimensional visualization in Figs.~\ref{fig:2}--\ref{fig:4}, real-space centroid coordinates are evaluated as folded sample means in $\mathbb{R}^3$; Supplementary Note~\ref{note:S1_4}):
\begin{equation}
  \mathbf{C}_j = \frac{1}{W} \sum_{w=1}^{W} \Phi_{\mathrm{NSM}}(\mathbf{r}_{w,j}).
  \label{eq:nsm_centroid}
\end{equation}
For a spherically symmetric outer $ns$ shell, averaging in the embedding space decouples the logarithmic radial coordinate from the vanishing directional mean $\mathbb{E}[\widehat{\mathbf{r}}] = \mathbf{0}$ by construction. At the dominant nucleus $A^* = \arg\max_A C_{j,\mathrm{basin},A}$, the directional polarization $p_j = \|\mathbf{C}_{j,\mathrm{dir},A^*}\|_2 / C_{j,\mathrm{basin},A^*} \in [0, 1]$ and log-geometric radius $r_{g,j} = e^{C_{j,u}}$ distinguish isotropic spherical shells (empirical threshold $p_j < 0.25$) from directional electron pairs.

\subsection{NSM-DVMS sampling and computational details}

All ground-state and reference wavefunctions, exact electronic second moments $\langle \sum r^2 \rangle$, and reference EDFs\cite{cances2004,martinpendas2007,francisco2007} (evaluated analytically for each corresponding wavefunction) were computed with PySCF\cite{sun2018,sun2020} using all-electron correlation-consistent polarized valence triple-zeta (cc-pVTZ) basis sets for all main-group and transition-metal systems (H and C--F\cite{dunning1989}; Cl, S, and Ar\cite{woon1993}; Ca\cite{koput2002}; Cr--Zn\cite{balabanov2005}). Correlated wavefunctions included Brueckner coupled-cluster doubles (BCCD/unrestricted U-BCCD),\cite{handy1989,hampel1992} coupled-cluster singles and doubles (CCSD), and all-electron cc-pVTZ complete active space self-consistent field, CASSCF($n_{\mathrm{e}}, n_{\mathrm{o}}$) (denoting $n_{\mathrm{e}}$ active electrons in $n_{\mathrm{o}}$ active orbitals): CASSCF(10,8) for $\mathrm{N}_2$ and CO, full-valence CASSCF(12,8) (with expanded-virtual CASSCF(8,10), U-BCCD, and CASSCF(8,6) controls) for $\mathrm{O}_2$ ($^3\Sigma_g^-$), CASSCF(12,12) for CuH, and CASSCF(6,6) constructed from projected C $2p_z$ orbitals for $\mathrm{C}_6\mathrm{H}_6$. For BCCD/U-BCCD and CCSD wavefunctions, configuration-interaction expansions were truncated to the leading 2,000 determinants (capturing $>95.4\%$ of the wavefunction norm; Supplementary Table~\ref{tab:S2}). For a spherical core domain $\Omega$ containing $m$ same-spin core electrons (with radius set to the minimum $r_{\min}$ of the spherically averaged radial density $4\pi r^2 \rho(r)$), the electron-number distribution $p_k(\Omega)$\cite{cances2004,martinpendas2007,francisco2007} was obtained from the eigenvalues of the domain overlap matrix and served as the benchmark for spatial core localization.

We developed the PyDVMS software package to perform NSM-DVMS sampling via a cell-constrained Metropolis--Hastings (MH) algorithm.\cite{metropolis1953,hastings1970} Proposed steps leaving the current Voronoi cell are rejected at the cell boundary, while configurations are allowed to cross wavefunction nodes freely so that the stationary distribution follows $|\Psi|^2$ within the fundamental domain of the same-spin permutation group $G = S_{n_\uparrow} \times S_{n_\downarrow}$. Cell membership of each proposed configuration is determined using the exact Hungarian/Jonker--Volgenant linear assignment algorithm,\cite{kuhn1955,jonker1987} and direct comparisons against the flat Euclidean metric are run under identical sampling protocols. Production standard errors were estimated using 32-block Flyvbjerg--Petersen blocking analysis, and cross-atomic core--valence mismatch fractions $f_{\mathrm{mis}}$ were evaluated by independent linear assignment over $W = 4096$ equilibrated $|\Psi|^2$ configurations. Across the ten main-group and aromatic benchmarks, sampled all-electron second moments $\langle \sum r^2 \rangle$ deviate by less than $0.2\%$ from analytic one-particle reduced density matrix (1-RDM) references (complete convergence diagnostics and error statistics are provided in Supplementary Tables~\ref{tab:S1}--\ref{tab:S4c}).

\subsection{Core-hole wavefunctions and two-cell NSM-DVMS}

All core-ionized states ($\mathrm{N}_2^+$ and $\mathrm{CO}^+$) and isoelectronic $Z+1$ references ($\mathrm{NO}^+$ and $\mathrm{CF}^+$) were computed with the all-electron correlation-consistent polarized core--valence triple-zeta (cc-pCVTZ) basis set.\cite{woon1995} Single-reference and NOCI wavefunctions were constructed with PySCF, taking $M_S = +1/2$ by convention for doublet core-hole states. Multireference CVS-RASSCF wavefunctions (comprising eight valence active orbitals in RAS2 and six dynamic-correlation virtual orbitals in RAS3 allowing up to double excitations; for $\mathrm{N}_2^+$, $1\sigma_g$/$1\sigma_u$ were placed in RAS1 with a single core hole enforced via the highly excited state (HEXS) projection constraint, while for $\mathrm{CO}^+$ either $\mathrm{C}\ 1s$ or $\mathrm{O}\ 1s$ was locked as a single hole) were computed in OpenMolcas\cite{limanni2023} and imported into PyDVMS (Supplementary Note~\ref{note:S4_2}). For homonuclear core-hole eigenstates possessing inversion symmetry $i$, we employed inversion-coupled two-cell NSM-DVMS (two-cell NSM-DVMS): for every electronic configuration $\mathbf{R}$, nuclear-scale assignment distances are evaluated simultaneously to both centroid $\mathbf{C}_+$ and its mirror conjugate $\mathbf{C}_- = i(\mathbf{C}_+)$, allowing the sampler to evolve over the union of the two conjugate localized cells with $i$-equivariant centroid updates. Equilibrium bond lengths $R_{\mathrm{e}}$ and harmonic vibrational frequencies $\omega_{\mathrm{e}}$ were obtained from one-dimensional CVS-RASSCF/cc-pCVTZ potential energy curves fitted with cubic splines (Supplementary Note~\ref{note:S4_2}). As a polyatomic centrosymmetric control, neutral $\mathrm{C}_2\mathrm{H}_2$ and core-ionized $\mathrm{C}_2\mathrm{H}_2^+$ ($\mathrm{C}\ 1s^{-1}$) eigenstates were computed at the full-valence CVS-CASSCF(13,12) level using cc-pCVTZ on C and cc-pVTZ on H (Supplementary Table~\ref{tab:S5e}).

\section*{Data Availability}

The data supporting the findings of this study are available within the paper, its Supplementary Information, and Source Data files, as well as in the public repository at \url{https://github.com/chen-yu-hao/PyDVMS}.

\section*{Code Availability}

The open-source PyDVMS code used for NSM-DVMS analysis in this study is available at \url{https://github.com/chen-yu-hao/PyDVMS}.

\section*{Acknowledgements}

X.H. was supported by the National Natural Science Foundation of China (Grant Nos.\ 22633005, 92477103 and 22273023), Shanghai Municipal Science and Technology Commission with Grant No.\ 25511102400, Shanghai Municipal Commission of Economy and Informatization with Grant No.\ 2026-GZL-RGZN-01015, Advanced Materials-National Science and Technology Major Project (Grant No.\ 2026ZD0623702), the Shanghai Frontiers Science Center of Molecule Intelligent Syntheses, and the Fundamental Research Funds for the Central Universities. We also acknowledge the Supercomputer Center of East China Normal University (ECNU Multifunctional Platform for Innovation 001) for providing computer resources.

\section*{Author Contributions}

Y.C. developed the methodology and software, conducted the investigation and formal analysis, and wrote the original draft. Y.L. contributed to the DVMS methodology, supervised the work, and reviewed and edited the manuscript. X.H. supervised the work and reviewed and edited the manuscript.

\section*{Competing Interests}

The authors declare no competing interests.

\bibliographystyle{unsrtnat}
\bibliography{references}

\clearpage
% ============================================================================
% Supplementary Information
% ============================================================================

\setcounter{section}{0}
\setcounter{subsection}{0}
\setcounter{equation}{0}
\setcounter{figure}{0}
\setcounter{table}{0}

\renewcommand{\thesection}{\arabic{section}}
\renewcommand{\theHsection}{S\arabic{section}}
\renewcommand{\thesubsection}{\arabic{section}.\arabic{subsection}}
\renewcommand{\theHsubsection}{S\arabic{section}.\arabic{subsection}}
\renewcommand{\theequation}{S\arabic{equation}}
\renewcommand{\theHequation}{S\arabic{equation}}
\renewcommand{\figurename}{Supplementary Fig.}
\renewcommand{\thefigure}{\arabic{figure}}
\renewcommand{\theHfigure}{S\arabic{figure}}
\renewcommand{\tablename}{Supplementary Table}

\newcommand{\supnote}[2]{%
  \refstepcounter{section}%
  \section*{Supplementary Note \thesection. #1}%
  \addcontentsline{toc}{section}{Supplementary Note \thesection. #1}%
  \label{#2}%
}
\newcommand{\supsubnote}[2]{%
  \refstepcounter{subsection}%
  \subsection*{\thesubsection\ #1}%
  \addcontentsline{toc}{subsection}{\thesubsection\ #1}%
  \label{#2}%
}

\begin{center}
  {\LARGE\bfseries Supplementary Information}\\[0.8em]
  {\large\bfseries Nuclear-scale metric captures multiscale bonding and spin-selective core-hole relaxation in many-electron wavefunctions}\\[0.6em]
  {\normalsize\itshape Yuhao Chen\textsuperscript{1}, Yu Liu\textsuperscript{2*}, and Xiao He\textsuperscript{1,3,4*}}
\end{center}
\vspace{1em}

\begin{figure}[htbp]
  \centering
  \includegraphics[width=0.92\textwidth]{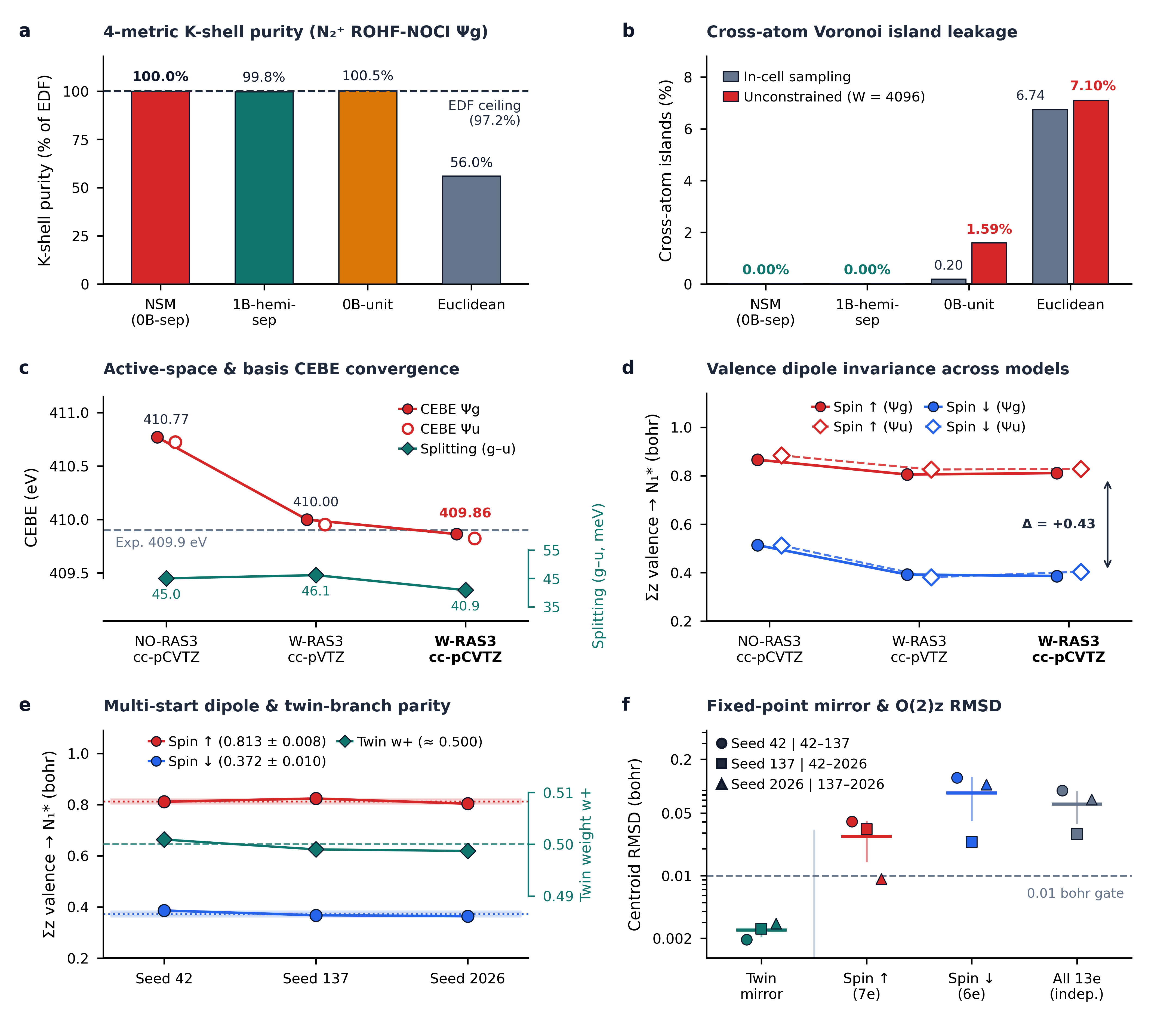}
  \caption{\textbf{Core-hole metric, active-space, basis-set, and multi-start ablations on $\mathrm{N}_2^+$ ($1s^{-1}$).} \textbf{a, b}, Four-metric ablation (\texttt{NSM / 0B-sep}, \texttt{1B-hemi-sep}, shared-radial \texttt{0B-unit}, and \texttt{Euclidean}) on two-cell 2-det ROHF-NOCI ($\Psi_g$, cc-pCVTZ): K-shell purity relative to the reference EDF ceiling (\textbf{a}) and cross-atom Voronoi island leakage $f_{\mathrm{mis}}$ in both in-cell sampling and independent unconstrained $W = 4096$ audits (\textbf{b}). Removing orthogonal nuclear core channels (\texttt{0B-unit}) immediately introduces $1.59\%$ unconstrained cross-atom mismatch, whereas Euclidean drops K-shell purity to $56.0\%$ of EDF with $7.10\%$ leakage. \textbf{c, d}, Active-space (\texttt{NO-RAS3} vs.\ \texttt{W-RAS3}) and basis-set (\texttt{cc-pVTZ} vs.\ \texttt{cc-pCVTZ}) convergence of $\Psi_g$/$\Psi_u$ CEBEs and $g$--$u$ splittings (\textbf{c}) and spin-resolved valence shifts $\Sigma z_{\mathrm{val}}$ (\textbf{d}), showing invariance of the $+0.43$~bohr core--valence exchange split and $\mathrm{BO} = 2.5$ topology. \textbf{e, f}, Three-seed multi-start invariance across three independent random initializations on $\mathrm{N}_2^+$ CVS-RASSCF ($\Psi_g$): spin-resolved valence dipoles and $50:50$ two-cell branch weights $w_+$ (\textbf{e}), and mirror residuals ($\le 0.003$~bohr) together with pairwise $O(2)_z$-aligned centroid RMSDs (\textbf{f}).}
  \label{fig:S2}
\end{figure}

\begin{figure}[htbp]
  \centering
  \includegraphics[width=0.95\textwidth]{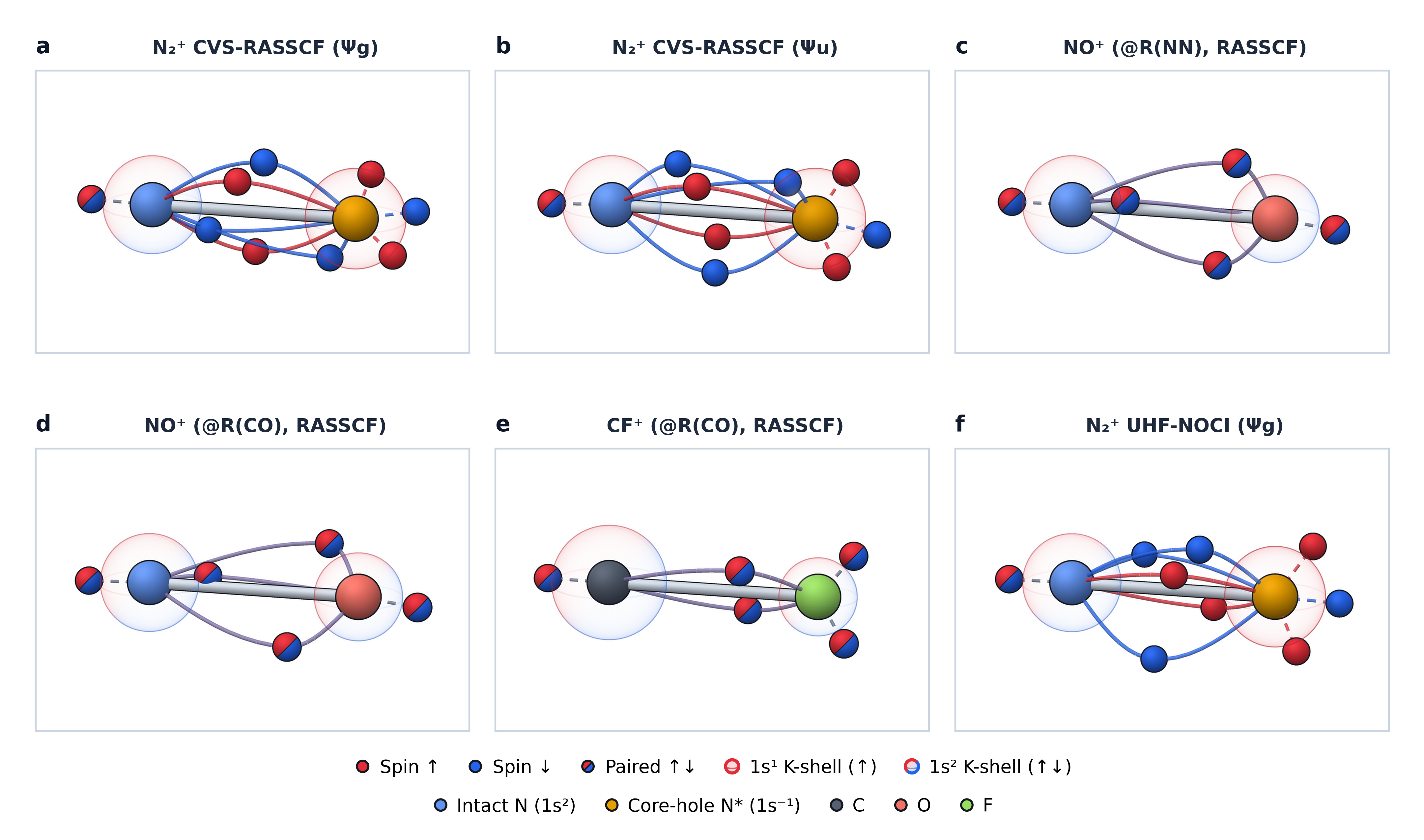}
  \caption{\textbf{Three-dimensional real-space structures of core-ionized $\mathrm{N}_2^+$ states and closed-shell $Z+1$ equivalent-core references (all-electron cc-pCVTZ).} \textbf{a, b}, Two-cell canonical N1$^*$ core-hole branches of $\mathrm{N}_2^+$ CVS-RASSCF $\Psi_g$ (\textbf{a}) and $\Psi_u$ (\textbf{b}), exhibiting identical spin-fractional bonding ($\mathrm{BO} = 2.5$: two $\uparrow$ bonds + two N1$^*$ $\uparrow$ lone pairs; three $\downarrow$ bonds + one axial N1$^*$ $\downarrow$ lone pair). \textbf{c, d}, Closed-shell $Z+1$ reference $\mathrm{NO}^+$ (RASSCF) at the vertical $R_{\mathrm{NN}}$ (\textbf{c}) and $R_{\mathrm{CO}}$ (\textbf{d}) bond lengths, adopting a spin-degenerate polarized triple bond ($\mathrm{BO} = 3.0$). \textbf{e}, Closed-shell $Z+1$ reference $\mathrm{CF}^+$ (RASSCF) at $R_{\mathrm{CO}}$, adopting a strongly polarized double bond ($\mathrm{BO} = 2.0$, matching $\mathrm{CO}^+$ $\mathrm{O}\ 1s^{-1}$). \textbf{f}, Spin-contaminated UHF-NOCI ($\Psi_g$, $\langle S^2 \rangle = 1.17$), illustrating unphysical opposite-sign spin polarization.}
  \label{fig:S3}
\end{figure}

\begin{figure}[htbp]
  \centering
  \includegraphics[width=\textwidth]{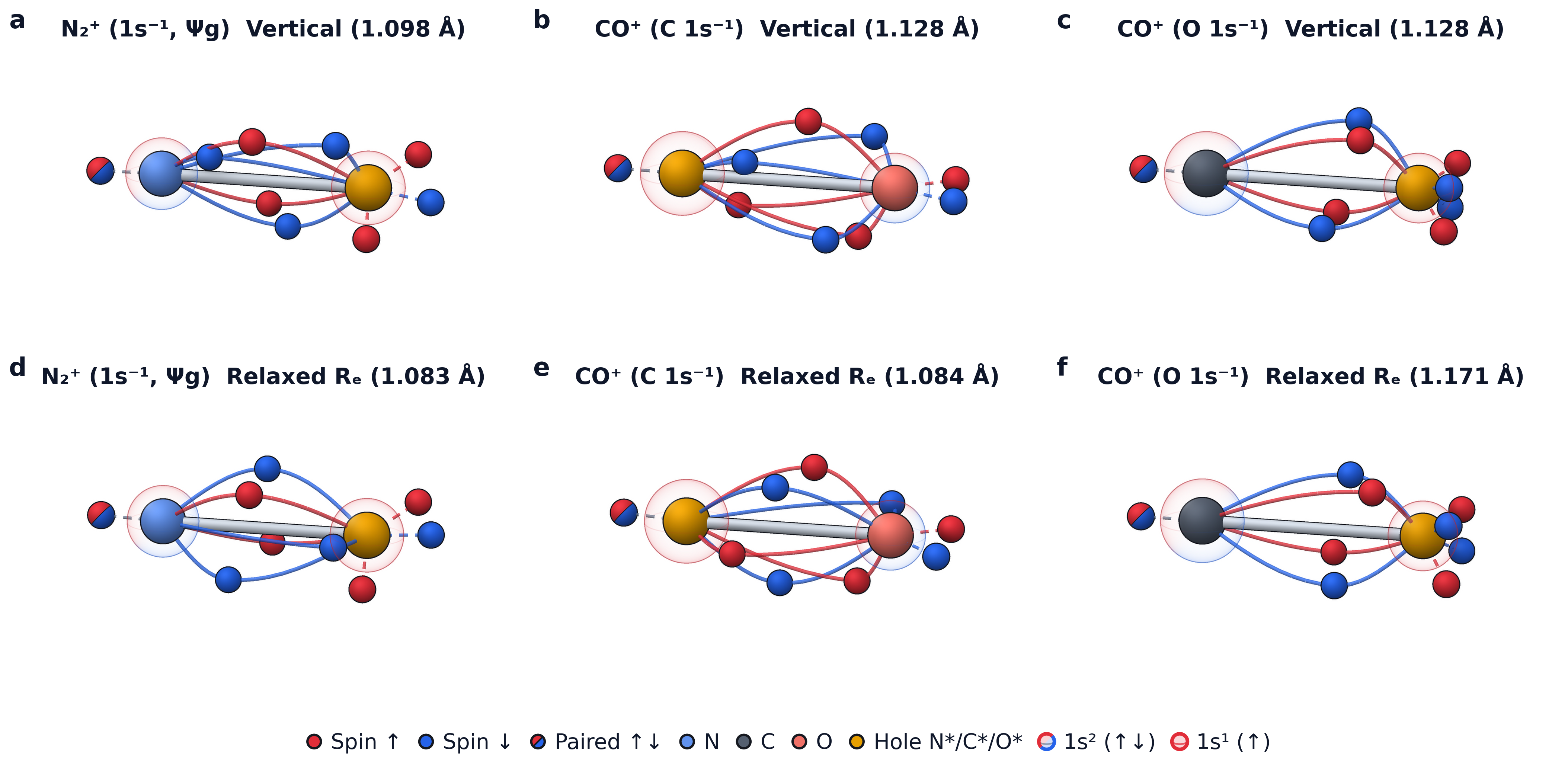}
  \caption{\textbf{Vertical vs.\ relaxed equilibrium bond-length ($R_{\mathrm{e}}$) NSM-DVMS structures across all three isoelectronic core-hole ions (CVS-RASSCF/cc-pCVTZ).} Top row (\textbf{a--c}): vertical ionization geometries ($R_{\mathrm{NN}} = 1.098$~\AA, $R_{\mathrm{CO}} = 1.128$~\AA). Bottom row (\textbf{d--f}): respective CVS-RASSCF/cc-pCVTZ equilibrium bond lengths $R_{\mathrm{e}}$ (\textbf{d}, $\mathrm{N}_2^+$ $\Psi_g$ at $1.083$~\AA, $\Delta R_{\mathrm{e}} = -2.30$~pm; \textbf{e}, $\mathrm{CO}^+$ $\mathrm{C}\ 1s^{-1}$ at $1.084$~\AA, $\Delta R_{\mathrm{e}} = -5.05$~pm; \textbf{f}, $\mathrm{CO}^+$ $\mathrm{O}\ 1s^{-1}$ at $1.171$~\AA, $\Delta R_{\mathrm{e}} = +3.69$~pm). All panels are $O(2)_z$-aligned; bonding motifs and core--valence exchange splitting directions persist upon nuclear relaxation.}
  \label{fig:S4}
\end{figure}

\noindent\textbf{Contents}
\begin{enumerate}
  \item \textbf{Supplementary Note~\ref{note:S1}.} Mathematical derivations of the nuclear-scale metric (NSM)
  \item \textbf{Supplementary Note~\ref{note:S2}.} Operational definitions of real-space observables, sampling stationarity, and hyperparameter robustness
  \item \textbf{Supplementary Note~\ref{note:S3}.} Real-space bonding topology of neutral CO and site-selective $\mathrm{CO}^+$
  \item \textbf{Supplementary Note~\ref{note:S4}.} Inversion-coupled two-cell NSM-DVMS and CVS-RASSCF core-hole protocol
  \item \textbf{Supplementary Figures~\ref{fig:S1}--\ref{fig:S4}.} Atomic Cr radial shell profile, core-hole ablations, 3D core-hole and $Z+1$ references, and vertical vs.\ relaxed equilibrium bond-length structures
  \item \textbf{Supplementary Tables~\ref{tab:S1}--\ref{tab:S8b}.} Complete geometries, wavefunctions, convergence diagnostics, matched-observable $4s$ benchmarks, free $\mathrm{BH}_4^-$ controls, core-hole \& $Z+1$ tables, bond-order threshold sensitivity, CO multi-start basin analysis, and NSM hyperparameter sensitivity
\end{enumerate}

% ----------------------------------------------------------------------------
\supnote{Mathematical derivations of the nuclear-scale metric (NSM)}{note:S1}

Consider a molecular system with $M$ nuclei located at $\{\mathbf{R}_A\}_{A=1}^{M} \subset \mathbb{R}^3$. For an electron at position $\mathbf{r} \in \mathbb{R}^3$, let $\mathbf{x}_A = \mathbf{r} - \mathbf{R}_A$, $r_A = \|\mathbf{x}_A\|_2$, and $\widehat{\mathbf{r}}_A = \mathbf{x}_A / r_A$. With inverse-square nuclear geometric weights and normalized basin amplitudes
\begin{equation}
  s_A(\mathbf{r}) = r_A^{-2}, \quad
  S(\mathbf{r}) = \sum_{A=1}^{M} s_A(\mathbf{r}), \quad
  w_A(\mathbf{r}) = \frac{s_A(\mathbf{r})}{S(\mathbf{r})}, \quad
  \sigma_A(\mathbf{r}) = \sqrt{\frac{w_A(\mathbf{r})}{2}},
\end{equation}
we define for multicenter systems ($M \ge 2$) the outer-scale function and logarithmic core-depth excess
\begin{align}
  S_{\mathrm{out}}(\mathbf{r}) &= \frac{2}{S(\mathbf{r})} \sum_{1 \le A < B \le M} s_A(\mathbf{r})\, s_B(\mathbf{r}), \qquad
  u_{\mathrm{out}}(\mathbf{r}) = -\frac{1}{2} \ln S_{\mathrm{out}}(\mathbf{r}), \\
  \Delta(\mathbf{r}) &= \frac{1}{2} \ln \frac{S(\mathbf{r})}{S_{\mathrm{out}}(\mathbf{r})}, \qquad
  d_A(\mathbf{r}) = \frac{w_A(\mathbf{r})}{\|w(\mathbf{r})\|_2}\, \Delta(\mathbf{r}), \qquad
  \|w(\mathbf{r})\|_2 = \sqrt{\sum_{B=1}^{M} w_B(\mathbf{r})^2}.
\end{align}
For multicenter molecules ($M \ge 2$), the nuclear-scale embedding map $\Phi_{\mathrm{NSM}} : \mathbb{R}^3 \to \mathbb{R}^{1+5M}$ is
\begin{equation}
  \Phi_{\mathrm{NSM}}(\mathbf{r}) = \left[ u_{\mathrm{out}}(\mathbf{r}),\; \{d_A(\mathbf{r})\}_{A=1}^{M},\; \{\sigma_A(\mathbf{r}),\; \sigma_A(\mathbf{r})\widehat{\mathbf{r}}_A\}_{A=1}^{M} \right],
\end{equation}
which simplifies for a single atom ($M = 1$) to $\Phi_{\mathrm{NSM}}(\mathbf{r}) = \left[\ln r_1,\; \frac{1}{\sqrt{2}},\; \frac{1}{\sqrt{2}}\widehat{\mathbf{r}}_1\right] \in \mathbb{R}^5$.

\supsubnote{Global scale invariance}{note:S1_1}

Under a uniform dilation $(\mathbf{r}, \{\mathbf{R}_A\}) \mapsto (\lambda \mathbf{r}, \{\lambda \mathbf{R}_A\})$ with $\lambda > 0$: (i) $r_A \mapsto \lambda r_A$ implies $s_A \mapsto \lambda^{-2} s_A$, $S \mapsto \lambda^{-2} S$, and $S_{\mathrm{out}} \mapsto \lambda^{-2} S_{\mathrm{out}}$; (ii) the ratios $w_A$, $\sigma_A$, $\widehat{\mathbf{r}}_A$, and $S / S_{\mathrm{out}}$---and therefore $d_A$ and all basin-direction coordinates---are invariant; and (iii) $u_{\mathrm{out}}(\lambda \mathbf{r}) = u_{\mathrm{out}}(\mathbf{r}) + \ln \lambda$ acquires an electron-independent constant shift. Because constant translations cancel in pairwise differences, the induced distance satisfies
\begin{equation}
  d_{\mathrm{NSM}}(\lambda \mathbf{r}_1, \lambda \mathbf{r}_2; \{\lambda \mathbf{R}_A\})
  = \|\Phi_{\mathrm{NSM}}(\lambda \mathbf{r}_1) - \Phi_{\mathrm{NSM}}(\lambda \mathbf{r}_2)\|_2
  \equiv d_{\mathrm{NSM}}(\mathbf{r}_1, \mathbf{r}_2; \{\mathbf{R}_A\}).
\end{equation}
Consequently, the Voronoi tessellation and Fr{\'e}chet centroid equilibria are invariant to global length rescaling without introducing any adjustable atomic or molecular length-scale parameters.

\supsubnote{Single-atom radial--angular equipartition and spherical-shell fidelity}{note:S1_2}

For $M = 1$, $\Phi_{\mathrm{NSM}}(\mathbf{r}) = \left[\ln r,\; \frac{1}{\sqrt{2}},\; \frac{1}{\sqrt{2}}\widehat{\mathbf{r}}\right]$ induces the Riemannian line element
\begin{equation}
  ds_{\mathrm{NSM}}^2 = \|d\Phi_{\mathrm{NSM}}\|_2^2 = \frac{dr^2}{r^2} + \frac{1}{2}\, d\Omega^2,
\end{equation}
where $d\Omega^2 = d\theta^2 + \sin^2\theta\, d\phi^2$. In an orthonormal spherical frame, the radial metric component equals the sum of the two tangential angular components ($1 : (\frac{1}{2} + \frac{1}{2}) = 1 : 1$, corresponding to a $2:1$ per-degree-of-freedom radial-to-angular weighting). For any spherically symmetric outer $ns$ distribution ($\mathbb{E}[\widehat{\mathbf{r}}] = \mathbf{0}$), the arithmetic Fr{\'e}chet mean in embedding space is
\begin{equation}
  \mathbf{C}_j = \left[ \mathbb{E}[\ln r],\; \frac{1}{\sqrt{2}},\; \mathbf{0} \right],
\end{equation}
so the log-geometric shell radius $r_{g,j} = \exp(C_{j,u}) = \exp(\mathbb{E}[\ln r])$ remains decoupled from the vanishing directional polarization $p_j = \|\mathbf{C}_{j,\mathrm{dir}}\|_2 / C_{j,\mathrm{basin}} \to 0$. In contrast, flat Euclidean averaging $\mathbb{E}[\mathbf{r}] = \mathbf{0}$ drives isotropic shell centroids inward toward the nucleus and mixes diffuse $4s$ electrons with inner $3s/3p/3d$ tiles.

\supsubnote{Positivity, orthogonal near-nuclear core--valence decoupling, and midplane smoothness}{note:S1_3}

First, the elementary identity $S^2 - 2\sum_{A < B} s_A s_B = \sum_{A=1}^{M} s_A^2 > 0$ guarantees $S(\mathbf{r}) > S_{\mathrm{out}}(\mathbf{r}) > 0$ everywhere away from the nuclei, so $\Delta(\mathbf{r}) > 0$ is smooth and positive (evaluated numerically in cancellation-free form via $2 e_2(w) = 2\sum_{A < B} w_A w_B$).

Second, as an electron approaches nucleus $A$ ($r_A \to 0$ with $r_B = O(R_{AB})$ for $B \ne A$), $s_A = r_A^{-2} \to \infty$ while $s_{B \ne A}$ remains bounded, giving
\begin{align}
  S_{\mathrm{out}}(\mathbf{r}) &= 2\sum_{B \ne A} s_B + O(r_A^2), \qquad u_{\mathrm{out}}(\mathbf{r}) = O(1), \\
  \Delta(\mathbf{r}) &= -\ln r_A - \frac{1}{2} \ln\!\left( 2\sum_{B \ne A} s_B \right) + O(r_A^2), \\
  w_A = 1 - O(r_A^2), \quad w_{B \ne A} = O(r_A^2) &\Longrightarrow d_A(\mathbf{r}) = -\ln r_A + O(1), \quad d_{B \ne A}(\mathbf{r}) = O(r_A^2 |\ln r_A|) \to 0.
\end{align}
Thus, the logarithmic depth $-\ln r_A$ of each compact core shell is confined exclusively to its dedicated axis $d_A$, while all other core axes vanish smoothly. Pairwise distances between core electrons on distinct nuclei therefore diverge orthogonally as $\sqrt{(\ln r_A)^2 + (\ln r_B)^2}$, preventing cross-atomic core--valence mixing.

Third, on the covalent midplane ($r_1 = r_2 = r$) of a homonuclear diatom, $s_1 = s_2 = r^{-2}$, $S = 2 r^{-2}$, and $S_{\mathrm{out}} = r^{-2}$, yielding constant $\Delta(\mathbf{r}) = \frac{1}{2}\ln 2$, constant $d_1 = d_2 = \frac{1}{2\sqrt{2}}\ln 2$, and $u_{\mathrm{out}}(\mathbf{r}) = \ln r$. The core-channel gradient vanishes across the bonding midplane, leaving valence partitioning governed smoothly by the scale-invariant outer coordinates and angular basin vectors.

\supsubnote{Closed-form Fr{\'e}chet centroid and real-space pre-image decoding}{note:S1_4}

Because $d_{\mathrm{NSM}}(\mathbf{r}_1, \mathbf{r}_2)$ is the Euclidean $L_2$ norm in $\mathbb{R}^{1+5M}$, the empirical Fr{\'e}chet objective $\sum_{w=1}^{W} d_{\mathrm{NSM}}(\mathbf{r}_{w,j}, \mathbf{C})^2$ attains its unique global minimum at the arithmetic mean $\mathbf{C}_j = W^{-1} \sum_{w=1}^{W} \Phi_{\mathrm{NSM}}(\mathbf{r}_{w,j})$. For visualization of directional valence electrons and molecular bonds, real-space centroid coordinates are accumulated directly as the folded sample means $\bar{\mathbf{r}}_j = W^{-1} \sum_{w=1}^{W} \mathbf{r}_{w,j}$ (together with the pre-image $\arg\min_{\mathbf{r}} \|\Phi_{\mathrm{NSM}}(\mathbf{r}) - \mathbf{C}_j\|_2^2$ and log-geometric radius $r_{g,j}$ for isotropic atomic shells).

% ----------------------------------------------------------------------------
\supnote{Operational definitions, sampling stationarity, and hyperparameter robustness}{note:S2}

\supsubnote{Real-space bond order (\texttt{BO}) classification and threshold sensitivity}{note:S2_1}

To ensure reproducible topological assignments across molecules, PyDVMS classifies each spin-resolved converged centroid $\bar{\mathbf{r}}_j$ in three deterministic steps:

\noindent\textbf{(1) Core identification.} For each all-electron heavy nucleus $A$ ($Z_A \ge 3$), at most one nearest centroid per spin channel satisfying $\|\bar{\mathbf{r}}_j - \mathbf{R}_A\|_2 \le r_{\mathrm{KL}}(Z_A)$ is assigned to the K shell, using $r_{\mathrm{KL}}(Z) = 3.48 / Z$~bohr for $Z \ge 6$ ($0.580$~bohr for C, $0.497$~bohr for N, $0.435$~bohr for O, $0.387$~bohr for F) and $0.74$~bohr for B. For Period-3 and heavier atoms ($Z_A \ge 11$), up to four nearest remaining centroids within $r_{\mathrm{LM}}(Z) = \min(11.5/(Z - 4.15),\, 0.45\, R_{\min})$~bohr are assigned to the L shell.

\noindent\textbf{(2) Covalent bond vs.\ non-bonding (lone-pair) classification.} For each covalent atom pair $(A, B)$ separated by $L = \|\mathbf{R}_B - \mathbf{R}_A\|_2$ with unit bond vector $\widehat{\mathbf{u}} = (\mathbf{R}_B - \mathbf{R}_A)/L$, we compute the normalized axial projection $t_j = (\bar{\mathbf{r}}_j - \mathbf{R}_A) \cdot \widehat{\mathbf{u}} / L$ and perpendicular distance from the bond axis $\rho_j = \|(\bar{\mathbf{r}}_j - \mathbf{R}_A) - (t_j L)\widehat{\mathbf{u}}\|_2$. A non-core centroid is classified as a covalent bonding electron on $(A, B)$ if
\begin{equation}
  \varepsilon \le t_j \le 1 - \varepsilon \qquad \text{and} \qquad \rho_j \le \max(1.15\ \mathrm{bohr},\; 0.75\, L),
\end{equation}
with default nuclear-margin buffer $\varepsilon = 0.06$ (selecting the bond minimizing $|t_j - 0.5|L + 0.5\rho_j$ when multiple candidate bonds exist); non-core centroids outside this slab are assigned as lone-pair (or radical) electrons on their nearest nucleus.

\noindent\textbf{(3) Spin-resolved real-space bond order.} Letting $n_{\mathrm{bond},\uparrow}$ and $n_{\mathrm{bond},\downarrow}$ denote the counts of bonding centroids on $(A, B)$ in the $\uparrow$ and $\downarrow$ spin channels, the real-space bond order is
\begin{equation}
  \mathrm{BO} = \frac{1}{2}\left( n_{\mathrm{bond},\uparrow} + n_{\mathrm{bond},\downarrow} \right).
\end{equation}

Full sensitivity scans across $\varepsilon \in \{0.00, 0.04, 0.06, 0.10, 0.15\}$ for all diatomic and core-hole runs (vertical and relaxed $R_{\mathrm{e}}$) are compiled in \textbf{Supplementary Table~\ref{tab:S6}}. All primary vertical core-hole assignments---$\mathrm{N}_2$ ($\mathrm{BO} = 3.0$), $\mathrm{N}_2^+$ CVS-RASSCF $\Psi_g$ and $\Psi_u$ ($\mathrm{BO} = 2.5$), $\mathrm{CO}^+$ ($\mathrm{C}\ 1s^{-1}$, $\mathrm{BO} = 3.0$), and $\mathrm{CO}^+$ ($\mathrm{O}\ 1s^{-1}$, $\mathrm{BO} = 2.0$)---are invariant across the entire interval $\varepsilon \in [0.00, 0.10]$. In relaxed $\mathrm{CO}^+$ ($\mathrm{C}\ 1s^{-1}$) ($R_{\mathrm{e}} = 1.084$~\AA), one polarized $\downarrow$ bonding centroid shifts to $t = 0.955$ (still inside the internuclear slab $0 < t < 1$, giving $\mathrm{BO} = 3.0$ for $\varepsilon \le 0.04$, while crossing the default $\varepsilon = 0.06$ buffer to $\mathrm{BO} = 2.5$). Similarly, spin-restricted ROHF controls place a strongly polarized bond centroid near $t = 0.905$--$0.926$, which transitions at $\varepsilon = 0.10$. Reporting both $\mathrm{BO}$ and the continuous coordinates $(t, \rho)$ removes any ambiguity near topological boundaries.

\supsubnote{Log-geometric radius, directional polarization, and metric-free outer-shell validation}{note:S2_2}

For single-atom NSM centroids, the dominant-nucleus log-geometric radius $r_{g,j} = \exp(C_{j,u}) = \exp(\mathbb{E}[\ln r_j])$ and directional polarization $p_j = \|\mathbf{C}_{j,\mathrm{dir}}\|_2 / C_{j,\mathrm{basin}} \in [0, 1]$ quantify radial extent and angular localization. \textbf{Metric-free validation.} To verify that unimodal $4s$ shells and correlation-driven $4s$ contraction are intrinsic features of the many-electron wavefunction, we evaluated two metric-free references on identical unconstrained $|\Psi|^2$ ensembles across Ca, Cr, Mn, Fe, Cu, and Zn (\textbf{Supplementary Table~\ref{tab:S4b}}):

\noindent\textbf{(1) Outermost-electron order statistic} $r_{\max} = \max_{i=1,\ldots,n_\sigma} r_i$ sampled directly from unconstrained $|\Psi|^2$ without any metric, Voronoi partition, or hyperparameters. Across all 22 occupied $4s$ channels (RHF/UHF, BCCD/U-BCCD, and NodusFormer), $P(r_{\max})$ is unimodal with zero inner radial nodes and matches NSM-DVMS $r_g(4s)$ to within $0.002$--$0.06$~bohr, reproducing the exact $1$--$6\%$ correlation contraction and Mn/Fe $4s\uparrow$/$4s\downarrow$ spin splitting (and spin-paired closure in Ca and Zn).

\noindent\textbf{(2) Orbital-free 1-RDM outer-shell density} ($r > r_{\mathrm{MN}}$, where $r_{\mathrm{MN}}$ is the cumulative-charge M/N shell boundary of $4\pi r^2 \rho(r)$), which independently confirms correlation-driven contraction across Ca ($4.10 \to 3.98$~bohr), Cr ($3.99 \to 3.91$~bohr), Mn ($3.21/3.68 \to 3.16/3.52$~bohr), Fe ($3.10/3.40 \to 3.03/3.27$~bohr), and Cu ($3.60 \to 3.48$~bohr). In closed-shell Zn, radial overlap between the compact $3d^{10}$ and $4s^2$ shells causes the fixed-radius 1-RDM cutoff ($r_{\mathrm{MN}} \approx 1.92$--$1.94$~bohr) to lose outer charge upon correlation ($N_{\mathrm{out}} = 1.045 \to 0.966$), yielding an apparent 1-RDM expansion ($2.871 \to 2.901$~bohr), whereas both many-electron NSM-DVMS ($-2.9\%$) and metric-free $r_{\max}$ ($-2.3\%$) accurately capture the true $4s$ correlation contraction (Supplementary Table~\ref{tab:S4b}).

In addition, direct matched-observable comparisons using identical radial observables ($\langle r \rangle$ and $r_g$ of folded outer-tile samples, rather than Euclidean vector norm $\|\bm{\mu}\|$ vs.\ NSM $r_g$) confirm that Euclidean DVMS mixes $4s$ with inner $3s/3p/3d$ electrons, collapsing outer-tile $r_g$ by $59$--$68\%$ (e.g., Ca BCCD: Euclidean $r_g = 1.39/1.44$~bohr and $\langle r \rangle = 1.87/1.94$~bohr vs.\ NSM $r_g = 3.87/3.86$~bohr and $\langle r \rangle = 4.11/4.10$~bohr; \textbf{Supplementary Table~\ref{tab:S4b}}).

\supsubnote{Core purity, EDF ceilings, and finite-ensemble binomial uncertainty}{note:S2_3}

Cross-atom core--valence mismatch $f_{\mathrm{mis}}$ is defined as the fraction of independent equilibrated $|\Psi|^2$ configurations ($W = 4096$) in which a folded core-electron slot lies closer to a non-host nucleus than to its assigned host nucleus. For each all-electron heavy nucleus $A$, the K-shell purity $K_{\mathrm{pur}}$ measures the fraction of configurations in which the core slot resides inside the K-shell sphere $B(\mathbf{R}_A, r_{\mathrm{KL}})$, benchmarked against the reference upper bound $P_{\mathrm{EDF}}^{\max} = \frac{1}{m}\mathbb{E}[\min(N_\Omega, m)]$ computed from the Poisson--binomial electron distribution function (EDF) at the identical radius $r_{\mathrm{KL}}$ (exact single-determinant domain overlap eigenvalues for HF/ROHF/UHF; natural-orbital 1-RDM approximation for multi-determinant NOCI/CVS-RASSCF). Because \texttt{PyDVMS} evaluates $K_{\mathrm{pur}}$ on the final equilibrated ensemble of $W$ walkers ($W = 2048$--$4096$), the sample purity carries an irreducible binomial standard error $\mathrm{SE}_{\mathrm{binom}} = \sqrt{K_{\mathrm{pur}}(1 - K_{\mathrm{pur}})/W} \approx 0.25$--$0.42\%$. Consequently, ratios $K_{\mathrm{pur}} / P_{\mathrm{EDF}}^{\max}$ naturally fluctuate within $99.8\%$--$100.26\%$ around the $100\%$ EDF reference (\textbf{Supplementary Table~\ref{tab:S5a}}).

\supsubnote{Three-phase DVMS protocol and production stationarity}{note:S2_4}

Every production \texttt{PyDVMS} run executes three separated phases: (i) \textbf{dynamic equilibration} ($n_{\mathrm{dyn}}$ steps), during which centroids update smoothly toward self-consistency with annealed step damping; (ii) \textbf{centroid freezing and mandatory re-canonicalization} into the identity Voronoi cell $V(\mathbf{c}^*)$ (or two-cell union $V_+(\mathbf{c}^*) \cup V_-(\mathbf{c}^* \mathbf{J})$), followed by $n_{\mathrm{burn}}$ fixed-cell burn-in steps; and (iii) \textbf{production sampling} ($n_{\mathrm{steps}}$ steps, stride \texttt{thin}), during which \textbf{centroids $\mathbf{c}^*$ remain frozen} while walkers evolve under cell-constrained Metropolis--Hastings with zero cell-boundary leakage (zero out-of-cell moves during production). Because $\mathbf{c}^*$ is fixed throughout burn-in and production, the Markov chain satisfies exact detailed balance with respect to $|\Psi(\mathbf{R})|^2$ restricted to the fundamental domain $V(\mathbf{c}^*)$, yielding unbiased production expectation values and 32-block Flyvbjerg--Petersen standard errors.

\supsubnote{Hyperparameter robustness}{note:S2_5}

Generalizing the inverse-square weights $s_A = r_A^{-\alpha}$ (default $\alpha = 2.0$) with scale-preserving prefactor $1/\alpha$ in $u_{\mathrm{out}}$ and $\Delta$ preserves exact global scale invariance and orthogonal core--valence decoupling for any $\alpha > 1$. Testing $\alpha \in \{1.5, 2.0, 3.0, 4.0\}$ across $\mathrm{H}_2\mathrm{O}$, $\mathrm{NaBH}_4$, and two-cell $\mathrm{N}_2^+$ CVS-RASSCF ($\Psi_g$) confirms invariance of core purity ($96.4$--$97.3\%$), near-zero mismatch ($f_{\mathrm{mis}} \le 0.027\%$), VSEPR bond/lone-pair angles, hydridic polarization contrast, and $\mathrm{N}_2^+$ spin-fractional bonding ($\mathrm{BO} = 2.5$, $\Sigma z_{\mathrm{tot}} = +1.18$--$1.22$~bohr, exchange split $+0.42$--$0.49$~bohr; \textbf{Supplementary Table~\ref{tab:S8a}}). Likewise, across all 22 $4s$ slots and 338 L/M slots in our atomic NSM benchmarks (Ar, Ca, Cr, Mn, Fe, Cu, Zn), all $4s$ shells satisfy $p_j \le 0.0728$ whereas all directed L/M slots satisfy $p_j \ge 0.3844$, leaving a wide empty separation gap $[0.073, 0.384]$ with \textbf{zero classification flips} for any threshold $p_{\mathrm{th}} \in [0.10, 0.35]$ (\textbf{Supplementary Table~\ref{tab:S8b}}).

% ----------------------------------------------------------------------------
\supnote{Real-space bonding topology of neutral CO and site-selective \texorpdfstring{$\mathrm{CO}^+$}{CO+}}{note:S3}

Carbon monoxide sits near the crossover between triple-bonded ($\mathrm{{:}C{\equiv}O{:}}$, $\mathrm{BO} = 3.0$) and oxygen-polarized double-bonded ($\mathrm{{:}C{=}O{:}{:}}$, $\mathrm{BO} = 2.0$) real-space motifs. In standard NSM-DVMS initialized from an idealized $C_{3v}$ triple-bond ring (all-electron cc-pVTZ, Section~1 benchmark), NSM-DVMS yields the oxygen-polarized $C_{3v}$ triple-bond arrangement (Fig.~\ref{fig:2}h; $\mathrm{BO} = 3.0$, $t \in [0.63, 0.79]$). To characterize the alternative double-bond configuration and assess initialization sensitivity, we performed tight 12-start NSM Lloyd optimizations (4 motif seeds including explicit $C_{3v}$ triple-bond and $C_{2v}$ double-bond structures plus 8 unconstrained random starts; $\mathrm{tol} = 10^{-5}$, up to 200 iterations) across neutral CO (RHF and CASSCF(10,8) at cc-pVTZ; RHF and RASSCF at cc-pCVTZ) and both core-ionized states of $\mathrm{CO}^+$ (\textbf{Supplementary Table~\ref{tab:S7}}).

Across \textbf{all four} neutral CO wavefunctions and both basis sets, \textbf{12/12 starts ($100\%$)---including the explicit $C_{3v}$ triple-bond seed---relax to the alternative polar double-bonded configuration $\mathrm{{:}C{=}O{:}{:}}$ ($\mathrm{BO} = 2.0$, two $\mathrm{C{=}O}$ bond pairs at $t \approx 0.54$--$0.57$, two O lone pairs at $t \approx 1.02$--$1.25$, and one axial C lone pair at $t \approx -0.38$)}. Thus, while NSM-DVMS sampling yields the oxygen-polarized triple-bond motif reported in the main text, the polar double-bond structure represents a closely competing alternative configuration in neutral CO; the $C_{3v}$ triple-bond configuration lies $+0.022\ \mathrm{bohr}^2$ (RHF) to $+0.038\ \mathrm{bohr}^2$ (RASSCF) higher in NSM objective $J$ and relaxes to the double-bond configuration under tight Lloyd optimization. Upon $\mathrm{C}\ 1s^{-1}$ ionization (vertical geometry, CVS-RASSCF/cc-pCVTZ), \textbf{12/12 starts ($100\%$) in both $\uparrow$ and $\downarrow$ spin channels} converge to a unique polarized triple-bond global minimum ($\mathrm{{:}C^*{\equiv}O{:}}$, $\mathrm{BO} = 3.0$, valence $t = [-0.32,\, 0.25\text{--}0.31,\, 0.62\text{--}0.72,\, 0.83\text{--}0.86,\, 1.27]$), accompanying oxygen lone-pair back-donation into the internuclear region and the measured $-5.14$~pm bond contraction. Conversely, $\mathrm{O}\ 1s^{-1}$ ionization converges \textbf{12/12 ($100\%$)} in both spin channels to the strongly polarized double bond $\mathrm{{:}C{=}O^*{:}{:}}$ ($\mathrm{BO} = 2.0$, O lone pairs at $t = 1.13$--$1.16$), consistent with the $+3.70$~pm bond elongation. At the relaxed equilibrium geometry of $\mathrm{C}\ 1s^{-1}$ ($R_{\mathrm{e}} = 1.084$~\AA), $\uparrow$ remains 12/12 inside $\mathrm{BO} = 3$, while 11/12 $\downarrow$ starts place the oxygen-proximal third bond electron at $t = 0.953$ (inside $0 < t < 1$, adjacent to the $\varepsilon = 0.06$ margin; \textbf{Supplementary Tables~\ref{tab:S6}--\ref{tab:S7}}).

% ----------------------------------------------------------------------------
\supnote{Inversion-coupled two-cell NSM-DVMS and CVS-RASSCF protocol}{note:S4}

\supsubnote{Exact orthogonal embedding involution and conjugate two-cell updates}{note:S4_1}

For any centrosymmetric nuclear geometry satisfying $\mathbf{R}_{\pi(A)} = 2\mathbf{R}_0 - \mathbf{R}_A$ with matching nuclear charges $Z_{\pi(A)} = Z_A$, spatial inversion $\widehat{i}(\mathbf{r}) = 2\mathbf{R}_0 - \mathbf{r}$ permutes nuclear distances $r_A(\widehat{i}\mathbf{r}) = r_{\pi(A)}(\mathbf{r})$ and negates unit directions $\widehat{\mathbf{r}}_A(\widehat{i}\mathbf{r}) = -\widehat{\mathbf{r}}_{\pi(A)}(\mathbf{r})$. Consequently, $S$, $S_{\mathrm{out}}$, $u_{\mathrm{out}}$, and $\Delta$ are $\widehat{i}$-invariant, while $d_A$ and $\sigma_A$ permute by $\pi$ and $\sigma_A \widehat{\mathbf{r}}_A$ permutes by $\pi$ with a sign flip. Therefore, there exists an exact constant orthogonal involution matrix $\mathbf{J} \in \mathbb{R}^{D \times D}$ ($\mathbf{J}^2 = \mathbf{I}_D$, $\mathbf{J}^{\top}\mathbf{J} = \mathbf{I}_D$) such that
\begin{equation}
  \Phi_{\mathrm{NSM}}\!\left(\widehat{i}(\mathbf{r})\right) \equiv \Phi_{\mathrm{NSM}}(\mathbf{r})\, \mathbf{J}
\end{equation}
(verified numerically to below $10^{-14}$ across all NSM variants in \texttt{PyDVMS}). Given a canonical centroid set $\mathbf{C}_+ = (\mathbf{C}_{+,\uparrow}, \mathbf{C}_{+,\downarrow})$ and its mirror conjugate $\mathbf{C}_- = \mathbf{C}_+ \mathbf{J}$, every electronic configuration $\mathbf{R} = (\mathbf{R}_\uparrow, \mathbf{R}_\downarrow)$ is assigned to the closer of the two conjugate cells via simultaneous Hungarian matching over $(S_{n_\uparrow} \times S_{n_\downarrow}) \times \{\widehat{e}, \widehat{i}\}$:
\begin{equation}
  D_+(\mathbf{R}) = \min_{\pi_\uparrow, \pi_\downarrow} \sum_{\sigma} \|\Phi_{\mathrm{NSM}}(\mathbf{R}_{\sigma,\pi_\sigma}) - \mathbf{C}_{+,\sigma}\|_F^2,
  \qquad
  D_-(\mathbf{R}) = D_+\!\left(\widehat{i}(\mathbf{R})\right).
\end{equation}
Walkers evolve inside the inversion-symmetric union $V_+(\mathbf{C}_+) \cup V_-(\mathbf{C}_-)$ without breaking the global symmetry of $|\Psi|^2$. During dynamic equilibration, configurations in $V_-$ are folded back onto the canonical branch by applying $\mathbf{J}$ so both branches contribute equivariantly to updating $\mathbf{C}_+$. During frozen-centroid production, the branch weights $w_+ = P(\mathbf{R} \in V_+)$ and $w_- = 1 - w_+$, mirror residual $\mathrm{RMS}(\bar{\mathbf{r}}_- + \bar{\mathbf{r}}_+)$, and total ensemble dipole $\langle \mu_z \rangle$ provide direct quantitative checks of global symmetry restoration ($|w_+ - 0.5| \le 0.0010$, mirror RMS $\le 0.0038$~bohr, $|\langle \mu_z \rangle| \le 0.0064$~a.u.\ across all two-cell runs; \textbf{Supplementary Tables~\ref{tab:S5a}, \ref{tab:S5d}}).

\supsubnote{OpenMolcas CVS-RASSCF active spaces and 1D potential energy curves}{note:S4_2}

All multireference core-ionized states ($\mathrm{N}_2^+$ $\Psi_g = {^2\Sigma_g^+}$ and $\Psi_u = {^2\Sigma_u^+}$; $\mathrm{CO}^+$ $\mathrm{C}\ 1s^{-1}$ and $\mathrm{O}\ 1s^{-1}$) and closed-shell isoelectronic references ($\mathrm{N}_2$, CO, $\mathrm{NO}^+$, $\mathrm{CF}^+$) were computed with OpenMolcas 26.02 using the all-electron spherical cc-pCVTZ basis set (with an additional cc-pVTZ ablation for $\mathrm{N}_2^+$). Active spaces consisted of RAS2 = 8 valence orbitals ($2\sigma_g, 2\sigma_u, 3\sigma_g, 1\pi_u, 1\pi_g, 3\sigma_u$ in $\mathrm{N}_2$; corresponding 8 valence MOs in $\mathrm{CO}/\mathrm{NO}^+/\mathrm{CF}^+$) and RAS3 = 6 virtual orbitals allowing up to double excitations for dynamic core--valence correlation (\texttt{W-RAS3}; compared against \texttt{NO-RAS3} without RAS3 in \textbf{Supplementary Fig.~\ref{fig:S2}c, d} and \textbf{Supplementary Table~\ref{tab:S5d}}). For $\mathrm{N}_2^+$ (13 electrons), both $1\sigma_g$ and $1\sigma_u$ core orbitals were placed in RAS1 with \texttt{HEXS} enforcing a single core hole (\texttt{RAS1 = 2}, 3 core electrons) while preserving $D_{\infty h}$ symmetry and spin purity ($\langle S^2 \rangle = 0.750000$). For $\mathrm{CO}^+$, either $\mathrm{C}\ 1s$ or $\mathrm{O}\ 1s$ was placed in RAS1 with \texttt{HEXS} enforcing a single hole on the target atom. CI expansions were imported losslessly into \texttt{PyDVMS} (retaining $99.8\%$ of the CI norm, up to 4,000 determinants; energy reproduction $|\Delta E| \le 2.51 \times 10^{-9}$~Ha, orbital orthonormality $\le 1.3 \times 10^{-14}$). One-dimensional potential energy curves (PECs) were scanned on 9-point grids ($1.04$--$1.23$~\AA\ for $\mathrm{CO}/\mathrm{CO}^+$; $1.00$--$1.18$~\AA\ for $\mathrm{N}_2/\mathrm{N}_2^+$) at the identical CVS-RASSCF/cc-pCVTZ level; equilibrium bond lengths $R_{\mathrm{e}}$ and harmonic frequencies $\omega_{\mathrm{e}}$ extracted via cubic spline and local quartic polynomial fits agreed to within $\le 0.001$~pm (\textbf{Supplementary Table~\ref{tab:S5c}}). In addition, polyatomic centrosymmetric controls on $\mathrm{C}_2\mathrm{H}_2 / \mathrm{C}_2\mathrm{H}_2^+$ ($\mathrm{C}\ 1s^{-1}$, $D_{\infty h}$) were computed at the full-valence CVS-CASSCF(13,12) level (C:cc-pCVTZ, H:cc-pVTZ) and analyzed with the identical two-cell protocol (Supplementary Table~\ref{tab:S5e}).

% ----------------------------------------------------------------------------
\clearpage
\section*{Supplementary Figures}
\addcontentsline{toc}{section}{Supplementary Figures}

\begin{figure}[htbp]
  \centering
  \includegraphics[width=\textwidth]{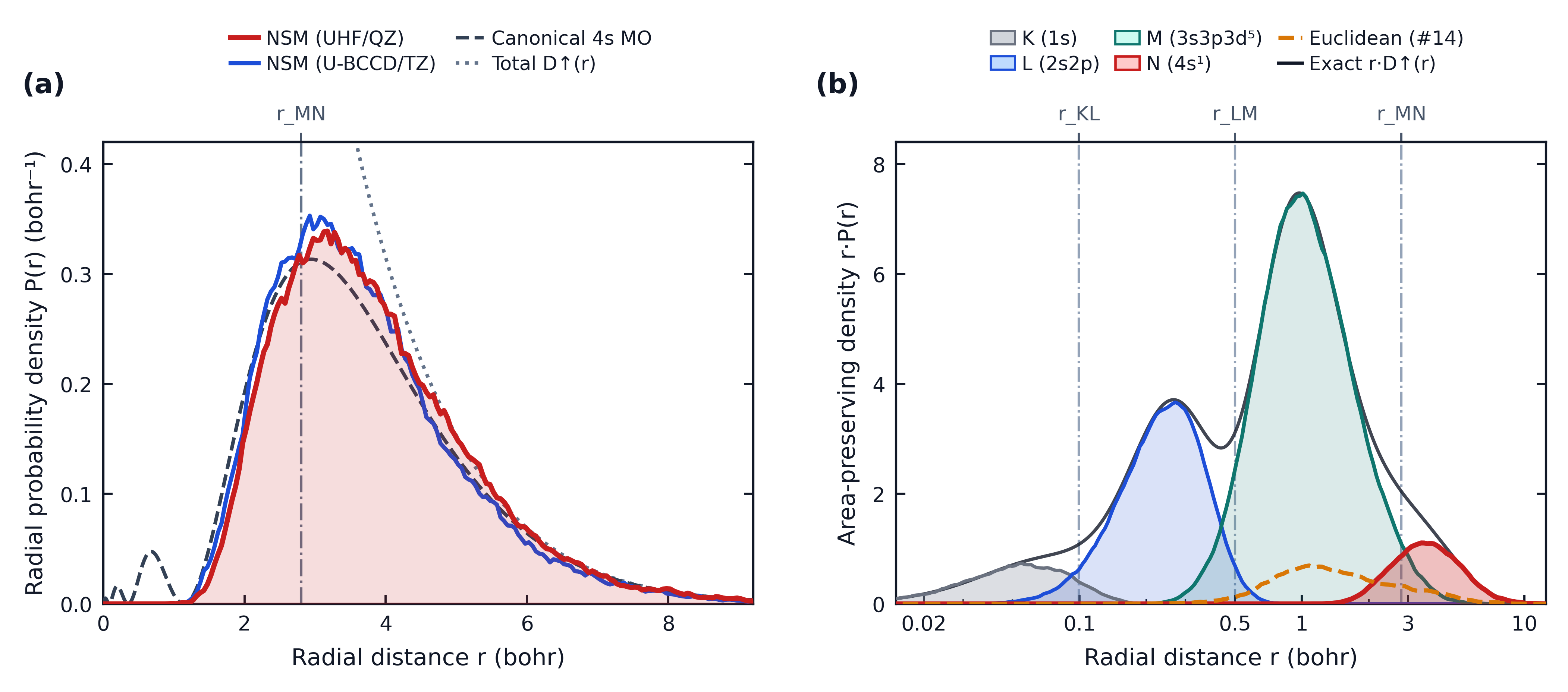}
  \caption{\textbf{Radial shell resolution of atomic Cr ($3d^5 4s^1$) under NSM-DVMS vs.\ Euclidean DVMS.} \textbf{a}, Radial probability density $P(r)$ of the NSM-DVMS $4s^1$ outer tile at UHF/cc-pVQZ (red) and U-BCCD/cc-pVTZ (blue), compared against the canonical one-electron $4s$ molecular orbital density exhibiting three inner radial nodes (dashed) and the total majority-spin radial density $D_\uparrow(r)$ (dotted). Conditioned on inner-shell electrons confined near the nucleus by Pauli exclusion, the many-electron $4s^1$ tile is unimodal and contracts inward upon including dynamic electron correlation. \textbf{b}, Area-preserving radial distribution $r \cdot P(r)$ on a logarithmic radial axis showing complete NSM separation of K ($1s$), L ($2s2p$), M ($3s3p3d^5$), and N ($4s^1$) shells at the radial density minima $r_{\mathrm{KL}}$, $r_{\mathrm{LM}}$, and $r_{\mathrm{MN}}$, contrasted with the collapsed outer Euclidean tile (orange dashed) that mixes $4s^1$ into the M shell.}
  \label{fig:S1}
\end{figure}

% ----------------------------------------------------------------------------
\clearpage
\section*{Supplementary Tables}
\addcontentsline{toc}{section}{Supplementary Tables}

\begin{landscape}
\setlength{\LTcapwidth}{\linewidth}
\begingroup
\scriptsize
\setlength{\tabcolsep}{3.5pt}
\renewcommand{\arraystretch}{1.15}
\renewcommand{\thetable}{1}
\renewcommand{\theHtable}{S1}
\begin{longtable}{@{}L{1.2cm} L{4.8cm} c L{3.0cm} r r L{4.2cm}@{}}
\caption[Supplementary Table 1]{\textbf{Geometries, wavefunctions, total energies, exact 1-RDM second moments, and sampling schedules for the ten main-group and aromatic benchmarks (all-electron cc-pVTZ).} All production runs achieved zero cell-boundary leakage (zero out-of-cell moves during production).}\label{tab:S1}\\
\toprule
\textbf{System} & \textbf{Symmetry \& geometry (bohr / deg)} & \textbf{\emph{N}$_{\mathrm{e}}$ (\emph{n}$_{\uparrow}$/\emph{n}$_{\downarrow}$)} & \textbf{Wavefunction (\emph{N}\textsubscript{det})} & \textbf{\emph{E}\textsubscript{tot} (Ha)} & \textbf{$\langle \sum r^2 \rangle$\textsubscript{exact} (bohr$^{2}$)} & \textbf{Schedule (\emph{W} / \emph{n}\textsubscript{dyn} / \emph{n}\textsubscript{burn} / \emph{n}\textsubscript{steps} / thin)} \\
\midrule
\endfirsthead
\multicolumn{7}{@{}l}{\small\textit{Supplementary Table 1 (continued)}}\\
\toprule
\textbf{System} & \textbf{Symmetry \& geometry (bohr / deg)} & \textbf{\emph{N}$_{\mathrm{e}}$ (\emph{n}$_{\uparrow}$/\emph{n}$_{\downarrow}$)} & \textbf{Wavefunction (\emph{N}\textsubscript{det})} & \textbf{\emph{E}\textsubscript{tot} (Ha)} & \textbf{$\langle \sum r^2 \rangle$\textsubscript{exact} (bohr$^{2}$)} & \textbf{Schedule (\emph{W} / \emph{n}\textsubscript{dyn} / \emph{n}\textsubscript{burn} / \emph{n}\textsubscript{steps} / thin)} \\
\midrule
\endhead
\midrule
\multicolumn{7}{r@{}}{\small\textit{Continued on next page}}\\
\endfoot
\bottomrule
\endlastfoot
CH\textsubscript{4} & \emph{T}\textsubscript{d}, \emph{R}\textsubscript{CH} = 2.054 & 10 (5/5) & RHF & -40.213402 & 35.6558 & 2048 / 4500 / 800 / 2400 / 2 \\
H\textsubscript{2}O & \emph{C}\textsubscript{2v}, \emph{R}\textsubscript{OH} = 1.809, $\angle$HOH = 104.52$^\circ$ & 10 (5/5) & RHF & -76.057169 & 19.0097 & 2048 / 4500 / 800 / 2400 / 2 \\
C\textsubscript{2}H\textsubscript{2} & \emph{D}$_{\infty h}$, \emph{R}\textsubscript{CC} = 2.273, \emph{R}\textsubscript{CH} = 2.003 & 14 (7/7) & RHF & -76.849423 & 60.7903 & 2048 / 4500 / 800 / 2400 / 2 \\
C\textsubscript{2}H\textsubscript{4} & \emph{D}\textsubscript{2h}, \emph{R}\textsubscript{CC} = 2.530, \emph{R}\textsubscript{CH} = 2.054 & 16 (8/8) & RHF & -78.063180 & 83.3323 & 2048 / 4500 / 800 / 2400 / 2 \\
F\textsubscript{2} & \emph{D}$_{\infty h}$, \emph{R}\textsubscript{FF} = 2.668 & 18 (9/9) & RHF & -198.752047 & 52.5166 & 2048 / 4500 / 800 / 2400 / 2 \\
HCl & \emph{C}$_{\infty v}$, \emph{R}\textsubscript{HCl} = 2.409 & 18 (9/9) & RHF & -460.106817 & 33.9382 & 2048 / 4500 / 800 / 2400 / 2 \\
N\textsubscript{2} & \emph{D}$_{\infty h}$, \emph{R}\textsubscript{NN} = 2.074 & 14 (7/7) & RHF & -108.983470 & 38.9991 & 2048 / 4500 / 800 / 2400 / 2 \\
N\textsubscript{2} & \emph{D}$_{\infty h}$, \emph{R}\textsubscript{NN} = 2.074 & 14 (7/7) & CASSCF(10,8) (440) & -109.131741 & 38.6918 & 1024 / 3500 / 600 / 2000 / 2 \\
CO & \emph{C}$_{\infty v}$, \emph{R}\textsubscript{CO} = 2.132 & 14 (7/7) & RHF & -112.780344 & 39.7736 & 2048 / 4500 / 800 / 2400 / 2 \\
CO & \emph{C}$_{\infty v}$, \emph{R}\textsubscript{CO} = 2.132 & 14 (7/7) & CASSCF(10,8) (1014) & -112.911719 & 39.7609 & 1024 / 3500 / 600 / 2000 / 2 \\
O\textsubscript{2} & \emph{D}$_{\infty h}$ ($^{3}\Sigma_{g}^{-}$), \emph{R}\textsubscript{OO} = 2.282 & 16 (9/7) & UHF & -149.675169 & 43.2658 & 2048 / 4500 / 800 / 2400 / 2 \\
O\textsubscript{2} & \emph{D}$_{\infty h}$ ($^{3}\Sigma_{g}^{-}$), \emph{R}\textsubscript{OO} = 2.282 & 16 (9/7) & CASSCF(8,6) (24) & -149.751937 & 43.0822 & 1536 / 4000 / 600 / 2000 / 2 \\
O\textsubscript{2} & \emph{D}$_{\infty h}$ ($^{3}\Sigma_{g}^{-}$), \emph{R}\textsubscript{OO} = 2.282 & 16 (9/7) & CASSCF(12,8) (60) & -149.757286 & --- & Standard 3-phase \\
O\textsubscript{2} & \emph{D}$_{\infty h}$ ($^{3}\Sigma_{g}^{-}$), \emph{R}\textsubscript{OO} = 2.282 & 16 (9/7) & CASSCF(8,10) (1019) & -149.806760 & --- & Standard 3-phase \\
O\textsubscript{2} & \emph{D}$_{\infty h}$ ($^{3}\Sigma_{g}^{-}$), \emph{R}\textsubscript{OO} = 2.282 & 16 (9/7) & U-BCCD (2000) & -150.134194 & --- & Standard 3-phase \\
C\textsubscript{6}H\textsubscript{6} & \emph{D}\textsubscript{6h}, \emph{R}\textsubscript{CC} = 2.634, \emph{R}\textsubscript{CH} = 2.048 & 42 (21/21) & RHF & -230.778790 & 460.2593 & 1536 / 5000 / 800 / 2400 / 2 \\
C\textsubscript{6}H\textsubscript{6} & \emph{D}\textsubscript{6h}, \emph{R}\textsubscript{CC} = 2.634, \emph{R}\textsubscript{CH} = 2.048 & 42 (21/21) & CASSCF(6,6) (104) & -230.850709 & 460.0933 & 1024 / 4000 / 600 / 2000 / 2 \\
\end{longtable}
\endgroup
\end{landscape}

\begin{landscape}
\setlength{\LTcapwidth}{\linewidth}
\begingroup
\scriptsize
\setlength{\tabcolsep}{3.5pt}
\renewcommand{\arraystretch}{1.15}
\renewcommand{\thetable}{2}
\renewcommand{\theHtable}{S2}
\begin{longtable}{@{}L{1.2cm} L{5.4cm} c L{3.0cm} r r L{4.2cm}@{}}
\caption[Supplementary Table 2]{\textbf{Electronic states, geometries, wavefunctions, energies, exact second moments, and sampling schedules for the seven multi-shell atoms and four multiscale polar molecules (all-electron cc-pVTZ).} BCCD/U-BCCD and CCSD expansions retain up to 2,000 leading determinants ($>$95.4\% norm captured); Cr additionally includes the bare Brueckner determinant (BD) and all-electron neural-network VMC (NodusFormer, 4,096 equilibrated configurations, offline Lloyd).}\label{tab:S2}\\
\toprule
\textbf{System} & \textbf{State / geometry (bohr)} & \textbf{\emph{N}$_{\mathrm{e}}$ (\emph{n}$_{\uparrow}$/\emph{n}$_{\downarrow}$)} & \textbf{Wavefunction (\emph{N}\textsubscript{det})} & \textbf{\emph{E}\textsubscript{tot} (Ha)} & \textbf{$\langle \sum r^2 \rangle$\textsubscript{exact} (bohr$^{2}$)} & \textbf{Schedule (\emph{W} / \emph{n}\textsubscript{dyn} / \emph{n}\textsubscript{burn} / \emph{n}\textsubscript{steps} / thin)} \\
\midrule
\endfirsthead
\multicolumn{7}{@{}l}{\small\textit{Supplementary Table 2 (continued)}}\\
\toprule
\textbf{System} & \textbf{State / geometry (bohr)} & \textbf{\emph{N}$_{\mathrm{e}}$ (\emph{n}$_{\uparrow}$/\emph{n}$_{\downarrow}$)} & \textbf{Wavefunction (\emph{N}\textsubscript{det})} & \textbf{\emph{E}\textsubscript{tot} (Ha)} & \textbf{$\langle \sum r^2 \rangle$\textsubscript{exact} (bohr$^{2}$)} & \textbf{Schedule (\emph{W} / \emph{n}\textsubscript{dyn} / \emph{n}\textsubscript{burn} / \emph{n}\textsubscript{steps} / thin)} \\
\midrule
\endhead
\midrule
\multicolumn{7}{r@{}}{\small\textit{Continued on next page}}\\
\endfoot
\bottomrule
\endlastfoot
Ar & $^{1}$S atom & 18 (9/9) & RHF & -526.813134 & 25.9505 & 2048 / 4500 / 800 / 2500 / 4 \\
Ar & $^{1}$S atom & 18 (9/9) & BCCD (2000) & -527.066326 & 25.9566 & 2048 / 6000 / 1000 / 3000 / 4 \\
Ca & $^{1}$S atom (4s$^{2}$) & 20 (10/10) & RHF & -676.757937 & 56.5607 & 2048 / 8000 / 1000 / 3000 / 4 \\
Ca & $^{1}$S atom (4s$^{2}$) & 20 (10/10) & BCCD (2000) & -676.966220 & 53.5927 & 2048 / 10000 / 1200 / 3600 / 4 \\
Cr & $^{7}$S atom (3d$^{5}$ 4s$^{1}$) & 24 (15/9) & UHF & -1043.355909 & 37.6525 & 2048 / 10000 / 1200 / 3500 / 4 \\
Cr & $^{7}$S atom (3d$^{5}$ 4s$^{1}$) & 24 (15/9) & U-BCCD (BD, 1) & -1043.812919 & 37.1181 & 2048 / 12000 / 1400 / 4000 / 4 \\
Cr & $^{7}$S atom (3d$^{5}$ 4s$^{1}$) & 24 (15/9) & U-BCCD (2000) & -1043.812919 & 37.3776 & 2048 / 12000 / 1400 / 4000 / 4 \\
Mn & $^{6}$S atom (3d$^{5}$ 4s$^{2}$) & 25 (15/10) & UHF & -1149.868666 & --- & Standard 3-phase \\
Mn & $^{6}$S atom (3d$^{5}$ 4s$^{2}$) & 25 (15/10) & U-BCCD (2000) & -1150.359960 & --- & Standard 3-phase \\
Fe & $^{5}$D atom (3d$^{6}$ 4s$^{2}$) & 26 (15/11) & UHF & -1262.453688 & 41.2374 & 2048 / 12000 / 1400 / 4000 / 4 \\
Fe & $^{5}$D atom (3d$^{6}$ 4s$^{2}$) & 26 (15/11) & U-BCCD (2000) & -1263.013059 & 39.5422 & 2048 / 12000 / 1400 / 4000 / 4 \\
Cu & $^{2}$S atom (3d$^{10}$ 4s$^{1}$) & 29 (15/14) & UHF & -1638.962409 & 31.9594 & 2048 / 12000 / 1400 / 4000 / 4 \\
Cu & $^{2}$S atom (3d$^{10}$ 4s$^{1}$) & 29 (15/14) & U-BCCD (2000) & -1639.789180 & 31.6344 & 2048 / 12000 / 1400 / 4000 / 4 \\
Zn & $^{1}$S atom (3d$^{10}$ 4s$^{2}$) & 30 (15/15) & RHF & -1777.846655 & --- & Standard 3-phase \\
Zn & $^{1}$S atom (3d$^{10}$ 4s$^{2}$) & 30 (15/15) & BCCD (2000) & -1778.705738 & --- & Standard 3-phase \\
NaBH\textsubscript{4} & \emph{C}\textsubscript{3v}, \emph{R}\textsubscript{BHt}=2.255, \emph{R}\textsubscript{BHb}=2.323, \emph{R}\textsubscript{BNa}=4.321 & 20 (10/10) & RHF & -188.868318 & 152.3536 & 2048 / 4500 / 800 / 2500 / 4 \\
NaBH\textsubscript{4} & \emph{C}\textsubscript{3v}, \emph{R}\textsubscript{BHt}=2.255, \emph{R}\textsubscript{BHb}=2.323, \emph{R}\textsubscript{BNa}=4.321 & 20 (10/10) & BCCD (2000) & -189.092005 & 152.5938 & 2048 / 6500 / 1000 / 3200 / 4 \\
CrH & \emph{C}$_{\infty v}$ (\emph{X} $^{6}\Sigma^{+}$), \emph{R}\textsubscript{CrH}=3.128 & 25 (15/10) & UHF & -1043.894037 & --- & Standard 3-phase \\
CrH & \emph{C}$_{\infty v}$ (\emph{X} $^{6}\Sigma^{+}$), \emph{R}\textsubscript{CrH}=3.128 & 25 (15/10) & U-BCCD (2000) & -1044.390030 & --- & Standard 3-phase \\
CuH & \emph{C}$_{\infty v}$ ($^{1}\Sigma^{+}$), \emph{R}\textsubscript{CuH}=2.764 & 30 (15/15) & RHF & -1639.511447 & 40.2409 & 2048 / 9000 / 1200 / 3600 / 4 \\
CuH & \emph{C}$_{\infty v}$ ($^{1}\Sigma^{+}$), \emph{R}\textsubscript{CuH}=2.764 & 30 (15/15) & CCSD (2000) & -1640.388120 & 40.8730 & 2048 / 9000 / 1200 / 3600 / 4 \\
CuH & \emph{C}$_{\infty v}$ ($^{1}\Sigma^{+}$), \emph{R}\textsubscript{CuH}=2.764 & 30 (15/15) & CASSCF(12,12) (2000) & -1639.747360 & 40.5877 & 2048 / 9000 / 1200 / 3600 / 4 \\
SF\textsubscript{6} & \emph{O}\textsubscript{h}, \emph{R}\textsubscript{SF}=2.950 & 70 (35/35) & RHF & -994.300446 & 565.1453 & 1536 / 9000 / 1200 / 3600 / 4 \\
\end{longtable}
\endgroup
\end{landscape}

\begin{landscape}
\setlength{\LTcapwidth}{\linewidth}
\begingroup
\scriptsize
\setlength{\tabcolsep}{3.5pt}
\renewcommand{\arraystretch}{1.15}
\renewcommand{\thetable}{3}
\renewcommand{\theHtable}{S3}
\begin{longtable}{@{}L{2.8cm} l c c c c c L{7.4cm}@{}}
\caption[Supplementary Table 3]{\textbf{Quantitative NSM-DVMS vs.~Euclidean DVMS comparison across the ten main-group and aromatic benchmarks (all-electron cc-pVTZ).} $\Delta\langle\sum r^{2}\rangle$ reports relative deviation from exact 1-RDM values ($\pm$ 32-block SE); \texttt{sc} is the maximum embedding-space self-consistency residual; $K_{\text{pur}}$ is mean K-shell purity; $f_{\text{mis}}$ is the cross-atom core--valence mismatch on $W = 4096$ unconstrained equilibrated configurations; $f_{\text{opp}}$ is the opposite-sign fraction inside the Voronoi cell. In H\textsubscript{2}O (RHF), NSM yields BP--O--BP = 99.6$^\circ$ ($r = 1.125\,\text{bohr}$) and LP--O--LP = 121.5$^\circ$ ($r = 0.762\,\text{bohr}$) vs.~nuclear $\angle$HOH = 104.5$^\circ$.}\label{tab:S3}\\
\toprule
\textbf{System (WF)} & \textbf{Metric} & \textbf{$\Delta\langle \sum r^2 \rangle$ (\%)} & \texttt{sc} & \textbf{\emph{K}\textsubscript{pur} (\%)} & \textbf{\emph{f}\textsubscript{mis} (\%)} & \textbf{\emph{f}\textsubscript{opp} (\%)} & \textbf{Real-space motif} \\
\midrule
\endfirsthead
\multicolumn{8}{@{}l}{\small\textit{Supplementary Table 3 (continued)}}\\
\toprule
\textbf{System (WF)} & \textbf{Metric} & \textbf{$\Delta\langle \sum r^2 \rangle$ (\%)} & \texttt{sc} & \textbf{\emph{K}\textsubscript{pur} (\%)} & \textbf{\emph{f}\textsubscript{mis} (\%)} & \textbf{\emph{f}\textsubscript{opp} (\%)} & \textbf{Real-space motif} \\
\midrule
\endhead
\midrule
\multicolumn{8}{r@{}}{\small\textit{Continued on next page}}\\
\endfoot
\bottomrule
\endlastfoot
CH\textsubscript{4} (RHF) & \textbf{NSM} & -0.022 $\pm$ 0.105 & 0.0123 & 96.41 & \textbf{0.000} & 3.59 & 4 \emph{T}\textsubscript{d} C--H single bonds (BO = 1.0) \\
 & Euclidean & +0.351 $\pm$ 0.092 & 0.0241 & 84.18 & 5.603 & 11.92 & Same valence motif with core--valence leakage \\
H\textsubscript{2}O (RHF) & \textbf{NSM} & +0.189 $\pm$ 0.101 & 0.0104 & 97.01 & \textbf{0.000} & 8.72 & 2 O--H bonds (99.6$^\circ$) + 2 O LPs (121.5$^\circ$) \\
 & Euclidean & -0.531 $\pm$ 0.107 & 0.0186 & 76.45 & 4.443 & 20.57 & Same valence motif with core--valence leakage \\
C\textsubscript{2}H\textsubscript{2} (RHF) & \textbf{NSM} & -0.003 $\pm$ 0.069 & 0.0141 & 96.33 & \textbf{0.012} & 8.23 & C$\equiv$C bent triple bond (BO = 3.0) + 2 C--H \\
 & Euclidean & -0.283 $\pm$ 0.093 & 0.0345 & 77.39 & 7.983 & 32.16 & Same valence motif with core--valence leakage \\
C\textsubscript{2}H\textsubscript{4} (RHF) & \textbf{NSM} & -0.040 $\pm$ 0.073 & 0.0136 & 96.14 & \textbf{0.012} & 7.23 & C=C double bent bond (BO = 2.0) + 4 C--H \\
 & Euclidean & -0.290 $\pm$ 0.053 & 0.0366 & 81.78 & 8.826 & 23.75 & Same valence motif with core--valence leakage \\
F\textsubscript{2} (RHF) & \textbf{NSM} & -0.021 $\pm$ 0.049 & 0.0132 & 97.25 & \textbf{0.000} & 23.85 & 1 $\sigma$ bond (BO = 1.0) + 6 staggered F LPs \\
 & Euclidean & -0.010 $\pm$ 0.039 & 0.0372 & 78.03 & 0.769 & 32.86 & Same valence motif with core--valence leakage \\
HCl (RHF) & \textbf{NSM} & +0.159 $\pm$ 0.101 & 0.0133 & 98.62 & \textbf{0.000} & 22.80 & Cl K/L + 1 H--Cl bond + 3 Cl LPs \\
 & Euclidean & -0.346 $\pm$ 0.095 & 0.0362 & 72.08 & 0.000 & 47.67 & Expanded Cl L-shell + H--Cl + 3 LPs \\
N\textsubscript{2} (RHF) & \textbf{NSM} & -0.000 $\pm$ 0.077 & 0.0129 & 96.40 & \textbf{0.000} & 13.66 & 3+3 bent triple bond (BO = 3.0) + 2 LPs \\
 & Euclidean & -0.205 $\pm$ 0.071 & 0.0267 & 76.05 & 0.989 & 36.86 & Same valence motif with core--valence leakage \\
N\textsubscript{2} (CASSCF(10,8)) & \textbf{NSM} & +0.122 $\pm$ 0.092 & 0.0176 & 96.54 & \textbf{0.000} & 15.40 & 3+3 bent triple bond (BO = 3.0) + 2 LPs \\
 & Euclidean & +0.107 $\pm$ 0.101 & 0.0341 & 76.62 & 0.598 & 36.59 & Same valence motif with core--valence leakage \\
CO (RHF) & \textbf{NSM} & +0.038 $\pm$ 0.070 & 0.0171 & 96.75 & \textbf{0.012} & 15.64 & O-polarized triple bond (BO = 3.0)\textsuperscript{a} \\
 & Euclidean & +0.107 $\pm$ 0.078 & 0.0223 & 79.01 & 1.099 & 36.31 & Same valence motif with core--valence leakage \\
CO (CASSCF(10,8)) & \textbf{NSM} & -0.041 $\pm$ 0.089 & 0.0192 & 96.62 & \textbf{0.000} & 15.36 & O-polarized triple bond (BO = 3.0)\textsuperscript{a} \\
 & Euclidean & +0.146 $\pm$ 0.125 & 0.0414 & 78.93 & 0.964 & 36.58 & Same valence motif with core--valence leakage \\
O\textsubscript{2} (UHF) & \textbf{NSM} & +0.117 $\pm$ 0.057 & 0.0166 & 96.99 & \textbf{0.000} & 40.49 & Linnett 1$\uparrow$ + 3$\downarrow$ (BO = 2.0) \\
 & Euclidean & -0.503 $\pm$ 0.072 & 0.0350 & 75.31 & 1.013 & 37.37 & Same valence motif with core--valence leakage \\
O\textsubscript{2} (CASSCF(8,6)) & \textbf{NSM} & +0.026 $\pm$ 0.098 & 0.0158 & 97.19 & \textbf{0.000} & 43.51 & Linnett 1$\uparrow$ + 3$\downarrow$ (BO = 2.0) \\
 & Euclidean & -0.389 $\pm$ 0.063 & 0.0377 & 68.90 & 4.504 & 41.69 & Distorted 1$\uparrow$ + 2$\downarrow$ (BO = 1.5; Linnett broken) \\
O\textsubscript{2} (CASSCF(12,8)) & \textbf{NSM} & +0.05 $\pm$ 0.07 & 0.0159 & 97.13 & \textbf{0.000} & --- & Linnett 1$\uparrow$ + 3$\downarrow$ (BO = 2.0; RMSD 0.029/0.053 bohr vs (8,6)) \\
 & Euclidean & -0.23 $\pm$ 0.08 & 0.0438 & 69.91 & 5.371 & --- & Distorted 1$\uparrow$ + 2$\downarrow$ (BO = 1.5; Linnett broken) \\
O\textsubscript{2} (CASSCF(8,10)) & \textbf{NSM} & +0.05 $\pm$ 0.06 & 0.0246 & 97.03 & \textbf{0.000} & --- & Linnett 1$\uparrow$ + 3$\downarrow$ (BO = 2.0; RMSD 0.182/0.064 bohr vs (8,6)) \\
 & Euclidean & +0.43 $\pm$ 0.05 & 0.0352 & 67.88 & 5.249 & --- & Distorted 1$\uparrow$ + 2$\downarrow$ (BO = 1.5; Linnett broken) \\
O\textsubscript{2} (U-BCCD) & \textbf{NSM} & +0.29 $\pm$ 0.07 & 0.0191 & 96.81 & \textbf{0.000} & --- & Linnett 1$\uparrow$ + 3$\downarrow$ (BO = 2.0; RMSD 0.138/0.099 bohr vs (8,6)) \\
 & Euclidean & +0.26 $\pm$ 0.06 & 0.0435 & 70.93 & 1.502 & --- & Same valence motif with core--valence leakage \\
C\textsubscript{6}H\textsubscript{6} (RHF) & \textbf{NSM} & -0.021 $\pm$ 0.030 & 0.0188 & 96.37 & \textbf{0.012} & 29.56 & Complementary Kekul{\'e} [1,2,1,2,1,2] / [2,1,2,1,2,1] \\
 & Euclidean & -0.975 $\pm$ 0.031 & 0.0477 & 87.22 & 28.589 & 38.08 & Kekul{\'e} with 28.6\% core--valence mismatch \\
C\textsubscript{6}H\textsubscript{6} (CASSCF(6,6)) & \textbf{NSM} & +0.135 $\pm$ 0.023 & 0.0276 & 96.29 & \textbf{0.012} & 30.60 & Complementary Kekul{\'e} [1,2,1,2,1,2] / [2,1,2,1,2,1] \\
 & Euclidean & -0.797 $\pm$ 0.025 & 0.0683 & 87.92 & 26.929 & 38.15 & Unconverged (\texttt{sc\ =\ 0.068}); severe core--valence mixing \\
\end{longtable}
\vspace{-0.5em}\noindent{\scriptsize \textsuperscript{a}Under tight multi-start NSM Lloyd optimization, a polar double-bond configuration (:C=O::, BO = 2.0) also appears as a low-objective alternative (0.022--0.038 bohr$^{2}$ below the $C_{3v}$ triple-bond configuration; Supplementary Note 3 and Supplementary Table 7).}
\endgroup
\end{landscape}

\begin{landscape}
\setlength{\LTcapwidth}{\linewidth}
\begingroup
\scriptsize
\setlength{\tabcolsep}{3.5pt}
\renewcommand{\arraystretch}{1.15}
\renewcommand{\thetable}{4a}
\renewcommand{\theHtable}{S4a}
\begin{longtable}{@{}L{2.8cm} l c c c c L{9.0cm}@{}}
\caption[Supplementary Table 4a]{\textbf{Quantitative NSM-DVMS vs.~Euclidean DVMS comparison across the seven multi-shell atoms and four multiscale polar molecules (all-electron cc-pVTZ).} All Euclidean runs on Period-4 atoms exhibit systematic underestimation of $\langle \sum r^2 \rangle$ ($-$1.9\% to $-$7.7\%) and non-convergence (\texttt{sc} up to 0.141).}\label{tab:S4a}\\
\toprule
\textbf{System (WF)} & \textbf{Metric} & \textbf{$\Delta\langle \sum r^2 \rangle$ (\%)} & \texttt{sc} & \textbf{\emph{K}\textsubscript{pur} (\%)} & \textbf{\emph{f}\textsubscript{mis} (\%)} & \textbf{Outer-shell \emph{r}$_{g}$ (bohr) / key feature} \\
\midrule
\endfirsthead
\multicolumn{7}{@{}l}{\small\textit{Supplementary Table 4a (continued)}}\\
\toprule
\textbf{System (WF)} & \textbf{Metric} & \textbf{$\Delta\langle \sum r^2 \rangle$ (\%)} & \texttt{sc} & \textbf{\emph{K}\textsubscript{pur} (\%)} & \textbf{\emph{f}\textsubscript{mis} (\%)} & \textbf{Outer-shell \emph{r}$_{g}$ (bohr) / key feature} \\
\midrule
\endhead
\midrule
\multicolumn{7}{r@{}}{\small\textit{Continued on next page}}\\
\endfoot
\bottomrule
\endlastfoot
Ar (RHF) & \textbf{NSM} & +0.067 $\pm$ 0.118 & 0.0152 & 98.25 & --- & Concentric K/L/M; staggered M tetrahedra \\
 & Euclidean & -0.855 $\pm$ 0.101 & 0.0438 & 70.92 & --- & Core--valence / inner-shell mixing \\
Ar (BCCD) & \textbf{NSM} & -0.121 $\pm$ 0.100 & 0.0197 & 98.49 & --- & Concentric K/L/M; staggered M tetrahedra \\
 & Euclidean & -0.183 $\pm$ 0.076 & 0.0575 & 69.86 & --- & Core--valence / inner-shell mixing \\
Ca (RHF) & \textbf{NSM} & +0.129 $\pm$ 0.130 & 0.0197 & 98.78 & --- & 4s$^{2}$: 3.99$\uparrow$ / 4.00$\downarrow$ (\emph{p}\textsubscript{j} $\le$ 0.011) \\
 & Euclidean & -2.111 $\pm$ 0.095 & 0.0633 & 67.69 & --- & 4s--3d/3p collapse (see Table 4b) \\
Ca (BCCD) & \textbf{NSM} & -0.089 $\pm$ 0.128 & 0.0125 & 98.82 & --- & 4s$^{2}$: 3.87$\uparrow$ / 3.86$\downarrow$ (\emph{p}\textsubscript{j} $\le$ 0.010) \\
 & Euclidean & -3.051 $\pm$ 0.157 & 0.1414 & 66.55 & --- & 4s--3d/3p collapse (see Table 4b) \\
Cr (UHF) & \textbf{NSM} & +0.379 $\pm$ 0.096 & 0.0157 & 98.58 & --- & 4s$^{1}$: 3.61$\uparrow$ (\emph{p}\textsubscript{j} = 0.039) \\
 & Euclidean & -2.331 $\pm$ 0.075 & 0.0338 & 70.89 & --- & 4s--3d/3p collapse (see Table 4b) \\
Cr (U-BCCD(BD)) & \textbf{NSM} & -0.275 $\pm$ 0.134 & 0.0233 & 98.73 & --- & 4s$^{1}$: 3.50$\uparrow$ (\emph{p}\textsubscript{j} = 0.045) \\
 & Euclidean & -1.910 $\pm$ 0.057 & 0.0338 & 69.06 & --- & 4s--3d/3p collapse (see Table 4b) \\
Cr (U-BCCD) & \textbf{NSM} & -0.619 $\pm$ 0.128 & 0.0244 & 98.80 & --- & 4s$^{1}$: 3.54$\uparrow$ (\emph{p}\textsubscript{j} = 0.032) \\
 & Euclidean & -3.367 $\pm$ 0.166 & 0.0432 & 70.86 & --- & 4s--3d/3p collapse (see Table 4b) \\
Mn (UHF) & \textbf{NSM} & -0.51 $\pm$ 0.13 & 0.0247 & 99.11 & --- & 4s$^{2}$: 3.09$\uparrow$ / 3.34$\downarrow$ (\emph{p}\textsubscript{j} $\le$ 0.010) \\
 & Euclidean & -5.02 $\pm$ 0.09 & 0.0573 & 66.89 & --- & 4s--3d/3p collapse (see Table 4b) \\
Mn (U-BCCD) & \textbf{NSM} & +0.06 $\pm$ 0.10 & 0.0216 & 98.78 & --- & 4s$^{2}$: 3.07$\uparrow$ / 3.15$\downarrow$ (\emph{p}\textsubscript{j} $\le$ 0.026) \\
 & Euclidean & -3.12 $\pm$ 0.11 & 0.0411 & 60.96 & --- & 4s--3d/3p collapse (see Table 4b) \\
Fe (UHF) & \textbf{NSM} & -0.516 $\pm$ 0.140 & 0.0229 & 98.84 & --- & 4s$^{2}$: 3.00$\uparrow$ / 3.19$\downarrow$ (\emph{p}\textsubscript{j} $\le$ 0.028) \\
 & Euclidean & -3.378 $\pm$ 0.093 & 0.0546 & 70.72 & --- & 4s--3d/3p collapse (see Table 4b) \\
Fe (U-BCCD) & \textbf{NSM} & +0.182 $\pm$ 0.128 & 0.0191 & 98.83 & --- & 4s$^{2}$: 2.96$\uparrow$ / 3.05$\downarrow$ (\emph{p}\textsubscript{j} $\le$ 0.030) \\
 & Euclidean & -1.954 $\pm$ 0.209 & 0.0911 & 66.48 & --- & 4s--3d/3p collapse (see Table 4b) \\
Cu (UHF) & \textbf{NSM} & -0.230 $\pm$ 0.117 & 0.0204 & 98.90 & --- & 4s$^{1}$: 3.16$\uparrow$ (\emph{p}\textsubscript{j} = 0.026) \\
 & Euclidean & -3.781 $\pm$ 0.074 & 0.0355 & 72.81 & --- & 4s--3d/3p collapse (see Table 4b) \\
Cu (U-BCCD) & \textbf{NSM} & +0.075 $\pm$ 0.108 & 0.0224 & 98.72 & --- & 4s$^{1}$: 3.04$\uparrow$ (\emph{p}\textsubscript{j} = 0.073) \\
 & Euclidean & -4.315 $\pm$ 0.123 & 0.0720 & 64.69 & --- & 4s--3d/3p collapse (see Table 4b) \\
Zn (RHF) & \textbf{NSM} & -0.02 $\pm$ 0.11 & 0.0257 & 98.86 & --- & 4s$^{2}$: 2.76$\uparrow$ / 2.75$\downarrow$ (\emph{p}\textsubscript{j} $\le$ 0.016) \\
 & Euclidean & -7.67 $\pm$ 0.10 & 0.0577 & 52.47 & --- & 4s--3d/3p collapse (see Table 4b) \\
Zn (BCCD) & \textbf{NSM} & -0.22 $\pm$ 0.10 & 0.0212 & 98.77 & --- & 4s$^{2}$: 2.68$\uparrow$ / 2.67$\downarrow$ (\emph{p}\textsubscript{j} $\le$ 0.032) \\
 & Euclidean & -3.81 $\pm$ 0.10 & 0.0638 & 71.09 & --- & 4s--3d/3p collapse (see Table 4b) \\
NaBH\textsubscript{4} (RHF) & \textbf{NSM} & -0.148 $\pm$ 0.062 & 0.0150 & 97.37 & \textbf{0.049} & Na K/L + 4 B--H bonds (see Table 4c) \\
 & Euclidean & -0.128 $\pm$ 0.044 & 0.0452 & 82.34 & 3.748 & Core--valence / inner-shell mixing \\
NaBH\textsubscript{4} (BCCD) & \textbf{NSM} & -0.038 $\pm$ 0.035 & 0.0170 & 97.45 & \textbf{0.000} & Na K/L + 4 B--H bonds (see Table 4c) \\
 & Euclidean & -0.022 $\pm$ 0.091 & 0.0558 & 82.20 & 4.382 & Core--valence / inner-shell mixing \\
CrH (UHF) & \textbf{NSM} & +0.26 $\pm$ 0.14 & 0.0258 & 98.63 & \textbf{0.000} & Cr K/L/M (9$\uparrow$,4$\downarrow$) + spin-pol. Cr--H (85.5$\uparrow$/91.8$\downarrow$\%, $\Delta$=0.20 bohr) \\
 & Euclidean & -1.86 $\pm$ 0.12 & 0.0776 & 69.24 & 0.000 & Core--valence / inner-shell mixing (Cr M$\uparrow$ expanded to 1.10 bohr) \\
CrH (U-BCCD) & \textbf{NSM} & -0.18 $\pm$ 0.10 & 0.0273 & 98.82 & \textbf{0.000} & Cr K/L/M (9$\uparrow$,4$\downarrow$) + spin-pol. Cr--H (79.4$\uparrow$/88.5$\downarrow$\%, $\Delta$=0.28 bohr) \\
 & Euclidean & -1.49 $\pm$ 0.07 & 0.0524 & 70.02 & 0.000 & Core--valence / inner-shell mixing (Cr M$\uparrow$ expanded to 1.08 bohr) \\
CuH (RHF) & \textbf{NSM} & -0.485 $\pm$ 0.088 & 0.0182 & 98.89 & \textbf{0.000} & Cu K/L/M (3d$^{10}$) + hydridic Cu--H pair \\
 & Euclidean & -1.000 $\pm$ 0.124 & 0.0434 & 72.86 & 0.000 & Core--valence / inner-shell mixing \\
CuH (CCSD) & \textbf{NSM} & -0.187 $\pm$ 0.132 & 0.0193 & 98.88 & \textbf{0.000} & Cu K/L/M (3d$^{10}$) + hydridic Cu--H pair \\
 & Euclidean & -1.379 $\pm$ 0.127 & 0.0640 & 63.82 & 0.000 & Core--valence / inner-shell mixing \\
CuH (CASSCF(12,12)) & \textbf{NSM} & +0.250 $\pm$ 0.104 & 0.0230 & 98.69 & \textbf{0.000} & Cu K/L/M (3d$^{10}$) + hydridic Cu--H pair \\
 & Euclidean & -1.232 $\pm$ 0.105 & 0.0789 & 73.11 & 0.000 & Core--valence / inner-shell mixing \\
SF\textsubscript{6} (RHF) & \textbf{NSM} & +0.039 $\pm$ 0.012 & 0.0342 & 97.45 & \textbf{0.000} & S K/L + 6 F-polarized S--F + 18 F LPs \\
 & Euclidean & +0.168 $\pm$ 0.026 & 0.0715 & 80.95 & 0.671 & Core--valence / inner-shell mixing \\
\end{longtable}
\endgroup
\end{landscape}

\begin{landscape}
\setlength{\LTcapwidth}{\linewidth}
\begingroup
\scriptsize
\setlength{\tabcolsep}{3.5pt}
\renewcommand{\arraystretch}{1.15}
\renewcommand{\thetable}{4b}
\renewcommand{\theHtable}{S4b}
\begin{longtable}{@{}L{3.2cm} c c c c L{2.6cm} L{2.7cm} c@{}}
\caption[Supplementary Table 4b]{\textbf{Matched-observable 4s radial benchmark (Euclidean vs.~NSM using identical radial statistics) and metric-free references (bohr).} All folded averages and metric-free outermost-electron order statistics ($r_{\max} = \max_{i}r_{i}$) were evaluated on the exact same unconstrained $|\Psi|^{2}$ ensembles ($N = 102,400$ samples; $4,096$ for Cr NodusFormer) with 32-block $\pm$ SE. Every occupied $4s$ channel is unimodal (1 peak) under both NSM and metric-free $r_{\max}$. \textsuperscript{a}In Zn, 3\emph{d}--4\emph{s} radial overlap shifts the 1-RDM outer charge above \emph{r}\textsubscript{MN} $\approx$ 1.92--1.94 bohr from \emph{N}\textsubscript{out} = 1.045 (RHF) to 0.966 (BCCD), yielding an apparent 1-RDM expansion (2.871 $\to$ 2.901 bohr), whereas both NSM ($-$2.9\%) and metric-free \emph{r}\textsubscript{max} ($-$2.3\%) accurately capture 4\emph{s} correlation contraction.}\label{tab:S4b}\\
\toprule
\textbf{System (Spin)} & \textbf{Euc $\|\bm{\mu}\|$} & \textbf{Euc $\langle r \rangle$} & \textbf{Euc \emph{r}$_{g}$} & \textbf{NSM $\langle r \rangle$} & \textbf{NSM \emph{r}$_{g}$ (peaks)} & \textbf{Metric-free \emph{r}\textsubscript{max} \emph{r}$_{g}$ (peaks)} & \textbf{1-RDM (\emph{r} $>$ \emph{r}\textsubscript{MN}) \emph{r}$_{g}$} \\
\midrule
\endfirsthead
\multicolumn{8}{@{}l}{\small\textit{Supplementary Table 4b (continued)}}\\
\toprule
\textbf{System (Spin)} & \textbf{Euc $\|\bm{\mu}\|$} & \textbf{Euc $\langle r \rangle$} & \textbf{Euc \emph{r}$_{g}$} & \textbf{NSM $\langle r \rangle$} & \textbf{NSM \emph{r}$_{g}$ (peaks)} & \textbf{Metric-free \emph{r}\textsubscript{max} \emph{r}$_{g}$ (peaks)} & \textbf{1-RDM (\emph{r} $>$ \emph{r}\textsubscript{MN}) \emph{r}$_{g}$} \\
\midrule
\endhead
\midrule
\multicolumn{8}{r@{}}{\small\textit{Continued on next page}}\\
\endfoot
\bottomrule
\endlastfoot
Ca (RHF) (up) & 1.41 & 1.89 $\pm$ 0.01 & 1.38 $\pm$ 0.01 & 4.24 $\pm$ 0.01 & \textbf{3.98 $\pm$ 0.01} (1) & \textbf{3.99 $\pm$ 0.01} (1) & 4.10 \\
Ca (RHF) (dn) & 1.40 & 1.84 $\pm$ 0.01 & 1.33 $\pm$ 0.01 & 4.26 $\pm$ 0.01 & \textbf{4.00 $\pm$ 0.01} (1) & \textbf{4.00 $\pm$ 0.01} (1) & 4.10 \\
Ca (BCCD) (up) & 1.41 & 1.87 $\pm$ 0.01 & 1.39 $\pm$ 0.01 & 4.11 $\pm$ 0.01 & \textbf{3.87 $\pm$ 0.01} (1) & \textbf{3.87 $\pm$ 0.01} (1) & 3.98 \\
Ca (BCCD) (dn) & 1.44 & 1.94 $\pm$ 0.01 & 1.44 $\pm$ 0.01 & 4.10 $\pm$ 0.02 & \textbf{3.86 $\pm$ 0.01} (1) & \textbf{3.87 $\pm$ 0.01} (1) & 3.98 \\
Cr (UHF) (up) & 1.44 & 1.73 $\pm$ 0.01 & 1.40 $\pm$ 0.01 & 3.83 $\pm$ 0.01 & \textbf{3.60 $\pm$ 0.01} (1) & \textbf{3.66 $\pm$ 0.01} (1) & 3.99 \\
Cr (U-BCCD BD) (up) & 1.43 & 1.72 $\pm$ 0.01 & 1.40 $\pm$ 0.01 & 3.70 $\pm$ 0.01 & \textbf{3.50 $\pm$ 0.01} (1) & \textbf{3.55 $\pm$ 0.01} (1) & 3.91 \\
Cr (U-BCCD CI) (up) & 1.47 & 1.77 $\pm$ 0.01 & 1.44 $\pm$ 0.01 & 3.76 $\pm$ 0.01 & \textbf{3.55 $\pm$ 0.01} (1) & \textbf{3.61 $\pm$ 0.01} (1) & 3.91 \\
Mn (UHF) (up) & 1.24 & 1.50 & 1.24 $\pm$ 0.00 & 3.29 & \textbf{3.09 $\pm$ 0.01 (1)} & \textbf{3.12 $\pm$ 0.01 (1)} & 3.21 \\
Mn (UHF) (dn) & 1.18 & 1.62 & 1.14 $\pm$ 0.01 & 3.61 & \textbf{3.36 $\pm$ 0.01 (1)} & \textbf{3.36 $\pm$ 0.01 (1)} & 3.68 \\
Mn (U-BCCD) (up) & 1.21 & 1.44 & 1.19 $\pm$ 0.00 & 3.25 & \textbf{3.07 $\pm$ 0.01 (1)} & \textbf{3.11 $\pm$ 0.01 (1)} & 3.16 \\
Mn (U-BCCD) (dn) & 1.14 & 1.56 & 1.12 $\pm$ 0.01 & 3.37 & \textbf{3.15 $\pm$ 0.01 (1)} & \textbf{3.15 $\pm$ 0.01 (1)} & 3.52 \\
Fe (UHF) (up) & 1.15 & 1.37 $\pm$ 0.01 & 1.11 $\pm$ 0.01 & 3.20 $\pm$ 0.01 & \textbf{3.00 $\pm$ 0.01} (1) & \textbf{3.03 $\pm$ 0.01} (1) & 3.10 \\
Fe (UHF) (dn) & 1.15 & 1.44 $\pm$ 0.01 & 1.08 $\pm$ 0.01 & 3.43 $\pm$ 0.01 & \textbf{3.19 $\pm$ 0.01} (1) & \textbf{3.20 $\pm$ 0.01} (1) & 3.40 \\
Fe (U-BCCD) (up) & 1.19 & 1.44 $\pm$ 0.01 & 1.19 $\pm$ 0.00 & 3.13 $\pm$ 0.01 & \textbf{2.95 $\pm$ 0.01} (1) & \textbf{2.99 $\pm$ 0.01} (1) & 3.03 \\
Fe (U-BCCD) (dn) & 1.12 & 1.44 $\pm$ 0.01 & 1.07 $\pm$ 0.01 & 3.26 $\pm$ 0.01 & \textbf{3.05 $\pm$ 0.01} (1) & \textbf{3.06 $\pm$ 0.01} (1) & 3.27 \\
Cu (UHF) (up) & 1.20 & 1.46 $\pm$ 0.01 & 1.14 $\pm$ 0.01 & 3.40 $\pm$ 0.01 & \textbf{3.16 $\pm$ 0.01} (1) & \textbf{3.18 $\pm$ 0.01} (1) & 3.60 \\
Cu (U-BCCD) (up) & 1.22 & 1.52 $\pm$ 0.01 & 1.21 $\pm$ 0.01 & 3.26 $\pm$ 0.01 & \textbf{3.05 $\pm$ 0.01} (1) & \textbf{3.09 $\pm$ 0.01} (1) & 3.48 \\
Zn (RHF) (up) & 1.10 & 1.36 & 1.08 $\pm$ 0.01 & 2.96 & \textbf{2.76 $\pm$ 0.01 (1)} & \textbf{2.78 $\pm$ 0.01 (1)} & 2.87\textsuperscript{a} \\
Zn (RHF) (dn) & 1.10 & 1.37 & 1.09 $\pm$ 0.00 & 2.94 & \textbf{2.74 $\pm$ 0.01 (1)} & \textbf{2.76 $\pm$ 0.01 (1)} & 2.87\textsuperscript{a} \\
Zn (BCCD) (up) & 1.04 & 1.27 & 1.02 $\pm$ 0.00 & 2.87 & \textbf{2.69 $\pm$ 0.01 (1)} & \textbf{2.71 $\pm$ 0.01 (1)} & 2.90\textsuperscript{a} \\
Zn (BCCD) (dn) & 1.04 & 1.27 & 1.03 $\pm$ 0.00 & 2.86 & \textbf{2.67 $\pm$ 0.01 (1)} & \textbf{2.70 $\pm$ 0.01 (1)} & 2.90\textsuperscript{a} \\
Cr (NodusFormer) (up) & 1.35 & 1.59 $\pm$ 0.02 & 1.31 $\pm$ 0.01 & 3.67 $\pm$ 0.02 & \textbf{3.49 $\pm$ 0.02} (1) & \textbf{3.56 $\pm$ 0.02} (1) & --- \\
\end{longtable}
\endgroup
\end{landscape}

\begin{landscape}
\setlength{\LTcapwidth}{\linewidth}
\begingroup
\scriptsize
\setlength{\tabcolsep}{3.5pt}
\renewcommand{\arraystretch}{1.15}
\renewcommand{\thetable}{4c}
\renewcommand{\theHtable}{S4c}
\begin{longtable}{@{}L{5.2cm} l c c c c c@{}}
\caption[Supplementary Table 4c]{\textbf{Free BH\textsubscript{4}$^{-}$ controls (idealized \emph{T}\textsubscript{d} MP2/cc-pVTZ equilibrium and frozen NaBH\textsubscript{4} fragment geometry without Na$^{+}$) vs.~NaBH\textsubscript{4} (NSM-DVMS, all-electron cc-pVTZ).} Relative to free BH\textsubscript{4}$^{-}$ (83.73 $\pm$ 0.06\% at BCCD), the bridging B--H\textsubscript{b} bonds facing Na$^{+}$ retain the full anionic hydridic polarization (83.55 $\pm$ 0.06\%; axial projection 84.01\%), whereas the distal terminal B--H\textsubscript{t} bond pointing away from Na$^{+}$ is pulled back toward B by $-$4.5\% (79.16 $\pm$ 0.10\%), of which only 0.6\% arises from geometric B--H contraction (frozen-geometry BH\textsubscript{4}$^{-}$: 83.41\% vs.~84.04\%) and $\sim$4\% arises from direct Na$^{+}$ electrostatic induction.}\label{tab:S4c}\\
\toprule
\textbf{System \& method} & \textbf{Bond type} & \textbf{\emph{R}(B--H) (bohr)} & \textbf{\emph{d}\textsubscript{B}/(\emph{d}\textsubscript{B}+\emph{d}\textsubscript{H}) (\%)} & \textbf{Axial projection B$\to$H (\%)} & \texttt{sc} & \textbf{\emph{K}\textsubscript{pur} (\%)} \\
\midrule
\endfirsthead
\multicolumn{7}{@{}l}{\small\textit{Supplementary Table 4c (continued)}}\\
\toprule
\textbf{System \& method} & \textbf{Bond type} & \textbf{\emph{R}(B--H) (bohr)} & \textbf{\emph{d}\textsubscript{B}/(\emph{d}\textsubscript{B}+\emph{d}\textsubscript{H}) (\%)} & \textbf{Axial projection B$\to$H (\%)} & \texttt{sc} & \textbf{\emph{K}\textsubscript{pur} (\%)} \\
\midrule
\endhead
\midrule
\multicolumn{7}{r@{}}{\small\textit{Continued on next page}}\\
\endfoot
\bottomrule
\endlastfoot
Free BH\textsubscript{4}$^{-}$ (\emph{T}\textsubscript{d}, RHF) & H (\emph{T}\textsubscript{d}) & 2.3143 & 84.48 $\pm$ 0.06 & 84.49 & 0.0185 & 96.68 \\
Free BH\textsubscript{4}$^{-}$ (\emph{T}\textsubscript{d}, BCCD) & H (\emph{T}\textsubscript{d}) & 2.3143 & 83.73 $\pm$ 0.06 & 83.73 & 0.0203 & 97.00 \\
Free BH\textsubscript{4}$^{-}$ (frozen geom, RHF) & H\textsubscript{bridge} & 2.3229 & 84.46 $\pm$ 0.07 & 84.47 & 0.0180 & 96.69 \\
Free BH\textsubscript{4}$^{-}$ (frozen geom, RHF) & H\textsubscript{term} & 2.2554 & 84.64 $\pm$ 0.13 & 84.65 & 0.0180 & 96.69 \\
Free BH\textsubscript{4}$^{-}$ (frozen geom, BCCD) & H\textsubscript{bridge} & 2.3229 & 84.04 $\pm$ 0.07 & 84.05 & 0.0163 & 96.92 \\
Free BH\textsubscript{4}$^{-}$ (frozen geom, BCCD) & H\textsubscript{term} & 2.2554 & 83.41 $\pm$ 0.13 & 83.42 & 0.0163 & 96.92 \\
NaBH\textsubscript{4} (RHF) & H\textsubscript{term} & 2.2554 & 79.80 $\pm$ 0.12 & 79.80 & 0.0150 & 97.37 \\
NaBH\textsubscript{4} (RHF) & H\textsubscript{bridge} & 2.3229 & 84.25 $\pm$ 0.05 & 84.69 & 0.0150 & 97.37 \\
NaBH\textsubscript{4} (BCCD) & H\textsubscript{term} & 2.2554 & 79.16 $\pm$ 0.10 & 79.17 & 0.0170 & 97.45 \\
NaBH\textsubscript{4} (BCCD) & H\textsubscript{bridge} & 2.3229 & 83.55 $\pm$ 0.06 & 84.01 & 0.0170 & 97.45 \\
\end{longtable}
\endgroup
\end{landscape}

\begin{landscape}
\setlength{\LTcapwidth}{\linewidth}
\begingroup
\scriptsize
\setlength{\tabcolsep}{2.5pt}
\renewcommand{\arraystretch}{1.15}
\renewcommand{\thetable}{5a}
\renewcommand{\theHtable}{S5a}
\begin{longtable}{@{}L{3.1cm} c c c L{2.9cm} c c c c c@{}}
\caption[Supplementary Table 5a]{\textbf{Complete core-hole benchmarks for N\textsubscript{2}/N\textsubscript{2}$^{+}$ (1s$^{-1}$), CO/CO$^{+}$ (C 1s$^{-1}$ and O 1s$^{-1}$), and closed-shell \emph{Z}+1 references NO$^{+}$/CF$^{+}$ (all-electron cc-pCVTZ).} Valence axial shifts $\Sigma z_{\text{val}}$ are reported with 32-block $\pm$ SE in the canonical core-hole branch; K-shell purities include finite-$W$ binomial SE ($\pm 0.35\text{\text{--}}0.42\%$) explaining $K_{\text{pur}}/K_{\text{EDF}} \in [ 99.65\%,100.26\%]$. All NSM runs had zero out-of-cell moves during production and $f_{\text{mis}} = 0.000\%$ (except single-cell delocalized Sym-UHF, $0.391\%$, eliminated by two-cell Sym-UHF).}\label{tab:S5a}\\
\toprule
\textbf{State (NSM)} & \textbf{CEBE (eV)} & \textbf{$\langle S^2 \rangle$} & \texttt{sc} & \textbf{\emph{K}\textsubscript{pur} $\pm$ SE (\%) (\emph{K}/EDF)} & \textbf{BO ($\uparrow$,$\downarrow$)} & \textbf{$\Sigma$\emph{z}$_{\uparrow}$ (bohr)} & \textbf{$\Sigma$\emph{z}$_{\downarrow}$ (bohr)} & \textbf{$\Sigma$\emph{z}\textsubscript{tot} (bohr)} & \textbf{Euc \emph{K}\textsubscript{pur} / \emph{f}\textsubscript{mis} (\%)} \\
\midrule
\endfirsthead
\multicolumn{10}{@{}l}{\small\textit{Supplementary Table 5a (continued)}}\\
\toprule
\textbf{State (NSM)} & \textbf{CEBE (eV)} & \textbf{$\langle S^2 \rangle$} & \texttt{sc} & \textbf{\emph{K}\textsubscript{pur} $\pm$ SE (\%) (\emph{K}/EDF)} & \textbf{BO ($\uparrow$,$\downarrow$)} & \textbf{$\Sigma$\emph{z}$_{\uparrow}$ (bohr)} & \textbf{$\Sigma$\emph{z}$_{\downarrow}$ (bohr)} & \textbf{$\Sigma$\emph{z}\textsubscript{tot} (bohr)} & \textbf{Euc \emph{K}\textsubscript{pur} / \emph{f}\textsubscript{mis} (\%)} \\
\midrule
\endhead
\midrule
\multicolumn{10}{r@{}}{\small\textit{Continued on next page}}\\
\endfoot
\bottomrule
\endlastfoot
N\textsubscript{2} neutral (RHF) & --- & 0.0000 & 0.0171 & 96.66 $\pm$ 0.40 (99.87\%) & 3.0 (3,3) & +0.003 $\pm$ 0.006 & -0.004 $\pm$ 0.005 & -0.001 $\pm$ 0.008 & 76.0 / 0.81 \\
N\textsubscript{2}$^{+}$ Sym-UHF (single-cell) & 419.21 & 0.7531 & 0.0169 & 76.58 $\pm$ 0.94 (99.89\%) & 2.5 (3,2) & -0.011 $\pm$ 0.004 & +0.000 $\pm$ 0.003 & -0.011 $\pm$ 0.005 & 47.9 / 12.34 \\
N\textsubscript{2}$^{+}$ Sym-UHF (two-cell) & 419.21 & 0.7531 & 0.0173 & 97.09 $\pm$ 0.37 (99.65\%) & 3.0 (3,3) & -0.001 $\pm$ 0.005 & +0.011 $\pm$ 0.005 & +0.010 $\pm$ 0.007 & 52.8 / 11.88 \\
N\textsubscript{2}$^{+}$ Loc-UHF & 409.41 & 1.1662 & 0.0114 & 97.20 $\pm$ 0.36 (99.96\%) & 3.0 (3,3) & +1.443 $\pm$ 0.004 & -0.220 $\pm$ 0.005 & +1.223 $\pm$ 0.006 & 71.1 / 1.70 \\
N\textsubscript{2}$^{+}$ Loc-ROHF & 410.12 & 0.7500 & 0.0159 & 97.01 $\pm$ 0.38 (99.84\%) & 3.0 (3,3) & +0.664 $\pm$ 0.005 & +0.658 $\pm$ 0.005 & +1.322 $\pm$ 0.007 & 72.5 / 1.12 \\
N\textsubscript{2}$^{+}$ UHF-NOCI ($\Psi_{g}$) & 409.43 & 1.1676 & 0.0147 & 97.25 $\pm$ 0.36 (100.01\%) & 2.5 (2,3) & +1.428 $\pm$ 0.005 & -0.228 $\pm$ 0.005 & +1.200 $\pm$ 0.007 & 55.9 / 1.39 \\
N\textsubscript{2}$^{+}$ UHF-NOCI ($\Psi_{u}$) & 409.39 & 1.1649 & 0.0132 & 97.20 $\pm$ 0.36 (99.96\%) & 2.5 (2,3) & +1.427 $\pm$ 0.004 & -0.238 $\pm$ 0.006 & +1.189 $\pm$ 0.007 & 62.7 / 4.24 \\
N\textsubscript{2}$^{+}$ ROHF-NOCI ($\Psi_{g}$) & 410.16 & 0.7500 & 0.0141 & 97.26 $\pm$ 0.36 (100.09\%) & 3.0 (3,3) & +0.669 $\pm$ 0.005 & +0.661 $\pm$ 0.005 & +1.330 $\pm$ 0.008 & 54.0 / 6.30 \\
N\textsubscript{2}$^{+}$ ROHF-NOCI ($\Psi_{u}$) & 410.08 & 0.7500 & 0.0141 & 97.28 $\pm$ 0.36 (100.11\%) & 3.0 (3,3) & +0.655 $\pm$ 0.005 & +0.670 $\pm$ 0.005 & +1.325 $\pm$ 0.007 & 55.8 / 6.18 \\
N\textsubscript{2} neutral (RASSCF) & --- & 0.0000 & 0.0081 & 96.60 $\pm$ 0.40 (99.80\%) & 3.0 (3,3) & -0.001 $\pm$ 0.004 & -0.000 $\pm$ 0.004 & -0.002 $\pm$ 0.006 & 71.2 / 1.28 \\
N\textsubscript{2}$^{+}$ CVS-RASSCF ($\Psi_{g}$) & 409.86 & 0.7500 & 0.0127 & 96.17 $\pm$ 0.42 (99.86\%) & 2.5 (2,3) & +0.811 $\pm$ 0.003 & +0.386 $\pm$ 0.004 & +1.197 $\pm$ 0.005 & 60.7 / 1.04 \\
N\textsubscript{2}$^{+}$ CVS-RASSCF ($\Psi_{u}$) & 409.82 & 0.7500 & 0.0146 & 96.48 $\pm$ 0.41 (100.14\%) & 2.5 (2,3) & +0.828 $\pm$ 0.005 & +0.404 $\pm$ 0.004 & +1.232 $\pm$ 0.006 & 50.6 / 1.81 \\
CO neutral (RHF) & --- & 0.0000 & 0.0087 & 96.72 $\pm$ 0.39 (99.97\%) & 2.0 (2,2) & +0.344 $\pm$ 0.004 & +0.340 $\pm$ 0.004 & +0.684 $\pm$ 0.005 & 75.4 / 3.25 \\
CO$^{+}$ C 1s$^{-1}$ (ROHF) & 297.14 & 0.7500 & 0.0143 & 97.42 $\pm$ 0.35 (100.13\%) & 3.0 (3,3) & -0.134 $\pm$ 0.005 & -0.131 $\pm$ 0.005 & -0.265 $\pm$ 0.007 & 68.7 / 2.23 \\
CO$^{+}$ C 1s$^{-1}$ (UHF) & 296.38 & 1.3179 & 0.0141 & 97.27 $\pm$ 0.36 (99.89\%) & 2.5 (3,2) & -1.290 $\pm$ 0.005 & +0.780 $\pm$ 0.005 & -0.511 $\pm$ 0.007 & 71.1 / 3.10 \\
CO$^{+}$ O 1s$^{-1}$ (ROHF) & 541.64 & 0.7500 & 0.0134 & 96.83 $\pm$ 0.39 (99.81\%) & 2.0 (2,2) & +0.953 $\pm$ 0.004 & +0.983 $\pm$ 0.005 & +1.936 $\pm$ 0.006 & 77.5 / 1.14 \\
CO$^{+}$ O 1s$^{-1}$ (UHF) & 541.33 & 0.7777 & 0.0168 & 97.06 $\pm$ 0.37 (100.02\%) & 2.0 (2,2) & +1.098 $\pm$ 0.005 & +0.848 $\pm$ 0.004 & +1.946 $\pm$ 0.006 & 79.0 / 1.29 \\
CO neutral (RASSCF) & --- & 0.0000 & 0.0121 & 97.02 $\pm$ 0.38 (100.26\%) & 2.0 (2,2) & +0.291 $\pm$ 0.004 & +0.295 $\pm$ 0.004 & +0.586 $\pm$ 0.005 & 74.2 / 2.76 \\
CO$^{+}$ C 1s$^{-1}$ (CVS-RASSCF) & 296.32 & 0.7500 & 0.0103 & 96.53 $\pm$ 0.40 (99.93\%) & 3.0 (3,3) & -0.421 $\pm$ 0.003 & -0.020 $\pm$ 0.003 & -0.441 $\pm$ 0.004 & 59.0 / 11.02 \\
CO$^{+}$ O 1s$^{-1}$ (CVS-RASSCF) & 541.87 & 0.7500 & 0.0126 & 96.64 $\pm$ 0.40 (100.05\%) & 2.0 (2,2) & +1.033 $\pm$ 0.003 & +0.845 $\pm$ 0.003 & +1.877 $\pm$ 0.005 & 76.5 / 1.01 \\
NO$^{+}$ (\emph{R}\textsubscript{NN}, RHF) & --- & 0.0000 & 0.0171 & 96.69 $\pm$ 0.40 (99.74\%) & 3.0 (3,3) & +0.637 $\pm$ 0.004 & +0.622 $\pm$ 0.005 & +1.259 $\pm$ 0.007 & 72.9 / 1.42 \\
NO$^{+}$ (\emph{R}\textsubscript{NN}, RASSCF) & --- & 0.0000 & 0.0133 & 96.77 $\pm$ 0.39 (99.81\%) & 3.0 (3,3) & +0.598 $\pm$ 0.004 & +0.593 $\pm$ 0.004 & +1.191 $\pm$ 0.005 & 71.1 / 1.76 \\
NO$^{+}$ (\emph{R}\textsubscript{CO}, RHF) & --- & 0.0000 & 0.0180 & 96.95 $\pm$ 0.38 (100.02\%) & 3.0 (3,3) & -0.087 $\pm$ 0.006 & -0.073 $\pm$ 0.005 & -0.160 $\pm$ 0.008 & 70.4 / 5.21 \\
NO$^{+}$ (\emph{R}\textsubscript{CO}, RASSCF) & --- & 0.0000 & 0.0146 & 96.77 $\pm$ 0.39 (99.81\%) & 3.0 (3,3) & -0.138 $\pm$ 0.005 & -0.150 $\pm$ 0.005 & -0.288 $\pm$ 0.007 & 65.9 / 1.40 \\
NO$^{+}$ (\emph{R}\textsubscript{eq}, RHF) & --- & 0.0000 & 0.0181 & 96.94 $\pm$ 0.38 (99.99\%) & 3.0 (3,3) & +0.589 $\pm$ 0.005 & +0.594 $\pm$ 0.006 & +1.183 $\pm$ 0.008 & 72.1 / 2.50 \\
NO$^{+}$ (\emph{R}\textsubscript{eq}, RASSCF) & --- & 0.0000 & 0.0143 & 96.83 $\pm$ 0.39 (99.86\%) & 3.0 (3,3) & +0.564 $\pm$ 0.005 & +0.563 $\pm$ 0.004 & +1.128 $\pm$ 0.007 & 69.0 / 1.00 \\
CF$^{+}$ (\emph{R}\textsubscript{CO}, RHF) & --- & 0.0000 & 0.0167 & 96.97 $\pm$ 0.38 (100.07\%) & 2.0 (2,2) & +0.941 $\pm$ 0.004 & +0.947 $\pm$ 0.005 & +1.888 $\pm$ 0.006 & 76.2 / 1.37 \\
CF$^{+}$ (\emph{R}\textsubscript{CO}, RASSCF) & --- & 0.0000 & 0.0190 & 96.86 $\pm$ 0.39 (99.95\%) & 2.0 (2,2) & +0.925 $\pm$ 0.005 & +0.914 $\pm$ 0.005 & +1.839 $\pm$ 0.007 & 75.0 / 1.68 \\
CF$^{+}$ (\emph{R}\textsubscript{eq}, RHF) & --- & 0.0000 & 0.0161 & 96.93 $\pm$ 0.38 (100.03\%) & 2.0 (2,2) & +1.775 $\pm$ 0.005 & +1.790 $\pm$ 0.005 & +3.565 $\pm$ 0.007 & 76.4 / 1.50 \\
CF$^{+}$ (\emph{R}\textsubscript{eq}, RASSCF) & --- & 0.0000 & 0.0148 & 96.72 $\pm$ 0.39 (99.81\%) & 2.0 (2,2) & +1.749 $\pm$ 0.004 & +1.744 $\pm$ 0.005 & +3.493 $\pm$ 0.007 & 70.7 / 1.82 \\
\end{longtable}
\endgroup
\end{landscape}

\begin{landscape}
\setlength{\LTcapwidth}{\linewidth}
\begingroup
\scriptsize
\setlength{\tabcolsep}{3.5pt}
\renewcommand{\arraystretch}{1.15}
\renewcommand{\thetable}{5b}
\renewcommand{\theHtable}{S5b}
\begin{longtable}{@{}L{5.8cm} c L{3.2cm} c c c@{}}
\caption[Supplementary Table 5b]{\textbf{Quantitative real-space valence centroid overlay between core-ionized states and closed-shell \emph{Z}+1 references (cc-pCVTZ).} Spin-preserving Hungarian RMSDs over continuous $O(2)_{z}$ axial symmetry are listed for majority ($\uparrow$), minority ($\downarrow$), and all 10 valence electrons, together with total screening offset and core--valence exchange splitting.}\label{tab:S5b}\\
\toprule
\textbf{Core-hole vs.~\emph{Z}+1 pair} & \textbf{BO (Core vs.~\emph{Z}+1)} & \textbf{Indep-spin \emph{O}(2)\textsubscript{z} RMSD $\uparrow$ / $\downarrow$ / tot (bohr)} & \textbf{Joint \emph{O}(2)\textsubscript{z} RMSD (bohr)} & \textbf{$\Delta\Sigma$\emph{z}\textsubscript{tot} (Core $-$ \emph{Z}+1, bohr)} & \textbf{Core--valence exchange split (bohr)} \\
\midrule
\endfirsthead
\multicolumn{6}{@{}l}{\small\textit{Supplementary Table 5b (continued)}}\\
\toprule
\textbf{Core-hole vs.~\emph{Z}+1 pair} & \textbf{BO (Core vs.~\emph{Z}+1)} & \textbf{Indep-spin \emph{O}(2)\textsubscript{z} RMSD $\uparrow$ / $\downarrow$ / tot (bohr)} & \textbf{Joint \emph{O}(2)\textsubscript{z} RMSD (bohr)} & \textbf{$\Delta\Sigma$\emph{z}\textsubscript{tot} (Core $-$ \emph{Z}+1, bohr)} & \textbf{Core--valence exchange split (bohr)} \\
\midrule
\endhead
\midrule
\multicolumn{6}{r@{}}{\small\textit{Continued on next page}}\\
\endfoot
\bottomrule
\endlastfoot
N\textsubscript{2}$^{+}$ CVS-RASSCF ($\Psi_{g}$) vs.~NO$^{+}$ (\emph{R}\textsubscript{NN}, RASSCF) & 2.5 vs.~3.0 & 0.485 / 0.148 / 0.359 & 0.412 & +0.006 & +0.425 \\
N\textsubscript{2}$^{+}$ CVS-RASSCF ($\Psi_{u}$) vs.~NO$^{+}$ (\emph{R}\textsubscript{NN}, RASSCF) & 2.5 vs.~3.0 & 0.558 / 0.261 / 0.435 & 0.435 & +0.041 & +0.424 \\
CO$^{+}$ (C 1s$^{-1}$) vs.~NO$^{+}$ (\emph{R}\textsubscript{CO}, RASSCF) & 3.0 vs.~3.0 & 0.168 / 0.069 / 0.129 & 0.227 & -0.153 & +0.401 \\
CO$^{+}$ (O 1s$^{-1}$) vs.~CF$^{+}$ (\emph{R}\textsubscript{CO}, RASSCF) & 2.0 vs.~2.0 & 0.116 / 0.084 / 0.101 & 0.149 & +0.038 & +0.188 \\
N\textsubscript{2}$^{+}$ ROHF-NOCI ($\Psi_{g}$) vs.~NO$^{+}$ (RHF) & 3.0 vs.~3.0 & 0.091 / 0.032 / 0.068 & 0.367 & +0.071 & +0.008 \\
CO$^{+}$ (C 1s$^{-1}$, ROHF) vs.~NO$^{+}$ (RHF) & 3.0 vs.~3.0 & 0.083 / 0.095 / 0.090 & 0.138 & -0.105 & +0.003 \\
CO$^{+}$ (O 1s$^{-1}$, ROHF) vs.~CF$^{+}$ (RHF) & 2.0 vs.~2.0 & 0.166 / 0.108 / 0.140 & 0.144 & +0.048 & -0.031 \\
\end{longtable}
\endgroup
\end{landscape}

\begin{landscape}
\setlength{\LTcapwidth}{\linewidth}
\begingroup
\scriptsize
\setlength{\tabcolsep}{3.5pt}
\renewcommand{\arraystretch}{1.15}
\renewcommand{\thetable}{5c}
\renewcommand{\theHtable}{S5c}
\begin{longtable}{@{}L{3.2cm} c c c c c L{2.6cm} c@{}}
\caption[Supplementary Table 5c]{\textbf{One-dimensional CVS-RASSCF/cc-pCVTZ equilibrium bond lengths (\emph{R}$_{\mathrm{e}}$), bond-length shifts ($\Delta$\emph{R}$_{\mathrm{e}}$), harmonic frequencies (\emph{$\omega$}$_{\mathrm{e}}$), and relaxed-\emph{R}$_{\mathrm{e}}$ NSM-DVMS controls.} Cubic-spline and local quartic-polynomial fits agree to $\le$ 0.0004 pm across all six PECs. Experimental XPS values are taken from Matsumoto et al.~(CO, ref.~\citenum{matsumoto2006}) and Ehara et al.~(N\textsubscript{2}, ref.~\citenum{ehara2006}).}\label{tab:S5c}\\
\toprule
\textbf{State} & \textbf{\emph{R}$_{\mathrm{e}}$ (\AA)} & \textbf{$\Delta$\emph{R}$_{\mathrm{e}}$ calc (pm)} & \textbf{$\Delta$\emph{R}$_{\mathrm{e}}$ exp (pm)} & \textbf{\emph{$\omega$}$_{\mathrm{e}}$ calc / exp (cm$^{-1}$)} & \textbf{Relaxed-\emph{R}$_{\mathrm{e}}$ NSM} \texttt{sc} & \textbf{Relaxed $\Sigma$\emph{z}$_{\uparrow}$ / $\Sigma$\emph{z}$_{\downarrow}$ (bohr)} & \textbf{Relaxed exchange split (bohr)} \\
\midrule
\endfirsthead
\multicolumn{8}{@{}l}{\small\textit{Supplementary Table 5c (continued)}}\\
\toprule
\textbf{State} & \textbf{\emph{R}$_{\mathrm{e}}$ (\AA)} & \textbf{$\Delta$\emph{R}$_{\mathrm{e}}$ calc (pm)} & \textbf{$\Delta$\emph{R}$_{\mathrm{e}}$ exp (pm)} & \textbf{\emph{$\omega$}$_{\mathrm{e}}$ calc / exp (cm$^{-1}$)} & \textbf{Relaxed-\emph{R}$_{\mathrm{e}}$ NSM} \texttt{sc} & \textbf{Relaxed $\Sigma$\emph{z}$_{\uparrow}$ / $\Sigma$\emph{z}$_{\downarrow}$ (bohr)} & \textbf{Relaxed exchange split (bohr)} \\
\midrule
\endhead
\midrule
\multicolumn{8}{r@{}}{\small\textit{Continued on next page}}\\
\endfoot
\bottomrule
\endlastfoot
CO neutral (RASSCF) & 1.1346 & --- & --- & 2159 / 2170 & --- & --- & --- \\
CO$^{+}$ (C 1s$^{-1}$) & 1.0841 & -5.05 & $-$5.14 $\pm$ 0.04 & 2459 / 2479 & 0.0148 & -0.378 / -0.085 & +0.293 $\pm$ 0.007 \\
CO$^{+}$ (O 1s$^{-1}$) & 1.1715 & +3.69 & +3.70 $\pm$ 0.20 & 1855 / 1864 $\pm$ 32 & 0.0137 & +1.135 / +0.929 & +0.207 $\pm$ 0.007 \\
N\textsubscript{2} neutral (RASSCF) & 1.1056 & --- & --- & 2331 / 2359 & --- & --- & --- \\
N\textsubscript{2}$^{+}$ (1s$^{-1}$, $\Psi_{g}$) & 1.0826 & -2.30 & $-$1.80 & 2458 / 2435 & 0.0167 & +0.792 / +0.349 & +0.443 $\pm$ 0.007 \\
N\textsubscript{2}$^{+}$ (1s$^{-1}$, $\Psi_{u}$) & 1.0775 & -2.81 & $-$2.30 & 2455 / 2435 & --- & --- & --- \\
\end{longtable}
\endgroup
\end{landscape}

\begin{landscape}
\setlength{\LTcapwidth}{\linewidth}
\begingroup
\scriptsize
\setlength{\tabcolsep}{2.5pt}
\renewcommand{\arraystretch}{1.15}
\renewcommand{\thetable}{5d}
\renewcommand{\theHtable}{S5d}
\begin{longtable}{@{}L{3.4cm} c c c L{2.2cm} c c L{2.5cm} L{2.6cm}@{}}
\caption[Supplementary Table 5d]{\textbf{Core-hole ablations on two-cell N\textsubscript{2}$^{+}$ (1s$^{-1}$): active space (}\texttt{NO-RAS3} \textbf{vs.~}\texttt{W-RAS3}\textbf{), basis set (}\texttt{cc-pVTZ} \textbf{vs.~}\texttt{cc-pCVTZ}\textbf{), multi-start invariance (three independent random initializations), and four-metric ablation (}\texttt{ROHF-NOCI} \textbf{$\Psi_{g}$).}}\label{tab:S5d}\\
\toprule
\textbf{Ablation / variant} & \textbf{CEBE (eV)} & \textbf{\emph{g}--\emph{u} (meV)} & \texttt{sc} & \textbf{\emph{K}\textsubscript{pur} (\emph{K}/EDF, \%)} & \textbf{\emph{f}\textsubscript{mis} in / unc (\%)} & \textbf{BO ($\uparrow$,$\downarrow$)} & \textbf{$\Sigma$\emph{z}$_{\uparrow}$ / $\Sigma$\emph{z}$_{\downarrow}$ (bohr)} & \textbf{Two-cell w+ / mirror RMS (bohr)} \\
\midrule
\endfirsthead
\multicolumn{9}{@{}l}{\small\textit{Supplementary Table 5d (continued)}}\\
\toprule
\textbf{Ablation / variant} & \textbf{CEBE (eV)} & \textbf{\emph{g}--\emph{u} (meV)} & \texttt{sc} & \textbf{\emph{K}\textsubscript{pur} (\emph{K}/EDF, \%)} & \textbf{\emph{f}\textsubscript{mis} in / unc (\%)} & \textbf{BO ($\uparrow$,$\downarrow$)} & \textbf{$\Sigma$\emph{z}$_{\uparrow}$ / $\Sigma$\emph{z}$_{\downarrow}$ (bohr)} & \textbf{Two-cell w+ / mirror RMS (bohr)} \\
\midrule
\endhead
\midrule
\multicolumn{9}{r@{}}{\small\textit{Continued on next page}}\\
\endfoot
\bottomrule
\endlastfoot
W-RAS3 / cc-pCVTZ ($\Psi_{g}$, ref) & 409.86 & +40.9 & 0.0127 & 96.17 (99.9) & 0.00 / 0.00 & 2.5 (2,3) & +0.811 / +0.386 & 0.5009 / 0.0019 \\
W-RAS3 / cc-pCVTZ ($\Psi_{u}$, ref) & 409.82 & +40.9 & 0.0146 & 96.48 (100.1) & 0.00 / 0.00 & 2.5 (2,3) & +0.828 / +0.404 & 0.5006 / 0.0032 \\
NO-RAS3 / cc-pCVTZ ($\Psi_{g}$) & 410.77 & +45.0 & 0.0174 & 96.70 (100.1) & 0.00 / 0.00 & 2.5 (2,3) & +0.866 / +0.513 & 0.4997 / 0.0031 \\
NO-RAS3 / cc-pCVTZ ($\Psi_{u}$) & 410.72 & +45.0 & 0.0189 & 97.06 (100.5) & 0.00 / 0.00 & 3.0 (3,3) & +0.884 / +0.512 & 0.4999 / 0.0038 \\
W-RAS3 / cc-pVTZ ($\Psi_{g}$) & 410.00 & +46.1 & 0.0138 & 96.33 (100.0) & 0.00 / 0.00 & 2.5 (2,3) & +0.805 / +0.392 & 0.5006 / 0.0033 \\
W-RAS3 / cc-pVTZ ($\Psi_{u}$) & 409.95 & +46.1 & 0.0154 & 96.60 (100.2) & 0.00 / 0.00 & 2.5 (2,3) & +0.826 / +0.381 & 0.4990 / 0.0030 \\
Multi-start $\Psi_{g}$ (Run 1) & 409.86 & +40.9 & 0.0127 & 96.17 (99.9) & 0.00 / 0.00 & 2.5 (2,3) & +0.811 / +0.386 & 0.5009 / 0.0019 \\
Multi-start $\Psi_{g}$ (Run 2) & 409.86 & +40.9 & 0.0146 & 96.63 (100.3) & 0.00 / 0.00 & 2.5 (2,3) & +0.824 / +0.367 & 0.4990 / 0.0026 \\
Multi-start $\Psi_{g}$ (Run 3) & 409.86 & +40.9 & 0.0103 & 96.31 (100.0) & 0.00 / 0.00 & 2.5 (2,3) & +0.804 / +0.364 & 0.4987 / 0.0029 \\
Metric ablation: NSM & 410.16 & +82.1 & 0.0185 & 97.15 (100.0) & 0.00 / 0.00 & 3.0 (3,3) & +0.655 / +0.665 & 0.5006 / 0.0022 \\
Metric ablation: 1B-hemi-sep & 410.16 & +82.1 & 0.0130 & 96.96 (99.8) & 0.00 / 0.00 & 2.5 (3,2) & +0.696 / +0.666 & 0.4992 / 0.0032 \\
Metric ablation: 0B-unit & 410.16 & +82.1 & 0.0174 & 97.65 (100.5) & 0.20 / 0.20 & 3.0 (3,3) & +0.641 / +0.697 & 0.4994 / 0.0035 \\
Metric ablation: Euclidean & 410.16 & +82.1 & 0.0240 & 54.43 (56.0) & 6.74 / 6.74 & 2.0 (2,2) & +0.903 / -0.030 & 0.4994 / 0.0029 \\
\end{longtable}
\endgroup
\end{landscape}

\begin{landscape}
\setlength{\LTcapwidth}{\linewidth}
\begingroup
\scriptsize
\setlength{\tabcolsep}{2.5pt}
\renewcommand{\arraystretch}{1.15}
\renewcommand{\thetable}{5e}
\renewcommand{\theHtable}{S5e}
\begin{longtable}{@{}L{2.4cm} c c L{2.2cm} c c L{3.1cm} L{1.9cm} L{2.2cm} L{2.2cm}@{}}
\caption[Supplementary Table 5e]{\textbf{Polyatomic inversion-symmetric core-hole validation on C\textsubscript{2}H\textsubscript{2} / C\textsubscript{2}H\textsubscript{2}$^{+}$ (C 1\emph{s}$^{-1}$, \emph{D}$_{\infty h}$, 13e, full-valence CVS-CASSCF(13,12) / C:cc-pCVTZ, H:cc-pVTZ).} Geometry: \emph{z}\textsubscript{C} = $\pm$1.13667 bohr, \emph{z}\textsubscript{H} = $\pm$3.13978 bohr (\emph{R}\textsubscript{CC} = 2.2733 bohr, \emph{R}\textsubscript{CH} = 2.0031 bohr). Total energies: neutral $-$76.997754 Ha (164/8,152 dets, 99.80\% norm); $\Psi_{g}$ ($^{2}\Sigma_{g}^{+}$) $-$66.276686 Ha (CEBE = 291.74 eV; 588/27,428 dets, 99.80\% norm); $\Psi_{u}$ ($^{2}\Sigma_{u}^{+}$) $-$66.279496 Ha (CEBE = 291.66 eV; 580/27,428 dets, 99.80\% norm); experimental CEBE = 291.14 eV; computed \emph{g}--\emph{u} splitting = +76.5 meV (exp. +105 meV). Two-cell NSM symmetry checks: $\Psi_{g}$, \emph{w}\textsubscript{+} = 0.5023, mirror RMS = 0.0054 bohr, |\emph{$\mu$}\textsubscript{z}| = 0.0015 a.u.; $\Psi_{u}$, \emph{w}\textsubscript{+} = 0.5004, mirror RMS = 0.0036 bohr, |\emph{$\mu$}\textsubscript{z}| = 0.0046 a.u.}\label{tab:S5e}\\
\toprule
\textbf{State / Metric} & \textbf{sc} & \textbf{$\Delta\langle \sum r^2 \rangle$ (\%)} & \textbf{K\textsubscript{pur} (\%EDF)} & \textbf{\emph{f}\textsubscript{mis} (\%)} & \textbf{BO (C$\equiv$C)} & \textbf{$\Sigma$\emph{z} $\uparrow$ / $\downarrow$ / tot (bohr)} & \textbf{$\Delta\Sigma$\emph{z} (tot / C$\equiv$C)} & \textbf{Prox. C\textsubscript{1}*--H\textsubscript{1} ($\uparrow$/$\downarrow$)} & \textbf{Dist. C\textsubscript{0}--H\textsubscript{0} ($\uparrow$/$\downarrow$)} \\
\midrule
\endfirsthead
\multicolumn{10}{@{}l}{\small\textit{Supplementary Table 5e (continued)}}\\
\toprule
\textbf{State / Metric} & \textbf{sc} & \textbf{$\Delta\langle \sum r^2 \rangle$ (\%)} & \textbf{K\textsubscript{pur} (\%EDF)} & \textbf{\emph{f}\textsubscript{mis} (\%)} & \textbf{BO (C$\equiv$C)} & \textbf{$\Sigma$\emph{z} $\uparrow$ / $\downarrow$ / tot (bohr)} & \textbf{$\Delta\Sigma$\emph{z} (tot / C$\equiv$C)} & \textbf{Prox. C\textsubscript{1}*--H\textsubscript{1} ($\uparrow$/$\downarrow$)} & \textbf{Dist. C\textsubscript{0}--H\textsubscript{0} ($\uparrow$/$\downarrow$)} \\
\midrule
\endhead
\midrule
\multicolumn{10}{r@{}}{\small\textit{Continued on next page}}\\
\endfoot
\bottomrule
\endlastfoot
Neutral / \textbf{NSM} & 0.0149 & +0.24 $\pm$ 0.09 & 96.39\% (100.0\%) & 0.012 & 3.0 (3,3) & +0.001 / $-$0.003 / $-$0.002 $\pm$ 0.010 & +0.004 / $-$0.005 & 68.71\% / 68.06\% & 68.71\% / 68.51\% \\
Neutral / Euc & 0.0298 & +0.18 $\pm$ 0.06 & 77.80\% (80.7\%) & 7.825 & 3.0 (3,3) & $-$0.034 / +0.003 / $-$0.031 $\pm$ 0.010 & $-$0.037 / $-$0.039 & 70.70\% / 70.19\% & 70.93\% / 70.57\% \\
$\Psi_{g}$ two-cell / \textbf{NSM} & 0.0153 & +0.06 $\pm$ 0.07 & 96.39\% (100.5\%) & 0.012 & 3.0 (3,3) & +0.750 / +0.434 / +1.184 $\pm$ 0.010 & +0.315 / +0.401 & 54.97\% / 58.97\% & 62.36\% / 62.10\% \\
$\Psi_{g}$ two-cell / Euc & 0.0759 & +0.05 $\pm$ 0.08 & 66.87\% (69.7\%) & 3.845 & 3.0 (3,3) & +1.069 / +0.067 / +1.136 $\pm$ 0.009 & +1.003 / +0.945 & 59.51\% / 59.25\% & 62.33\% / 64.93\% \\
$\Psi_{u}$ two-cell / \textbf{NSM} & 0.0162 & $-$0.01 $\pm$ 0.07 & 96.46\% (100.5\%) & 0.000 & 3.0 (3,3) & +0.733 / +0.447 / +1.180 $\pm$ 0.010 & +0.286 / +0.377 & 55.68\% / 58.98\% & 62.83\% / 61.61\% \\
$\Psi_{u}$ two-cell / Euc & 0.0521 & $-$0.09 $\pm$ 0.07 & 68.38\% (71.3\%) & 5.078 & 2.5 (3,2) & +1.039 / $-$0.872 / +0.167 $\pm$ 0.007 & +1.910 / +1.829 & 59.87\% / 59.11\% & 62.05\% / 65.31\% \\
\end{longtable}
\endgroup
\end{landscape}

\begin{landscape}
\setlength{\LTcapwidth}{\linewidth}
\begingroup
\scriptsize
\setlength{\tabcolsep}{3.5pt}
\renewcommand{\arraystretch}{1.15}
\renewcommand{\thetable}{6}
\renewcommand{\theHtable}{S6}
\begin{longtable}{@{}L{4.4cm} c L{3.8cm} L{10.2cm}@{}}
\caption[Supplementary Table 6]{\textbf{Real-space bond order (}\texttt{BO}\textbf{) threshold sensitivity across axial buffer} $\varepsilon \in \{ 0.00,0.04,0.06,0.10,0.15\}$ \textbf{and near-boundary valence centroid coordinates} $(t,\rho)$\textbf{.} Default \texttt{PyDVMS} uses $\varepsilon = 0.06$.}\label{tab:S6}\\
\toprule
\textbf{Run (NSM)} & \textbf{\emph{L} (bohr)} & \textbf{BO (\emph{$\varepsilon$} = 0.00 / 0.04 / 0.06 / 0.10 / 0.15)} & \textbf{Near-boundary valence (\emph{t}, \emph{$\rho$}/bohr)} \\
\midrule
\endfirsthead
\multicolumn{4}{@{}l}{\small\textit{Supplementary Table 6 (continued)}}\\
\toprule
\textbf{Run (NSM)} & \textbf{\emph{L} (bohr)} & \textbf{BO (\emph{$\varepsilon$} = 0.00 / 0.04 / 0.06 / 0.10 / 0.15)} & \textbf{Near-boundary valence (\emph{t}, \emph{$\rho$}/bohr)} \\
\midrule
\endhead
\midrule
\multicolumn{4}{r@{}}{\small\textit{Continued on next page}}\\
\endfoot
\bottomrule
\endlastfoot
N\textsubscript{2} neutral (RHF) & 2.0743 & 3.0 / 3.0 / 3.0 / 3.0 / 3.0 & none \\
N\textsubscript{2}$^{+}$ Sym-UHF (single-cell) & 2.0743 & 2.5 / 2.5 / 2.5 / 2.5 / 2.5 & none \\
N\textsubscript{2}$^{+}$ Sym-UHF (two-cell) & 2.0743 & 3.0 / 3.0 / 3.0 / 3.0 / 3.0 & up: (+0.209, 0.40) \\
N\textsubscript{2}$^{+}$ Loc-UHF & 2.0743 & 3.0 / 3.0 / 3.0 / 2.5 / 2.0 & up: (+0.884, 0.68), up: (+0.928, 0.68) \\
N\textsubscript{2}$^{+}$ Loc-ROHF & 2.0743 & 3.0 / 3.0 / 3.0 / 2.5 / 2.0 & dn: (+0.854, 0.61), up: (+0.905, 0.60) \\
N\textsubscript{2}$^{+}$ UHF-NOCI ($\Psi_{g}$) & 2.0743 & 2.5 / 2.5 / 2.5 / 2.5 / 2.5 & up: (+1.135, 0.55) \\
N\textsubscript{2}$^{+}$ UHF-NOCI ($\Psi_{u}$) & 2.0743 & 2.5 / 2.5 / 2.5 / 2.5 / 2.5 & up: (+1.139, 0.54) \\
N\textsubscript{2}$^{+}$ ROHF-NOCI ($\Psi_{g}$) & 2.0743 & 3.0 / 3.0 / 3.0 / 2.0 / 2.0 & dn: (+0.926, 0.61), up: (+0.911, 0.61) \\
N\textsubscript{2}$^{+}$ ROHF-NOCI ($\Psi_{u}$) & 2.0743 & 3.0 / 3.0 / 3.0 / 2.5 / 2.0 & dn: (+0.069, 0.59), up: (+0.141, 0.61) \\
N\textsubscript{2} neutral (RASSCF) & 2.0743 & 3.0 / 3.0 / 3.0 / 3.0 / 3.0 & none \\
N\textsubscript{2}$^{+}$ CVS-RASSCF ($\Psi_{g}$) & 2.0743 & 2.5 / 2.5 / 2.5 / 2.5 / 2.0 & dn: (+0.864, 0.50), up: (+1.032, 0.56) \\
N\textsubscript{2}$^{+}$ CVS-RASSCF ($\Psi_{u}$) & 2.0743 & 2.5 / 2.5 / 2.5 / 2.5 / 2.0 & dn: (+0.886, 0.45), up: (+1.114, 0.53), up: (+1.136, 0.50) \\
CO neutral (RHF) & 2.1322 & 2.0 / 2.0 / 2.0 / 2.0 / 2.0 & dn: (+1.057, 0.66), up: (+1.051, 0.66) \\
CO$^{+}$ C 1s$^{-1}$ (ROHF) & 2.1322 & 3.0 / 3.0 / 3.0 / 2.0 / 2.0 & dn: (+0.905, 0.56), up: (+0.912, 0.58) \\
CO$^{+}$ C 1s$^{-1}$ (UHF) & 2.1322 & 2.5 / 2.5 / 2.5 / 2.0 / 2.0 & dn: (+1.144, 0.53), dn: (+1.147, 0.54), up: (+0.095, 0.62) \\
CO$^{+}$ O 1s$^{-1}$ (ROHF) & 2.1322 & 2.0 / 2.0 / 2.0 / 2.0 / 2.0 & dn: (+1.117, 0.52), up: (+0.786, 0.63), up: (+1.134, 0.51), up: (+1.135, 0.50) \\
CO$^{+}$ O 1s$^{-1}$ (UHF) & 2.1322 & 2.0 / 2.0 / 2.0 / 2.0 / 1.5 & dn: (+1.097, 0.55), up: (+0.862, 0.61), up: (+1.073, 0.56) \\
CO neutral (RASSCF) & 2.1322 & 2.0 / 2.0 / 2.0 / 2.0 / 2.0 & dn: (+1.095, 0.61), up: (+1.082, 0.62) \\
CO$^{+}$ C 1s$^{-1}$ (CVS-RASSCF) & 2.1322 & 3.0 / 3.0 / 3.0 / 3.0 / 2.5 & dn: (+0.865, 0.57), up: (+0.848, 0.49) \\
CO$^{+}$ O 1s$^{-1}$ (CVS-RASSCF) & 2.1322 & 2.0 / 2.0 / 2.0 / 2.0 / 2.0 & dn: (+1.111, 0.53), up: (+1.139, 0.47), up: (+1.148, 0.47) \\
NO$^{+}$ (\emph{R}\textsubscript{NN}, RASSCF) & 2.0744 & 3.0 / 3.0 / 3.0 / 3.0 / 3.0 & dn: (+0.824, 0.56), up: (+0.819, 0.57) \\
NO$^{+}$ (\emph{R}\textsubscript{CO}, RASSCF) & 2.1322 & 3.0 / 3.0 / 3.0 / 3.0 / 3.0 & dn: (+0.825, 0.56), up: (+0.824, 0.57) \\
CF$^{+}$ (\emph{R}\textsubscript{CO}, RASSCF) & 2.1322 & 2.0 / 2.0 / 2.0 / 2.0 / 2.0 & dn: (+1.139, 0.46), dn: (+1.143, 0.45), up: (+1.139, 0.46), up: (+1.146, 0.45) \\
CO$^{+}$ C 1s$^{-1}$ (\emph{R}$_{\mathrm{e}}$, CVS-RASSCF) & 2.0487 & 3.0 / 3.0 / 2.5 / 2.5 / 2.5 & dn: (+0.955, 0.57), up: (+0.840, 0.49) \\
CO$^{+}$ O 1s$^{-1}$ (\emph{R}$_{\mathrm{e}}$, CVS-RASSCF) & 2.2138 & 2.0 / 2.0 / 2.0 / 2.0 / 2.0 & dn: (+1.140, 0.45), dn: (+1.143, 0.47), up: (+0.807, 0.60), up: (+1.131, 0.48), up: (+1.135, 0.48) \\
N\textsubscript{2}$^{+}$ $\Psi_{g}$ (\emph{R}$_{\mathrm{e}}$, CVS-RASSCF) & 2.0459 & 2.5 / 2.5 / 2.5 / 2.5 / 2.0 & dn: (+0.887, 0.47), up: (+1.018, 0.57) \\
O\textsubscript{2} (CASSCF(8,6)) & 2.2818 & 2.0 / 2.0 / 2.0 / 2.0 / 1.0 & dn: (+0.128, 0.41), dn: (+0.882, 0.40), up: (-0.092, 0.70), up: (-0.087, 0.71), up: (-0.083, 0.71), up: (+1.077, 0.71), up: (+1.089, 0.71), up: (+1.098, 0.70) \\
\end{longtable}
\endgroup
\end{landscape}

\begin{landscape}
\setlength{\LTcapwidth}{\linewidth}
\begingroup
\scriptsize
\setlength{\tabcolsep}{3.5pt}
\renewcommand{\arraystretch}{1.15}
\renewcommand{\thetable}{7}
\renewcommand{\theHtable}{S7}
\begin{longtable}{@{}L{4.2cm} c L{2.4cm} L{2.3cm} c L{2.0cm} L{5.4cm}@{}}
\caption[Supplementary Table 7]{\textbf{Multi-start NSM Lloyd basin analysis for neutral CO (cc-pVTZ and cc-pCVTZ) and core-ionized CO$^{+}$ (12 starts per spin channel: 4 motif seeds including explicit \emph{C}\textsubscript{3v} triple-bond + 8 random starts).}}\label{tab:S7}\\
\toprule
\textbf{System (basis)} & \textbf{Spin} & \textbf{Converged topology (1 core/atom)} & \textbf{Basin capture} & \textbf{\emph{J}\textsubscript{min}} & \textbf{\emph{C}\textsubscript{3v} seed outcome} & \textbf{Valence \emph{t} along C$\to$O} \\
\midrule
\endfirsthead
\multicolumn{7}{@{}l}{\small\textit{Supplementary Table 7 (continued)}}\\
\toprule
\textbf{System (basis)} & \textbf{Spin} & \textbf{Converged topology (1 core/atom)} & \textbf{Basin capture} & \textbf{\emph{J}\textsubscript{min}} & \textbf{\emph{C}\textsubscript{3v} seed outcome} & \textbf{Valence \emph{t} along C$\to$O} \\
\midrule
\endhead
\midrule
\multicolumn{7}{r@{}}{\small\textit{Continued on next page}}\\
\endfoot
\bottomrule
\endlastfoot
CO (RHF / cc-pVTZ) & up & 2 bonds & 12/12 (100\% rand) & 4.23768 & 2 (\emph{$\varepsilon$}=0: 2) & \texttt{[-0.3784,\ 0.5577,\ 0.5699,\ 1.0992,\ 1.1926]} \\
CO (CASSCF(10,8) / cc-pVTZ) & up & 2 bonds & 12/12 (100\% rand) & 4.26399 & 2 (\emph{$\varepsilon$}=0: 2) & \texttt{[-0.3798,\ 0.5283,\ 0.5402,\ 1.0588,\ 1.2095]} \\
CO (RHF / cc-pCVTZ) & up & 2 bonds & 12/12 (100\% rand) & 4.22141 & 2 (\emph{$\varepsilon$}=0: 2) & \texttt{[-0.384,\ 0.5538,\ 0.5643,\ 1.0772,\ 1.2066]} \\
CO (RASSCF / cc-pCVTZ) & up & 2 bonds & 12/12 (100\% rand) & 4.25430 & 2 (\emph{$\varepsilon$}=0: 3) & \texttt{[-0.3706,\ 0.5442,\ 0.5565,\ 1.0202,\ 1.2492]} \\
CO$^{+}$ C 1s$^{-1}$ vertical (CVS-RASSCF) & up & \textbf{3 bonds (}$\mathrm{{:}C^*{\equiv}O{:}}$\textbf{)} & 12/12 (100\%) & 4.36566 & 3 bonds & \texttt{[-0.3195,\ 0.2455,\ 0.6235,\ 0.8305,\ 1.2711]} \\
CO$^{+}$ C 1s$^{-1}$ vertical (CVS-RASSCF) & dn & 3 bonds & 12/12 (100\% rand) & 3.58934 & 3 (\emph{$\varepsilon$}=0: 3) & \texttt{[-0.3083,\ 0.3084,\ 0.7152,\ 0.8601,\ 1.2752]} \\
CO$^{+}$ O 1s$^{-1}$ vertical (CVS-RASSCF) & up & 2 bonds & 12/12 (100\% rand) & 4.21594 & 2 (\emph{$\varepsilon$}=0: 2) & \texttt{[-0.3022,\ 0.6335,\ 0.7169,\ 1.1441,\ 1.1518]} \\
CO$^{+}$ O 1s$^{-1}$ vertical (CVS-RASSCF) & dn & 2 bonds & 12/12 (100\% rand) & 3.48666 & 2 (\emph{$\varepsilon$}=0: 2) & \texttt{[-0.3148,\ 0.6348,\ 0.653,\ 1.1296,\ 1.1562]} \\
CO$^{+}$ C 1s$^{-1}$ relaxed \emph{R}$_{\mathrm{e}}$ (CVS-RASSCF) & up & 3 bonds & 12/12 (100\% rand) & 4.32369 & 3 (\emph{$\varepsilon$}=0: 3) & \texttt{[-0.3236,\ 0.3088,\ 0.5257,\ 0.8695,\ 1.2773]} \\
CO$^{+}$ C 1s$^{-1}$ relaxed \emph{R}$_{\mathrm{e}}$ (CVS-RASSCF) & dn & 2 bonds (\emph{$\varepsilon$}=0: 3) & 11/12 (88\% rand) & 3.53374 & 2 (\emph{$\varepsilon$}=0: 3) & \texttt{[-0.3228,\ 0.4429,\ 0.5012,\ 0.9531,\ 1.2494]} \\
CO$^{+}$ C 1s$^{-1}$ relaxed \emph{R}$_{\mathrm{e}}$ (CVS-RASSCF) & dn & 3 bonds & 1/12 (12\% rand) & 3.53585 & 2 (\emph{$\varepsilon$}=0: 3) & \texttt{[-0.3269,\ 0.3208,\ 0.6747,\ 0.8742,\ 1.281]} \\
\end{longtable}
\endgroup
\end{landscape}

\setlength{\LTcapwidth}{\linewidth}
\begingroup
\footnotesize
\setlength{\tabcolsep}{3.5pt}
\renewcommand{\arraystretch}{1.15}
\renewcommand{\thetable}{8a}
\renewcommand{\theHtable}{S8a}
\begin{longtable}{@{}L{4.2cm} c c c L{6.8cm}@{}}
\caption[Supplementary Table 8a]{\textbf{NSM nuclear weight exponent sensitivity (}$w_{A} \propto r_{A}^{- \alpha}$\textbf{, default} $\alpha = 2.0$\textbf{) across H\textsubscript{2}O, NaBH\textsubscript{4}, and two-cell N\textsubscript{2}$^{+}$ CVS-RASSCF (}$\Psi_{g}$\textbf{).}}\label{tab:S8a}\\
\toprule
\textbf{System} & $\bm{\alpha}$ & \textbf{\emph{K}\textsubscript{pur} (\%)} & \textbf{\emph{f}\textsubscript{mis} (\%)} & \textbf{Key real-space structural observable} \\
\midrule
\endfirsthead
\multicolumn{5}{@{}l}{\small\textit{Supplementary Table 8a (continued)}}\\
\toprule
\textbf{System} & $\bm{\alpha}$ & \textbf{\emph{K}\textsubscript{pur} (\%)} & \textbf{\emph{f}\textsubscript{mis} (\%)} & \textbf{Key real-space structural observable} \\
\midrule
\endhead
\midrule
\multicolumn{5}{r@{}}{\small\textit{Continued on next page}}\\
\endfoot
\bottomrule
\endlastfoot
H\textsubscript{2}O (RHF) & 1.5 & 96.94 & 0.000 & BP--O--BP = 99.0$^\circ$, LP--O--LP = 123.0$^\circ$ \\
H\textsubscript{2}O (RHF) & 2.0 & 96.96 & 0.000 & BP--O--BP = 99.7$^\circ$, LP--O--LP = 121.7$^\circ$ \\
H\textsubscript{2}O (RHF) & 3.0 & 96.97 & 0.000 & BP--O--BP = 101.1$^\circ$, LP--O--LP = 119.9$^\circ$ \\
H\textsubscript{2}O (RHF) & 4.0 & 96.98 & 0.000 & BP--O--BP = 102.2$^\circ$, LP--O--LP = 119.2$^\circ$ \\
NaBH\textsubscript{4} (RHF) & 1.5 & 97.23 & 0.027 & \emph{H}\textsubscript{term} = 79.44\%, \emph{H}\textsubscript{br} = 84.52\% ($\Delta$ = +5.08\%) \\
NaBH\textsubscript{4} (RHF) & 2.0 & 97.25 & 0.027 & \emph{H}\textsubscript{term} = 79.25\%, \emph{H}\textsubscript{br} = 84.43\% ($\Delta$ = +5.18\%) \\
NaBH\textsubscript{4} (RHF) & 3.0 & 97.25 & 0.027 & \emph{H}\textsubscript{term} = 78.82\%, \emph{H}\textsubscript{br} = 84.16\% ($\Delta$ = +5.34\%) \\
NaBH\textsubscript{4} (RHF) & 4.0 & 97.26 & 0.025 & \emph{H}\textsubscript{term} = 78.51\%, \emph{H}\textsubscript{br} = 83.94\% ($\Delta$ = +5.43\%) \\
N\textsubscript{2}$^{+}$ CVS-RASSCF ($\Psi$g, two-cell) & 1.5 & 96.41 & 0.000 & BO = 2.5 (2,3), $\Sigma$\emph{z}\textsubscript{tot} = +1.177, split = +0.425 bohr \\
N\textsubscript{2}$^{+}$ CVS-RASSCF ($\Psi$g, two-cell) & 2.0 & 96.41 & 0.000 & BO = 2.5 (2,3), $\Sigma$\emph{z}\textsubscript{tot} = +1.175, split = +0.437 bohr \\
N\textsubscript{2}$^{+}$ CVS-RASSCF ($\Psi$g, two-cell) & 3.0 & 96.43 & 0.000 & BO = 2.5 (2,3), $\Sigma$\emph{z}\textsubscript{tot} = +1.176, split = +0.458 bohr \\
N\textsubscript{2}$^{+}$ CVS-RASSCF ($\Psi$g, two-cell) & 4.0 & 96.35 & 0.000 & BO = 2.5 (2,3), $\Sigma$\emph{z}\textsubscript{tot} = +1.223, split = +0.493 bohr \\
\end{longtable}
\endgroup
\vspace{1em}

\setlength{\LTcapwidth}{\linewidth}
\begingroup
\footnotesize
\setlength{\tabcolsep}{3.5pt}
\renewcommand{\arraystretch}{1.15}
\renewcommand{\thetable}{8b}
\renewcommand{\theHtable}{S8b}
\begin{longtable}{@{}c c c c@{}}
\caption[Supplementary Table 8b]{\textbf{Sensitivity of isotropic vs.~directed atomic shell classification to the directional polarization threshold} $p_{\text{th}}$ \textbf{across all atomic NSM-DVMS runs (Ar, Ca, Cr, Mn, Fe, Cu, Zn; 22 total 4s slots and 338 L/M slots).} All 4s shells satisfy $p_{j} \leq 0.0728$ while all L/M slots satisfy $p_{j} \geq 0.3844$, yielding zero classification flips across $p_{\text{th}} \in [ 0.10,0.35]$.}\label{tab:S8b}\\
\toprule
\textbf{Threshold \emph{p}\textsubscript{th}} & \textbf{4s classified spherical} & \textbf{L/M classified directed} & \textbf{Total flips} \\
\midrule
\endfirsthead
\multicolumn{4}{@{}l}{\small\textit{Supplementary Table 8b (continued)}}\\
\toprule
\textbf{Threshold \emph{p}\textsubscript{th}} & \textbf{4s classified spherical} & \textbf{L/M classified directed} & \textbf{Total flips} \\
\midrule
\endhead
\midrule
\multicolumn{4}{r@{}}{\small\textit{Continued on next page}}\\
\endfoot
\bottomrule
\endlastfoot
0.10 & 22/22 & 338/338 & 0 \\
0.15 & 22/22 & 338/338 & 0 \\
0.20 & 22/22 & 338/338 & 0 \\
0.25 & 22/22 & 338/338 & 0 \\
0.30 & 22/22 & 338/338 & 0 \\
0.35 & 22/22 & 338/338 & 0 \\
0.40 & 22/22 & 337/338 & 1 \\
0.45 & 22/22 & 337/338 & 1 \\
\end{longtable}
\endgroup
\vspace{1em}

\end{document}